\documentclass[sigconf,nonacm]{acmart}
\usepackage{pvldb}

\renewcommand\vldbdoi{XX.XX/XXX.XX}
\renewcommand\vldbpages{XXX-XXX}
\renewcommand\vldbavailabilityurl{https://github.com/kckevinchen/CleanBench}

\usepackage{iftex}
\ifPDFTeX
  \usepackage[a-2b]{pdfx}
\fi
\usepackage{amsmath}
\usepackage{bm}
\usepackage{graphicx}
\usepackage{etoolbox}
\usepackage{enumitem}
\usepackage{algorithmic}
\usepackage{multirow}
\usepackage{amsthm}
\usepackage{booktabs}
\usepackage{xspace}
\usepackage{amsmath,stmaryrd,pict2e,picture}
\usepackage{xcolor}
\usepackage{colortbl}
\usepackage{tikz}
\usepackage{bbold}
\usepackage{diagbox}
\usepackage{balance}
\usepackage{float}
\usepackage{placeins}
\usepackage[noend,lined,boxed,vlined,ruled,linesnumbered]{algorithm2e}
\usepackage{makecell}
\usepackage{array}
\usepackage{listings}
\usepackage{caption, subcaption}
\usepackage[labelformat=simple]{subcaption}
\usepackage{tabularx}

\AtBeginDocument{%
  \setlength{\abovedisplayskip}{6pt plus 2pt minus 2pt}%
  \setlength{\belowdisplayskip}{6pt plus 2pt minus 2pt}%
  \setlength{\abovedisplayshortskip}{3pt plus 1pt minus 1pt}%
  \setlength{\belowdisplayshortskip}{3pt plus 1pt minus 1pt}%
}

\newcolumntype{C}[1]{>{\centering\arraybackslash}p{#1}}

\definecolor{bestgreen}{RGB}{200, 230, 201}
\definecolor{myyellow}{HTML}{fcefd2}
\definecolor{mydarkyellow}{HTML}{FAD02E}
\definecolor{mygreen}{HTML}{d2fce6}
\definecolor{mypurple}{HTML}{f2d2fc}
\definecolor{peach}{HTML}{FFDAB9}
\definecolor{fpred}{RGB}{255,99,99}

\definecolor{rank1}{HTML}{388E3C} 
\definecolor{rank2}{HTML}{FBC02D} 
\definecolor{rank3}{HTML}{E64A19} 

\SetKwInOut{Input}{input}
\SetKwInOut{Output}{output}

\newtheorem{df}{Definition}
\newtheorem{ex}{Example}
\newtheorem{pr}{Proposition}
\newtheorem{lemm}{Lemma}
\newtheorem{lem}{Theorem}

\newenvironment{example}{\begin{ex} \nopagebreak
\begin{rm}}{{\hfill$\Box$}\end{rm}\end{ex}}

\newenvironment{proposition}{\begin{pr} \nopagebreak
\begin{rm}}{{\hfill$\Box$}\end{rm}\end{pr}}

\newcommand{\CBCell}{cell}

\newcommand{\at}{\textsc{CleanBench}\xspace}

\newcommand{\cbfigurefont}{\rmfamily\fontsize{9bp}{10.8bp}\selectfont}
\newcommand{\cbtablefont}{\rmfamily\fontsize{8bp}{9.6bp}\selectfont}

\newcommand{\code}[1]{\texttt{\small #1}}

\newcommand{\hide}[1]{}
\newcommand{\ignore}[1]{}

\newcommand{\rev}[1]{{\color{blue}#1}}
\colorlet{BLUE}{blue}
\newtoggle{reviewchanges}
\togglefalse{reviewchanges}
\newcommand{\reviewchange}[1]{\iftoggle{full}{\iftoggle{reviewchanges}{\rev{#1}}{#1}}{#1}}
\newcommand{\reviewcolor}{\iftoggle{full}{\iftoggle{reviewchanges}{\color{blue}}{}}{}}

\definecolor{claudered}{rgb}{0.80,0.05,0.25}

\colorlet{CLAUDERED}{claudered}

\def\withnotes{1} 
\ifnum\withnotes=1
    \newcommand{\addcite}[1]{\textcolor{red}{[cite]}}
    \newcommand{\todo}[1]{\textcolor{red}{TODO: #1}}
    \newcommand{\yeye}[1]{\textcolor{blue}{#1}}
    \newcommand{\yurong}[1]{\textcolor{orange}{#1}}
    \newcommand{\new}[1]{\textcolor{red}{#1}}
\else
    \newcommand{\addcite}[1]{\xspace}
    \newcommand{\todo}[1]{\xspace}
    \newcommand{\yeye}[1]{\xspace}
    \newcommand{\yurong}[1]{\xspace}
    \newcommand{\new}[1]{\xspace}
\fi

\usepackage{tikz}

\newcommand{\circled}[1]{%
  \tikz[baseline=(char.base)]{
    \node[shape=circle, draw, inner sep=1.5pt] (char) {#1};}}

\usepackage{etoolbox}

\newtoggle{full}
\toggletrue{full}

\newcommand{\CBPopulationCells}{364,804}

\newcommand{\CBErrorTables}{168}

\newcommand{\CBDiscoveryCandidates}{28,745}

\newcommand{\CBFailureFPReasoningShare}{62.0}
\newcommand{\CBFailureFNReasoningShare}{47.3}

\iftoggle{full}{\renewcommand\vldbavailabilityurl{https://github.com/kckevinchen/cleanbenchfull}}{}
\begin{document}
\setlength{\emergencystretch}{1.5em}
\raggedbottom
\title{CleanBench: \\ A Real-World Benchmark for Unsupervised Data Cleaning 
}
\author{Kaiwen Chen}
\authornote{Work done while at Microsoft}
\affiliation{%
  \institution{University of Toronto}
  \country{}
}

\author{Yeye He}
\authornote{Correspondence to: ckevin.chen@mail.utoronto.ca, yeyehe@microsoft.com, talk@microsoft.com
}
\affiliation{%
  \institution{Microsoft Research}
  \country{}
}

\author{Tal Kariv}
\affiliation{%
  \institution{Microsoft}
  \country{}
}

\author{Itay Ariav}
\affiliation{%
  \institution{Microsoft}
  \country{}
}

\author{Yair Helman}
\affiliation{%
  \institution{Microsoft}
  \country{}
}

\author{Surajit Chaudhuri}
\affiliation{%
  \institution{Microsoft Research}
  \country{}
}

\settopmatter{authorsperrow=3}

\begin{abstract}

Detecting and repairing errors in tables is hard, because real errors are rare, and real-world tables are full of unfamiliar but legitimate values that can resemble errors. For these reasons, building benchmarks by labeling real errors exhaustively is also hard, and existing benchmarks rely mostly on only a handful of tables (\textasciitilde 10) that have been reused repeatedly, many with synthetically-injected errors that are not very realistic and prone to overfitting.

We present CleanBench, the first large-scale benchmark of naturally occurring errors from 1000 real-world tables. It contains a comprehensive label of 1,409 labeled erroneous cells out of 364,804 total cells, covering diverse error types such as spelling mistakes, formatting problems, and inconsistencies. We present a new and reproducible method that allows us to scale labeling, using LLM-generated candidates followed by careful human verification, with precise statistical guarantees on label quality and coverage. CleanBench enables a systematic evaluation of diverse data-cleaning techniques on real errors, which we believe is an important step toward supporting future research in this area.

\end{abstract}

\maketitle
\fancyhead{}
\renewcommand{\headrulewidth}{0pt}
\section{Introduction}
\label{sec:intro}

Data cleaning tackles the problem of detecting and repairing errors in tables. Prior studies report that 24\% of professionally produced spreadsheets contain errors~\cite{panko2008spreadsheet}, and roughly 20\% of the data tables that accompany scientific publications suffer from quality problems~\cite{ziemann2016gene}. These issues carry serious financial and societal costs, as evidenced by a steadily growing collection of ``horror stories''~\cite{eusprig-horror-stories}.

The importance of data cleaning has motivated a long and fruitful line of academic research~\cite{tu2023auto, wang2019unidetect, song2021auto, liu2026auto, huang2018auto, chen2025auto, schelter2018verification, yakout2013don, rekatsinas2017holoclean, eduardo2020rvae, mahdavi2020baran, ge2022mlnclean, peng2022garf, han2026bcleanplus, uniclean2025, fan2008conditional, chiang2011unified, chu2013holistic, beskales2013relative, dallachiesa2013nadeef, llunatic2013, khayyat2015bigdansing, katara2015, giannakopoulou2020daisy, rezig2021horizon, mecca2024bunni}.
This research has also influenced commercial systems, with automated data cleaning
features now available to the masses through commercial offerings, such as Microsoft Excel~\cite{excel-clean-data} and Google Sheets~\cite{google-smart-cleanup}.

\textbf{Finding errors is hard for humans and algorithms.} 
Despite decades of research, finding errors in tables continues to be hard, for two main reasons. First,
\underline{\textbf{(C1)} errors are rare in real tables}, occurring in only a
small fraction of cells in an ocean of table content, creating a ``needle
in a haystack''  challenge. Second, \underline{\textbf{(C2)} tables often contain
unfamiliar content}, with proprietary, domain-specific content and
uncommon values (e.g., abbreviations and code names), that appear
rarely elsewhere and can therefore resemble errors. Humans as well as algorithms can struggle to distinguish
true errors from rare but correct values in such cases.
 

\begin{figure}[t]
\centering
\centering
\includegraphics[width=\linewidth]{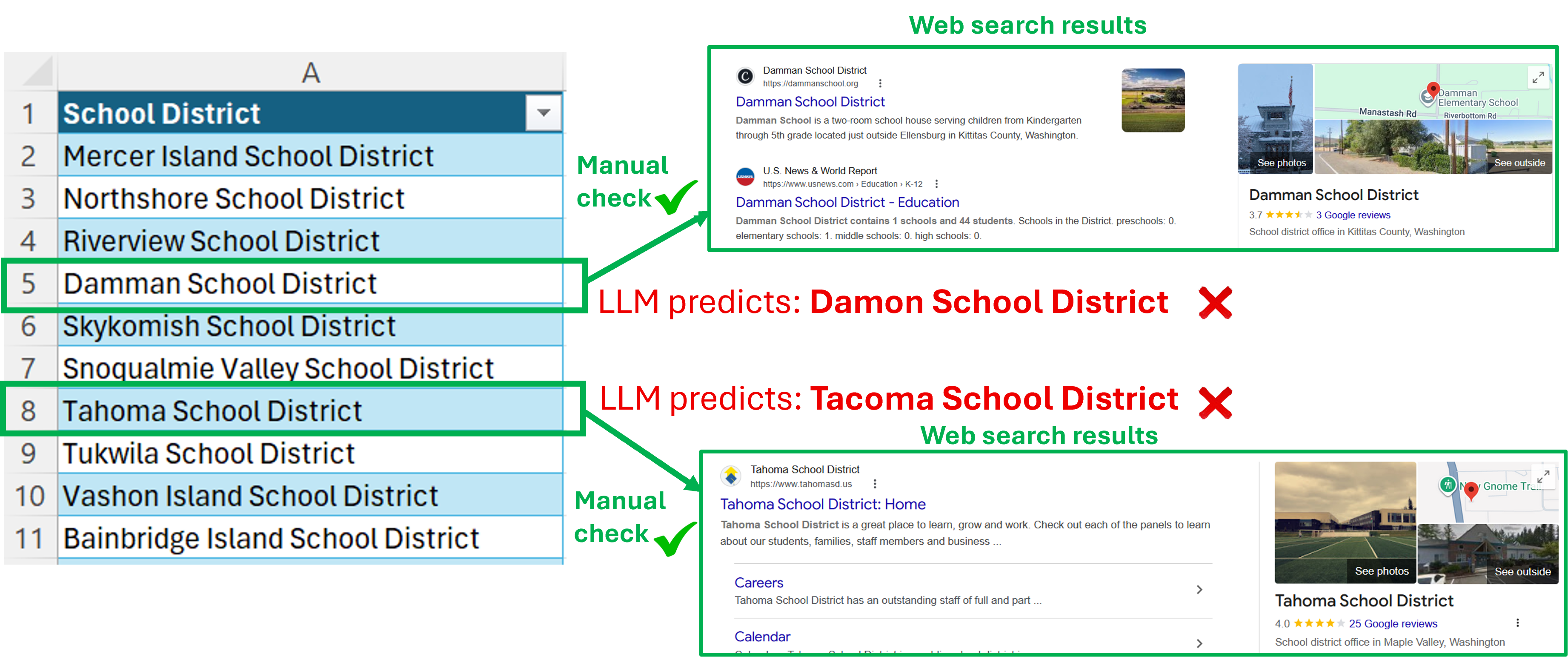}
\par
\caption{Challenging example for data cleaning}
\label{fig:FP-example}
\label{fig:spelling-verification}
\end{figure}

Figure~\ref{fig:FP-example} shows a real example column we encounter. This column lists names of hundreds of school districts.
It is hard for humans or algorithms to identify errors reliably in tables like this, because some of these names can appear rare/uncommon. In fact, even today's frontier LLM can frequently make mistakes -- e.g., it predicts the uncommon ``\code{Dammon School District}'' as the more common ``\code{Damon}'',  and ``\code{Tahoma}'' as ``\code{Tacoma}'', etc., which, when cross-validated against external evidence (web searches on the right), would be revealed as false positives. Note that these are precisely the kinds of predictions real data cleaning systems need to make, in places like Microsoft Excel Clean Data~\cite{excel-clean-data} and Google Sheets Smart Cleanup~\cite{google-smart-cleanup}.




\begin{table*}[t]
\centering
\footnotesize
\setlength{\tabcolsep}{4pt}
\renewcommand{\arraystretch}{1.05}
\caption{Commonly used data-cleaning benchmarks.
Each row describes one benchmark dataset with exactly one table.}
\label{tab:benchmark-taxonomy}

\resizebox{\textwidth}{!}{%
\begin{tabular}{@{}lcrrrrll@{}}
\toprule
\textbf{Dataset}
& \shortstack[c]{\textbf{Introduced}\\\textbf{by}}
& \shortstack[r]{\textbf{(Rows,}\\\textbf{Cols.)}}
& \shortstack[r]{\textbf{Cells with}\\\textbf{labels}}
& \shortstack[r]{\textbf{Cells labeled}\\\textbf{as errors}}
& \shortstack[r]{\textbf{Cell error}\\\textbf{rate}}
& \shortstack[l]{\textbf{Labels}\\\textbf{obtained by}}
& \shortstack[l]{\textbf{Used}\\\textbf{by}} \\
\midrule
\multicolumn{8}{@{}l}{\textit{Real errors}} \\
\midrule

Flights
& \cite{rekatsinas2017holoclean}
& (2,376, 7) & 16,632 & 4,920 & 29.58\%
& Merged inconsistent data from different sources
& \cite{rekatsinas2017holoclean,mahdavi2019reds,mahdavi2019raha,mahdavi2020baran,ni2024automatic,ahmadi2025matelda,chen2025auto,ni2025zeroed,liu2025tableeg,wang2026tabclean} \\

\addlinespace[2pt]
Movies
& \cite{mahdavi2019raha}
& (7,390, 17) & 125,630 & 7,675 & 6.11\%
& Merged inconsistent data from different sources
& \cite{mahdavi2019reds,mahdavi2019raha,ahmadi2025matelda,chen2025auto,ni2025zeroed,liu2025tableeg,wang2026tabclean} \\

\addlinespace[2pt]
Beers
& \cite{mahdavi2019raha}
& (2,410, 11) & 26,510 & 4,362 & 16.45\%
& Manually labeled
& \cite{mahdavi2019reds,mahdavi2019raha,mahdavi2020baran,ni2024automatic,ahmadi2025matelda,chen2025auto,ni2025zeroed,liu2025tableeg,wang2026tabclean} \\

\addlinespace[2pt]
Rayyan
& \cite{abedjan2016detecting}
& (1,000, 11) & 11,000 & 948 & 8.62\%
& Manually labeled 1,000 rows
& \cite{abedjan2016detecting,mahdavi2019reds,mahdavi2019raha,mahdavi2020baran,ni2024automatic,ahmadi2025matelda,chen2025auto,ni2025zeroed,liu2025tableeg,wang2026tabclean} \\

\addlinespace[2pt]
Food
& \cite{heidari2019holodetect}
& (170,945, 15) & 45,000 & 1,208 & 2.68\%
& Manually labeled 3,000 rows
& \cite{heidari2019holodetect,chen2025auto} \\

%
%

\midrule
\multicolumn{8}{@{}l}{\textit{Synthetic errors}} \\
\midrule

Hospital
& \cite{chu2013holistic}
& (1,000, 20) & 20,000 & 509 & 2.55\%
& Injected typos by inserting many ``x'' characters
& \cite{rekatsinas2017holoclean,mahdavi2019raha,heidari2019holodetect,ni2024automatic,ahmadi2025matelda,wang2026tabclean} \\

\addlinespace[2pt]
Tax
& \cite{arocena2015bart}
& (200,000, 15) & 3,000,000 & 121,219 & 4.04\%
& Synthetically injected using BART~\cite{arocena2015bart}
& \cite{arocena2015bart,mahdavi2019reds,mahdavi2019raha,mahdavi2020baran,ni2024automatic,chen2025auto,ni2025zeroed,wang2026tabclean} \\

\addlinespace[2pt]
Soccer
& \cite{rammelaere2018explaining}
& (200,000, 10) & 2,000,000 & 31,296 & 1.56\%
& Synthetically injected using BART~\cite{arocena2015bart}
& \cite{mahdavi2019reds,heidari2019holodetect,chen2025auto,liu2025tableeg} \\

\addlinespace[2pt]
Adult
& \cite{rammelaere2018explaining}
& (97,684, 11) & 1,074,524 & 1,062 & 0.10\%
& Synthetically injected using BART~\cite{arocena2015bart}
& \cite{heidari2019holodetect,eduardo2020rvae,chen2025auto} \\

\bottomrule
\end{tabular}%
}
\end{table*}

It is known in the literature that achieving both high precision and high recall in data cleaning is difficult on diverse tables~\cite{abedjan2016detecting, wang2019unidetect}. Achieving high precision is hard because of the rarity of errors {\textbf{(C1)}}, causing a severe class imbalance between clean/erroneous cells, with the vast majority of cells (say 99\%) containing no errors. Consider an algorithm $A$ with perfect recall that catches every true error (1\% of cells). Even if $A$ has a very low false-positive rate of 1\% on the clean cells, its precision drops to roughly only 50\% ($\approx\frac{1\%}{1\% + 1\%}$), a level unacceptably low for many applications.

Conversely, algorithm $A$ can improve precision by being more conservative and abstaining on unfamiliar or uncertain values (e.g., the uncommon names in Figure~\ref{fig:spelling-verification}), but this significantly lowers recall, since tables contain a large amount of unfamiliar content, as discussed in {\textbf{(C2)}}. 

\textbf{Existing benchmarks are small, often with synthetic errors.}
Like in any predictive problem, good benchmarks are essential for measuring progress and comparing algorithms. For a good data cleaning benchmark, it not only needs to have \underline{\textbf{(R1)} high accuracy}, meaning every labeled error must be a true error, which is to be expected;  it must also have \underline{\textbf{(R2)} high coverage}, or \emph{all} errors present in $\mathbf{T}$ must be comprehensively labeled, with few or no errors left unlabeled in benchmark tables.

While ensuring {\textbf{(R1)}} high accuracy is relatively easy as humans can
manually verify every cell labeled as an error, ensuring
{\textbf{(R2)}} high coverage is much more difficult,  as humans must
check every cell in the entire dataset for missed error labels, or otherwise unlabeled errors can unfairly penalize perfectly valid predictions from algorithms being benchmarked. Consider a
moderately sized benchmark of 100 tables -- even if each table has only 100 rows and
10 columns, that amounts to a total of 100K cells to manually check for missed errors. Given the previously discussed {\textbf{(C2)}} that many of these cells contain unfamiliar table content, it becomes prohibitively expensive for humans to verify quickly, making {\textbf{(R2)}} high coverage really hard to ensure in practice even at a small scale.

Because of the challenges in ensuring high coverage at scale, the data cleaning literature has historically relied on a small
number (\textasciitilde 10) of benchmark tables. Table~\ref{tab:benchmark-taxonomy} summarizes commonly-used benchmark tables in the literature, where many have synthetically-injected errors rather than naturally occurring ones (to be reviewed in detail in
Section~\ref{sec:related}). 

While these benchmarks are clearly useful in the absence of better alternatives, they carry several important risks, such as: \underline{(1) over-fitting to a handful of tables}, when only \textasciitilde 10 tables are used; \underline{(2) reliance on less realistic errors}, often produced by hand-written rules that are prone to over-fitting (e.g., errors in the \code{Hospital} dataset were created synthetically by inserting many random ``\code{x}'' characters into table cells~\cite{rekatsinas2017holoclean, mahdavi2019raha}, which is not entirely realistic and easy for ML algorithms to over-fit); and \underline{(3) over-representation of certain errors}, when the same type of errors are injected repeatedly in the same table (e.g., the \code{Hospital} dataset contains only one type of error, which is the randomly-inserted ``\code{x}'').


\textbf{\at: A first large-scale benchmark with real errors in real tables and quality guarantees.} We aim to substantially change the landscape of benchmarking for data cleaning, by developing large-scale benchmarks with real, naturally-occurring errors.

In this work, we present \at, a benchmark built by  comprehensively labeling 1,000 real tables, with 
500 relational tables and 500 spreadsheet tables. Of the   \CBPopulationCells{} total table cells in these tables, 1,409 are labeled as errors that occur in \CBErrorTables{} tables. This gives a cell-level error rate of $0.4\%$ and a table-level error rate of $16.8\%$, in line with past estimates of error rates in real tables~\cite{panko2008spreadsheet,ziemann2016gene}.


To reach this scale, it is prohibitively expensive to manually label each and every table cell (to ensure no missed errors).
Our key insight is that today’s frontier LLMs have advanced to the point where, by querying them repeatedly on every table, and by targeting specific types of errors separately (e.g., misspellings, formatting, etc.), LLMs can exhaustively flag every potentially erroneous cell as a candidate for human inspection, with few or no missed errors, which we validate both statistically and empirically (Section~\ref{sec:construction}).

Although LLMs still cannot reliably distinguish subtle cases (e.g., uncommon values vs. genuine errors like in Figure~\ref{fig:FP-example}), once they are reliable enough to flag all potential errors for human inspection after repeated queries,  that can already drastically reduce the amount of manual labeling work by orders of magnitude, given the sparsity of real errors,
making it finally feasible to label at the scale of 1,000 tables. 

We model the repeated LLM querying process using statistical models, such as those for species estimation~\cite{bunge1993estimating}, so that we can stop repeated queries adaptively on each table at a suitable time in a principled manner, with explicit stopping guarantees based on probabilistic estimates of candidate coverage in each table. 

By combining principled LLM querying to flag all possible errors, with extensive manual verification, we argue that it is finally possible to create a large-scale benchmark, with real errors exhaustively labeled in real tables. We create the first such benchmark, \at, to systematically evaluate existing data cleaning algorithms.

\textbf{Contributions.} We make the following contributions:
\begin{itemize}[leftmargin=*,nosep]
\item We built the first large-scale benchmark with naturally occurring real errors in real tables, greatly improving resources available in research to evaluate data cleaning algorithms.
\item We design principled methods that combine repeated LLM queries with statistical modeling, and human labeling, to finally make it feasible to label real errors at scale, with precise quality guarantees.
\item Our new benchmark allows us to systematically evaluate the performance of existing data cleaning methods on real-world tables, including academic algorithms, commercial systems (e.g., Microsoft Excel and Google Sheets), as well as LLM-based methods using frontier models. We present an extensive experimental evaluation across 20+ representative methods.
\end{itemize}

\noindent \at data, as well as the labeling system we built to facilitate labeling tabular data, are available for future research. 

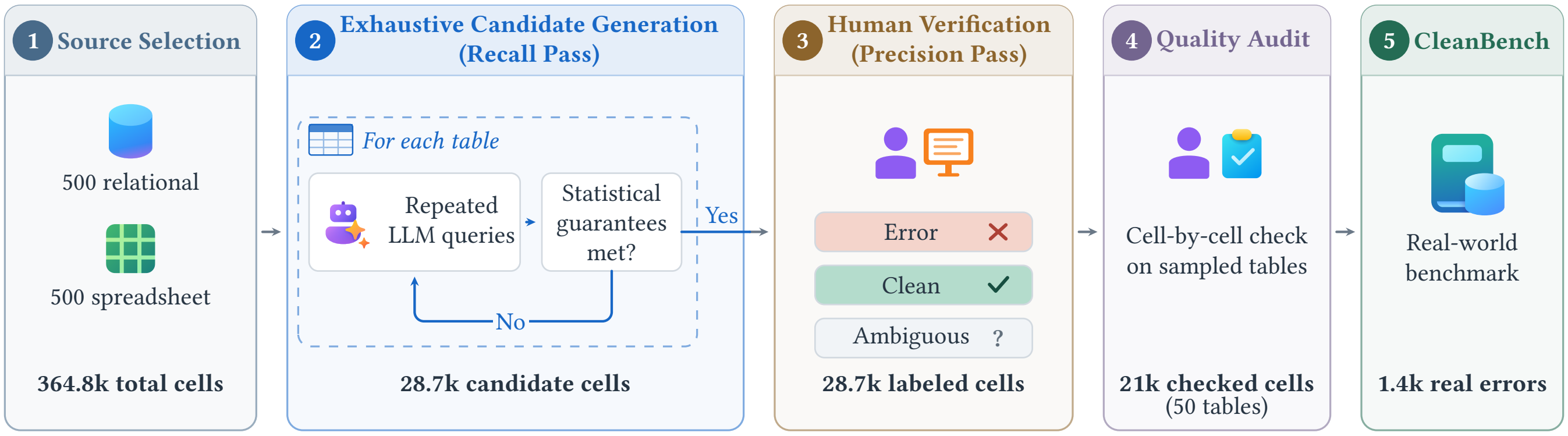
\begin{figure*}[t]
\vspace{-5mm}
\centering
\begingroup
\renewcommand{\cbfigurefont}{\rmfamily\fontsize{8bp}{9.6bp}\selectfont}
\begin{minipage}{\textwidth}
\centering
\begingroup
\renewcommand{\cbfigurefont}{\rmfamily\fontsize{8bp}{9.6bp}\selectfont}
\cbfigurefont
\definecolor{cbExampleInk}{HTML}{263442}
\definecolor{cbExampleMuted}{HTML}{626f7c}
\definecolor{cbExampleArrow}{HTML}{6a7887}
\definecolor{cbExampleNew}{HTML}{1767c6}
\definecolor{cbExampleFocus}{HTML}{1767c6}
\definecolor{cbExampleFocusFill}{HTML}{edf4ff}
\definecolor{cbExampleHeader}{HTML}{f1f4f7}
\definecolor{cbExampleFrame}{HTML}{778796}
\definecolor{cbExampleGrid}{HTML}{d2d9e0}
\definecolor{cbExampleError}{HTML}{f4d4cb}
\definecolor{cbExampleErrorAccent}{HTML}{ad4135}
\definecolor{cbExampleErrorEdit}{HTML}{df8e7e}
\definecolor{cbExampleRepair}{HTML}{b4dccc}
\definecolor{cbExampleRepairInk}{HTML}{174e40}
\definecolor{cbExampleRepairEdit}{HTML}{69b79b}
\definecolor{cbSourceInk}{HTML}{486A89}
\definecolor{cbReviewInk}{HTML}{8C642C}
\definecolor{cbAuditInk}{HTML}{73658F}
\definecolor{cbBenchmarkInk}{HTML}{246C54}
\definecolor{cbReviewerPerson}{HTML}{8E5CF2}
\definecolor{cbReviewerScreen}{HTML}{F7811E}
\usetikzlibrary{arrows.meta}
\begin{tikzpicture}[x=1bp,y=.9bp,font=\cbfigurefont,text=cbExampleInk,
  every node/.style={inner sep=0,outer sep=0},
  flow/.style={-{Stealth[length=3bp,width=2.7bp]},draw=cbExampleArrow,
    line width=.8bp,line cap=round,line join=round},
  card/.style={fill=white,draw=cbExampleGrid,line width=.5bp,rounded corners=3bp}]
\path[use as bounding box] (0,22) rectangle (504,176);
\foreach \stageleft/\stageright/\ink/\stagenumber/\stagetitle/\titlealign in {
  1/82/cbSourceInk/1/Source Selection/left,
  92/239/cbExampleFocus/2/{Exhaustive Candidate Generation\\(Recall Pass)}/center,
  249/345/cbReviewInk/3/{Human Verification\\(Precision Pass)}/center,
  355/428/cbAuditInk/4/Quality Audit/left,
  438/503/cbBenchmarkInk/5/CleanBench/left} {
  \filldraw[fill=\ink!4,draw=\ink!55,rounded corners=5bp,line width=.6bp]
    (\stageleft,23) rectangle (\stageright,175);
  \begin{scope}
    \clip[rounded corners=5bp] (\stageleft,23) rectangle (\stageright,175);
    \fill[\ink!11] (\stageleft,150) rectangle (\stageright,175);
  \end{scope}
  \draw[\ink!35,line width=.45bp] (\stageleft,150)--(\stageright,150);
  \fill[\ink] (\stageleft+9,162.5) circle (6.5bp);
  \node[text=white,font=\cbfigurefont\bfseries] at (\stageleft+9,162.5) {\stagenumber};
  \node[anchor=west,align=\titlealign,text=\ink,font=\cbfigurefont\bfseries]
    at (\stageleft+17,162.5) {\stagetitle};
}
\foreach \stageleft/\stageright in {84/90,241/247,347/353,430/436}
  \draw[flow] (\stageleft,94)--(\stageright,94);

\node at (41.5,130) {\includegraphics[width=21bp]{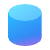}};
\node at (41.5,112) {500 relational};
\node at (41.5,88) {\includegraphics[width=21bp]{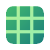}};
\node at (41.5,70) {500 spreadsheet};
\node[font=\cbfigurefont\bfseries] at (41.5,40) {364.8k total cells};

\begin{scope}[xshift=6bp]
\filldraw[card] (93,80) rectangle (161,115);
\node at (104,97.5) {\includegraphics[width=17bp]{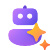}};
\node[align=center] at (139,97.5) {Repeated\\LLM queries};
\draw[cbExampleFocus!55,dashed,line width=.6bp,rounded corners=4bp]
  (89.5,53) rectangle (218,135);
\begin{scope}[shift={(93,121.5)},scale=.78,line width=.45bp]
  \fill[cbExampleFocus!80] (0,10.5) rectangle (18,14);
  \draw[cbExampleFocus!45] (0,7) -- (18,7) (0,3.5) -- (18,3.5)
    (6,0) -- (6,10.5) (12,0) -- (12,10.5);
  \draw[cbExampleFocus,rounded corners=.8bp] (0,0) rectangle (18,14);
\end{scope}
\node[anchor=west,text=cbExampleFocus,font=\cbfigurefont\itshape] at (110,127) {For each table};
\filldraw[card] (168,80) rectangle (213,115);
\node[align=center] at (190.5,97.5) {Statistical\\guarantees\\met?};
\draw[flow,draw=cbExampleFocus] (163,97.5)--(166,97.5);
\draw[draw=cbExampleFocus,line width=.8bp,line cap=round] (213,94)--(235,94);
\node[text=cbExampleFocus] at (226,100) {Yes};
\draw[flow,draw=cbExampleFocus,rounded corners=3bp]
  (190.5,80)--(190.5,62)--(127,62)--(127,78);
\node[fill=cbExampleFocus!4,inner sep=1bp,text=cbExampleFocus] at (158,62) {No};
\node[font=\cbfigurefont\bfseries] at (159.5,40) {28.7k candidate cells};
\end{scope}

\begin{scope}[xshift=9bp]
\begin{scope}[shift={(288,122)}]
  \fill[cbReviewerPerson] (-9,5.2) circle (3.8bp);
  \fill[cbReviewerPerson,rounded corners=1bp] (-15.5,-9) -- (-15.5,-4.5)
    .. controls (-15.5,0.2) and (-2.5,0.2) .. (-2.5,-4.5) -- (-2.5,-9) -- cycle;
  \fill[cbReviewerScreen,rounded corners=1.5bp] (0,-4) rectangle (16,9);
  \fill[white,rounded corners=.6bp] (1.6,-2.4) rectangle (14.4,7.4);
  \draw[cbReviewerScreen!70,line width=.9bp,line cap=round]
    (3.6,5) -- (12.4,5) (3.6,2.5) -- (10.4,2.5) (3.6,0) -- (11.6,0);
  \fill[cbReviewerScreen] (7,-7) rectangle (9,-4);
  \fill[cbReviewerScreen,rounded corners=.6bp] (4.5,-8.2) rectangle (11.5,-7);
\end{scope}
\foreach \y/\word/\verdictcolor in {94/Error/cbExampleError,75/Clean/cbExampleRepair,56/Ambiguous/cbExampleHeader} {
  \filldraw[card,fill=\verdictcolor] (253,\y-7) rectangle (323,\y+7);
  \node at (284,\y) {\word};
}
\begin{scope}[line width=1.1bp,line cap=round,line join=round]
  \draw[cbExampleErrorAccent] (309.5,91.5)--(314.5,96.5) (309.5,96.5)--(314.5,91.5);
  \draw[cbExampleRepairInk] (309.2,75.2)--(311.2,72.8)--(315,77.6);
  \node[text=cbExampleMuted,font=\cbfigurefont\bfseries] at (312,56) {?};
\end{scope}
\node[font=\cbfigurefont\bfseries] at (288,40) {28.7k labeled cells};
\end{scope}

\begin{scope}[shift={(391.5,122)}]
  \fill[cbReviewerPerson] (-9,5.2) circle (3.8bp);
  \fill[cbReviewerPerson,rounded corners=1bp] (-15.5,-9) -- (-15.5,-4.5)
    .. controls (-15.5,0.2) and (-2.5,0.2) .. (-2.5,-4.5) -- (-2.5,-9) -- cycle;
  \node at (8,0) {\includegraphics[height=19bp]{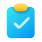}};
\end{scope}
\node[align=center] at (391.5,86.5) {Cell-by-cell check\\on sampled tables};
\node[font=\cbfigurefont\bfseries] at (391.5,40) {21k checked cells};
\node at (391.5,31) {(50 tables)};

\node at (470.5,115) {\includegraphics[width=29bp]{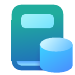}};
\node[align=center] at (470.5,85) {Real-world\\benchmark};
\node[font=\cbfigurefont\bfseries] at (470.5,40) {1.4k real errors};
\end{tikzpicture}
\endgroup\par

\end{minipage}
\endgroup
\caption{Overview of \at construction}
\label{fig:construction-workflow}
\end{figure*}
\section{Related Work}
\label{sec:related}

\hspace*{\parindent}\textbf{Exact data cleaning for data analytics vs. Statistical cleaning for ML}. 
Depending on target applications, there are two main lines of existing work in data cleaning, where one focuses on fixing each and every erroneous cell in a table, with downstream applications in data analytics (where all data values are expected to be correct in an exact sense)~\cite{cleandata-survey-1, cleandata-survey-2, wang2019unidetect, huang2018auto, chen2025auto, yakout2013don, rekatsinas2017holoclean, uniclean2025, fan2008conditional, chiang2011unified, chu2013holistic, dallachiesa2013nadeef, llunatic2013, khayyat2015bigdansing, katara2015, rezig2021horizon}, while the other focuses on cleaning data for ML applications, where statistical utility (e.g., improved downstream ML models) is measured over exact cell-by-cell correctness~\cite{krishnan2016activeclean, krishnan2017boostclean, li2021cleanml}.

In this work, we focus on the ``exact data cleaning'' scenario for data analytics, which is important in many practical applications such as spreadsheet software (Excel and Google Sheets). We measure exact cell-by-cell correctness, which, unlike statistical cleaning, can be measured independently of downstream ML modeling.

\textbf{Existing data cleaning benchmarks.}
Data cleaning is a long-standing challenge in data management, but given the difficulty in comprehensively labeling all errors in a table, existing work relies on a small number of benchmark tables.

Table~\ref{tab:benchmark-taxonomy} lists 9 benchmarks (each with 1 table only), frequently used in existing data cleaning research, which we review below: 

\underline{Tables with ``real errors''
(some on synthetically generated tables)}.
While the first 5 benchmark datasets in the table fall in the category of ``real errors'', some of the underlying data is synthetically constructed (as opposed to naturally occurring), to intentionally create errors. 
For example, the ``\code{Flights}'' dataset shown in the first row is constructed by merging flight information from 38 different sources~\cite{li2012truth}, to intentionally create inconsistency  (e.g., source-1 has the arrival time of a flight as ``\code{10:30 am}'', while source-2 may record the same as ``\code{10:31 am}'', thereby creating inconsistency). Although labels can then be constructed this way automatically, by using one underlying source as the ground-truth, this creates an exceedingly large number of inconsistencies (present in 29\% of cells), with no other types of errors beyond inconsistency. 
Other benchmarks, such as ``\code{Movies}'' in the second row of the table, are constructed similarly.

Other datasets in this category, such as ``\code{Rayyan}'' and ``\code{Food}'', are manually labeled using select sub-samples of rows (in order to reduce the manual labeling effort required to identify all possible errors, as discussed earlier).

\underline{Tables with ``synthetic errors''}.
The bottom half of Table~\ref{tab:benchmark-taxonomy} shows 4 commonly-used datasets, with synthetically-injected errors based on deterministic rules, so that no manual labeling is required and labels can be automatically generated. Because of the synthetic nature of the injected errors, they may not always realistically represent naturally occurring errors -- for instance, the ``\code{Hospital}'' dataset injects synthetic spelling errors by repeatedly inserting the same letter ``\code{x}'' into many different cells~\cite{mahdavi2019raha, rekatsinas2017holoclean}, making such issues easy for algorithms to detect and overfit to (in fact, even a simple rule that flags any cell with ``\code{x}'' as an error can easily ``over-fit'' on this dataset, with 99.8\% precision).

The use of a small number of benchmark tables, together with synthetically-injected errors or synthetically-constructed datasets, creates the risk of algorithms overfitting on a small set of errors that are not entirely representative of real and naturally-occurring errors, making it hard to judge the real-world effectiveness of different algorithms.

\underline{Partially-labeled benchmarks via ``pooling''}.
Prior work also attempts to benchmark a broader collection of tables. Auto-Detect~\cite{huang2018auto} and later MaTElDa~\cite{ahmadi2025matelda} used ``pooling'' from labeling IR ranking~\cite{zobel1998reliable}, to ``pool'' or union top-$N$ error predictions from a set of $K$ algorithms being evaluated on real tables, and then only label the union of this subset of top predictions.

While ``pooling'' allows evaluations beyond a small number of tables, its labels are tied to a specific set of $K$ algorithms, and cannot be reused to evaluate new algorithms (as new predictions not previously labeled in a previous ``pool'' can be produced), which therefore does not generate reusable benchmarks to continuously evaluate progress of new data cleaning research.

\underline{Benchmarks for missing cell prediction}. Predicting values for missing cells in tables is a closely-related task~\cite{liu2026auto, yang2025data}, which we do not consider in \at, as it is often easy to generate realistic benchmarks for missing-cell prediction (e.g., by masking random cells in real tables and using the masked cell values as the ground-truth for predictions~\cite{liu2026auto}). 

\textbf{Existing data cleaning methods.}
We give a brief overview of representative classes of methods, in the area of unsupervised data cleaning. We refer readers to additional surveys such as~\cite{cleandata-survey-2,cleandata-survey-1,ilyas2019cleaning} for a more comprehensive review of additional methods, such as data cleaning requiring user-provided labels or other forms of input.

\underline{Constraint-based methods}. There is a large body of methods using constraints, such as functional-dependencies or denial constraints, to perform data cleaning~\cite{fan2008conditional,chiang2011unified,beskales2013relative,han2026autorelate,chu2013holistic,dallachiesa2013nadeef,khayyat2015bigdansing,rekatsinas2017holoclean,giannakopoulou2020daisy,rezig2021horizon}. While such methods may be effective on select benchmarks (e.g., in Table~\ref{tab:benchmark-taxonomy}),
we find in our large-scale evaluation that these methods may have limited effectiveness on naturally-occurring errors in real tables, where existing forms of constraints have limited coverage.


\underline{Commercial systems}. Given the importance of automated data cleaning in tabular data, 
commercial systems like Microsoft Excel~\cite{excel-clean-data} and Google Sheets~\cite{google-smart-cleanup} have recently added features to automatically clean data for spreadsheet users. Such features scan user tables and can generate proactive suggestions (as suggestion cards on the side pane) for users to review and accept, thereby democratizing data cleaning for the masses. 

\underline{LLM-based methods}. LLMs are shown to be effective on diverse tasks, including table-oriented tasks such as data cleaning~\cite{li2024table, brown2020language}. Rapid advances in LLM capabilities in recent years have made these models strong contenders for automated data cleaning. We explore their effectiveness in our experimental evaluation using \at.

\underline{Machine Learning (ML)-based methods}.
Data cleaning methods based on traditional Machine Learning (ML) typically require labeled training data for \emph{each individual table}~\cite{mecca2024bunni, neutatz2019ed2, yakout2011guided, mahdavi2020baran, heidari2019holodetect}. We consider such methods currently out of scope for evaluation using \at, as real errors are rare in real tables (we observe a mean of only $1.41$ errors per table, in tables averaging $364$ cells), such that asking users to identify sparse errors and provide them as training labels can become challenging if not impractical in such settings.
\section{\at: Construction}
\label{sec:construction}

We will first give an overview of the benchmark construction process, before describing each step in detail in this section.

\subsection{Overview}\label{sec:construction:overview}

Figure~\ref{fig:construction-workflow} gives an overview of the main steps in our benchmark construction process, which systematically combines repeated LLM queries and human verification, to scale labeling to 1000 real tables 
with precise quality guarantees.


In step \circled{1} \underline{Source selection}, we first randomly sample 500 real relational tables and 500 spreadsheet tables from public sources to ensure data tables used in the benchmark are diverse and representative, and that they contain real errors in the wild. There are a total of 364.8k cells from these 1000 tables.
(Section~\ref{sec:construction:data}). 

Next, in step \circled{2} \underline{Exhaustive candidate generation (recall pass)}, we leverage the observation that while today's LLMs still cannot fully understand the nuance of tables and be 100\% accurate in detecting errors, they are already very good at exhaustively \emph{flagging all cells that are potentially erroneous}, when we repeatedly query LLMs on the same table $T$ until statistical convergence (we perform principled statistical reasoning adaptively on each $T$, and stop repeated queries only when the chance of missing any unknown errors in $T$ is diminishingly small).

Because this is set up as a recall-oriented step,  we refer to it as the ``recall pass'', where the goal is to not miss any potentially erroneous cells (as outlined in \textbf{R2} of the introduction). 
This LLM-assisted exhaustive candidate generation step reduces the 364.8k original table cells significantly to 28.7k cells after this pass, making it possible to manually verify only these candidate cells, with only a small bounded probability of false negatives that we validate both theoretically and empirically (Section~\ref{sec:construction:candgen}).


In step \circled{3} \underline{Human verification}, which we also refer to as the ``precision pass'', human labelers carefully inspect each of the 28.7k candidate cells that are potentially erroneous, using a labeling system we develop (Figure~\ref{fig:verification-interface}) that combines the original table context with multiple pieces of external evidence (e.g., web search results like in  Figure~\ref{fig:FP-example}), to reach a final labeling decision (Section~\ref{sec:construction:labels}).



Finally, in \circled{4} \underline{Quality audit}, we perform an extensive review of the annotated labels, by sampling tables and having reviewers independently inspect each and every cell exhaustively in these tables (without leveraging LLMs), to cross-check label quality and verify that no or very few errors are missed 
(Section~\ref{sec:construction:audit}).



\begin{table}
\centering\cbtablefont
\caption{Statistics across benchmark construction steps.}
\vspace{0pt}
\label{tab:corpus}
\label{tab:steps}
\setlength{\tabcolsep}{3pt}
\begingroup
\setlength{\tabcolsep}{2pt}
\begin{tabular}{@{}l|r|rr@{}}
\toprule
Statistic & Total & Relational & Spreadsheet \\
\midrule
\circled{1}: Total input tables & 1,000 & 500 & 500 \\
\circled{1}: Total input cells & 364,804 & 142,459 & 222,345 \\ \hline
\circled{2}: Candidate tables flagged for review & 697 & 259 & 438 \\
\circled{2}: Candidate cells flagged for review & 28,745 & 7,184 & 21,561 \\ \hline
\circled{3}: Tables labeled to contain errors & 168 & 44 & 124 \\
\circled{3}: Cells labeled as errors & 1,409 & 347 & 1,062 \\
\circled{3}: Error / per cell & 0.0039 & 0.0024 & 0.0048 \\
\circled{3}: Error / per table & 1.41 & 0.69 & 2.12 \\
\bottomrule
\end{tabular}
\endgroup
\end{table}

\textbf{Types of errors.} We now give an overview of error types used in our benchmark, as we additionally tag each instance of cell error with an ``error type'' to enable additional downstream analysis of benchmark results. We use three broad error types: spelling,
formatting, and inconsistency, described below.\footnote{Prior studies also propose more fine-grained taxonomies for errors, such as classifying errors based on the cause of errors (e.g., OCR scan errors vs. typo errors)~\cite{bhadauria2026catalog}. In the absence of such information for real errors in real tables, we adopt a coarse-grained classification for error types that are less subjective and easier to ascertain.}
\footnote{We note that the three error types are not always mutually exclusive, as a misspelled name in a cell can sometimes cause additional cross-column inconsistency, so a cell may be tagged with more than one error-type.}

\begin{figure}[t]
\centering
\includegraphics[trim=0bp 2.5bp 0bp 0bp,clip,width=\columnwidth]{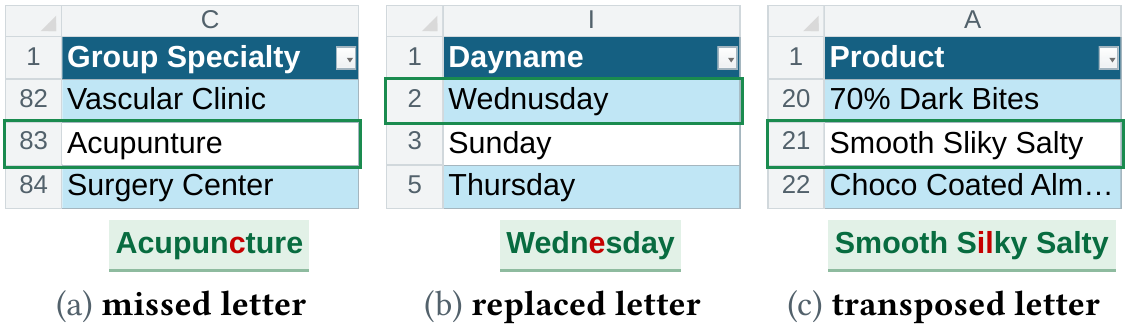}
\caption{Real examples of spelling errors in \at}
\label{fig:benchmark-examples}
\label{fig:spelling-examples}
\par\vspace{4pt}
\includegraphics[trim=0bp 2.5bp 0bp 0bp,clip,width=\columnwidth]{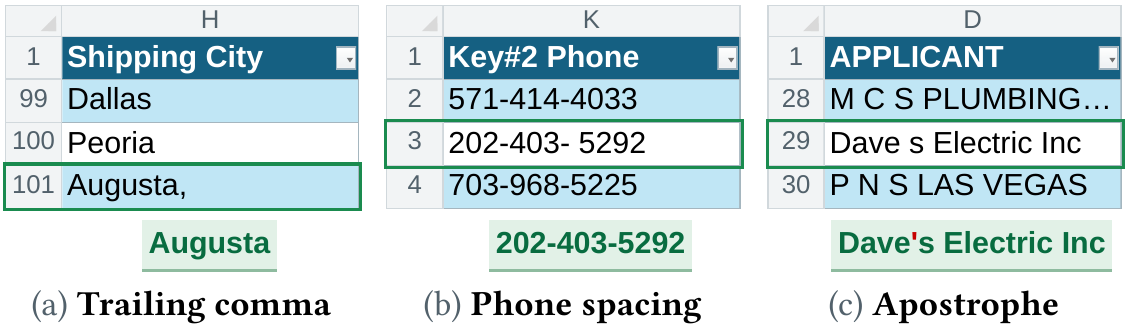}
\caption{Real examples of formatting errors in \at}
\label{fig:formatting-examples}
\end{figure}

\begin{figure}[t]
\centering
\includegraphics[trim=0bp 2.5bp 0bp 0bp,clip,width=\columnwidth]{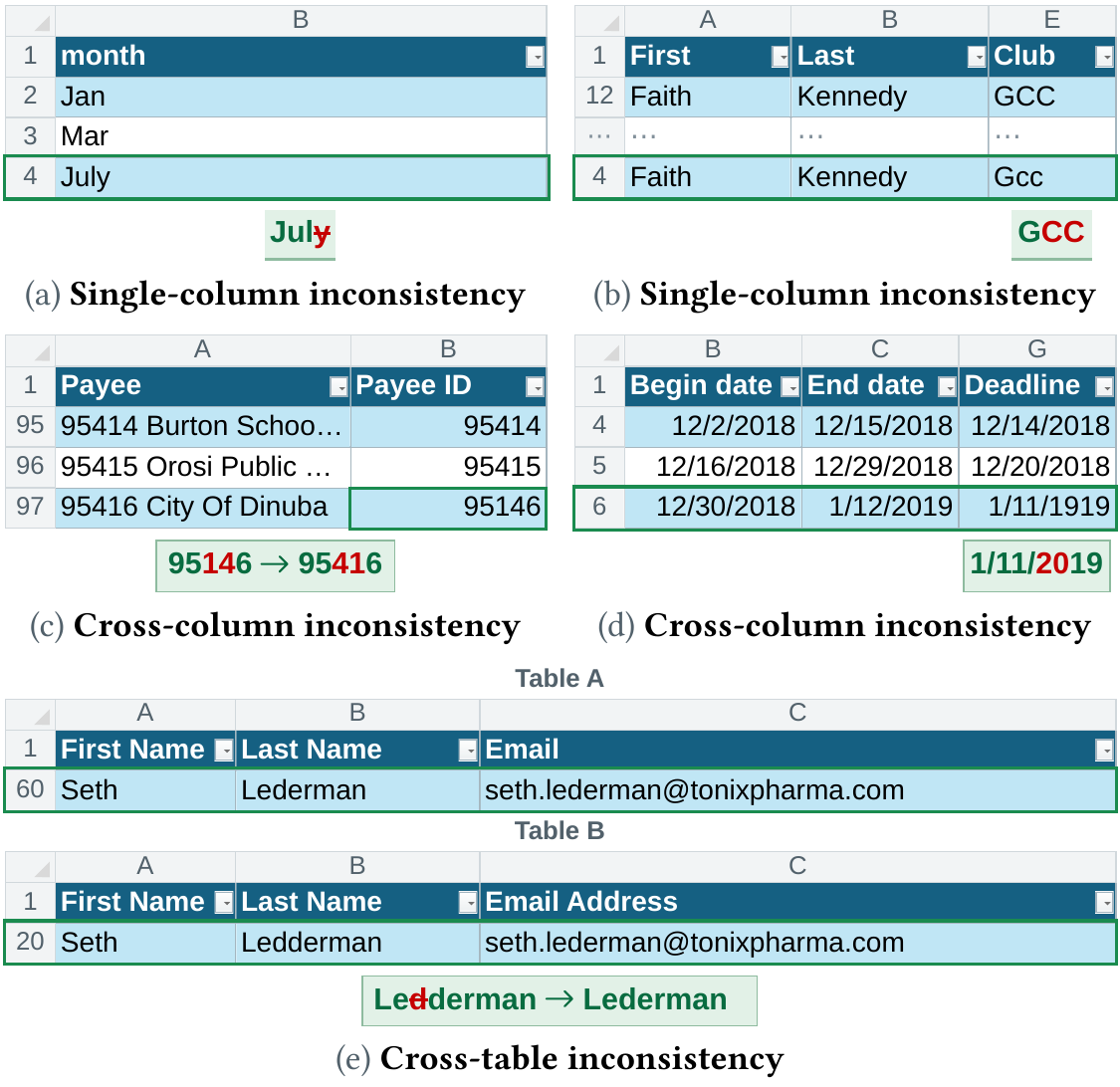}
\caption{Real examples of inconsistency errors}
\label{fig:inconsistency-values}
\label{fig:inconsistency-relations}
\end{figure}

\underline{Spelling.}
Spelling errors are an intuitive type of error, where cell values are spelled incorrectly in a table context. Figure~\ref{fig:spelling-examples} shows examples of real spelling errors we encountered in \at, with missed, replaced, and transposed letters, respectively.

Note that because tables can often carry unfamiliar or domain-specific content, a determination of misspelled vs. correct values is not always trivial and may require additional evidence from external sources, as shown in Example~\ref{fig:FP-example}.

\underline{Formatting.}
A formatting error is another intuitive type of error, due to violations of formatting conventions in punctuation or spacing. Figure~\ref{fig:formatting-examples} shows examples of real formatting issues in \at, with each involving different punctuation.


\underline{Inconsistency.} 
Inconsistency is a broad type of error, covering cell values in a table that are inconsistent in (1) single-column, (2) cross-column, and (3) cross-table context.

\emph{\underline{(1) Single-column inconsistency}} arises when a value in a cell is inconsistent with other values in the same column, as shown in Figure~\ref{fig:inconsistency-values}(a) where ``\code{July}'' is inconsistent with all remaining values in the column that use 3-letter month abbreviations, and in Figure~\ref{fig:inconsistency-values}(b) where a single ``\code{Gcc}'' is inconsistent with many other upper-cased ``\code{GCC}'' in the same column.

Single-column inconsistency also includes cases involving numerical outliers (abnormally large or small values in a column), or misaligned column values (e.g. with categorical values mixed in a numerical column due to parsing errors), etc. 

\emph{\underline{(2) Cross-column inconsistency}} arises when a cell value is inconsistent with values in other columns, as shown in Figure~\ref{fig:inconsistency-values}(c), where the first part of column ``\code{Payee}'' is supposed to match values in  ``\code{Payee ID}'', which, however, is violated in the last row; and in  Figure~\ref{fig:inconsistency-values}(d), where the value ``\code{1/11/1919}'' is anomalous and violates relationships implicit in the table (e.g.,  ``\code{Deadline}'' has to be between ``\code{Begin date}'' and ``\code{End date}'').
Traditional multi-column constraints such as Functional Dependency and Denial Constraints are usually in this category.\footnote{Some cross-column inconsistencies, such as the one in Figure~\ref{fig:inconsistency-values}(c), are more subtle and cannot be captured by traditional constraints.}

\emph{\underline{(3) Cross-table inconsistency}} arises when a cell value in one table becomes inconsistent with values in another table from the same source (e.g., spreadsheet tables in the same ``\code{.xlsx}'' file or relational tables in the same databases are considered ``same source'').

Figure~\ref{fig:inconsistency-values}(e) shows such a real example in our benchmark, where the relevant row appears in two separate spreadsheet tables, from within the same file, with matching ``\code{email}'' and ``\code{first-name}'', but with ``\code{last-names}'' that differ by one character. We holistically check all tables from within the same source for possible cross-table inconsistencies.

We note that single-column / cross-column / cross-table inconsistencies are not meant to be mutually exclusive, as one erroneous cell can manifest itself as violating more than one type of inconsistency at the same time (e.g., both single-column and cross-column like in the case of Figure~\ref{fig:inconsistency-values}(d)). We therefore group all forms of inconsistencies in one category, without breaking them down as separate categories.

\subsection{Source Selection}
\label{sec:construction:data}

We are now ready to explain how \at is built step-by-step.

To ensure \at represents real tables and naturally occurring errors in the wild, in step \circled{1} source selection shown in Figure~\ref{fig:construction-workflow}, we sample two types of tables from web sources: (1)  500 relational tables extracted from Business Intelligence models (``\code{.pbix}'' files), and (2) 500 spreadsheet tables from spreadsheet workbooks (``\code{.xlsx}'' files), with similar tables de-duplicated to maintain diversity.

We sample from tables 
\iftoggle{full}
{ 
    in English
}
{}
that do not contain an exceedingly high number of empty cells (tables with more than 30\% empty cells are excluded, as we find their table semantics often become unclear). In order to prevent skewed representation from large tables, and to make careful manual inspection of entire tables possible, we sample the first 100 rows from each table for labeling. 

We preserve the original table source metadata to ensure that multi-table errors can also be identified (e.g., Figure~\ref{fig:inconsistency-values}(e)), by linking tables from the same source (e.g., spreadsheet tables  from the same workbook file, or relational tables from the same database). 

\textbf{Stage output}.
A total of 1000 tables are selected to move to the next stage, with 364.8k cells. Table~\ref{tab:steps} reports detailed statistics of this and other steps in the construction process.

\subsection{Exhaustive Candidate Generation}
\label{sec:construction:candgen}

Next, using the 1000 selected real tables, we reach step \circled{2} of Figure~\ref{fig:construction-workflow}, where we leverage LLMs to exhaustively flag all candidate cells that may be erroneous, based on the observation that while today's LLMs still cannot reliably tell subtle differences between uncommon values and erroneous values in table contexts, to be 100\% correct in predicting errors (e.g., Figure~\ref{fig:FP-example}), they are already very good at exhaustively catching all candidate cells that may be erroneous, especially when we repeatedly query LLMs on the same table $T$ until statistical convergence, which we will explain in detail in this section.

Because this phase is set up as a recall-oriented step, where the goal is for LLMs to catch all possible errors to ensure close to full recall, we refer to this also as the ``recall pass''. 

\textbf{LLM queries for candidate errors}. 
We use LLMs by explicitly instructing models to flag all plausible cells that may have errors (together with an explanation of the suspected error and a suggested correction), as candidates for additional human reviews.

To ensure that models can be exhaustive, we prompt LLMs to focus on one specific type of error at a time, described below: 


\underline{Spelling errors}.
For spelling errors like in Figure~\ref{fig:spelling-examples}, we query LLMs to identify all cells that may be incorrectly spelled, encouraging the model to flag all suspicious cells even if it is unsure about them, including cases in Figure~\ref{fig:FP-example} that may turn out to be false-positives.

\underline{Formatting errors}.
For formatting errors, we give examples of formatting issues like in Figure~\ref{fig:formatting-examples} as few-shot examples, and ask LLMs to identify any formatting issues involving punctuation or whitespace, including but not limited to the given examples. 


\underline{Inconsistency errors}.
Since inconsistency covers different forms of errors that manifest as (1) single-column, (2) cross-column, and (3) cross-table errors, as explained in Section~\ref{sec:construction:overview}, we give the LLM separate prompts to check each form of inconsistency, so that it can focus on a narrow category of issues and be more comprehensive in its discoveries.

\iftoggle{full}
{
    Example prompts for spelling, formatting, and the three forms of
    inconsistency appear in Appendix~\ref{appx:candidate-prompts}.
}
{
    Detailed examples and prompts we used to flag candidate errors for each type of error can be found  in~\cite{full}.
}

\textbf{Repeated queries with statistical guarantees}.
Because LLM outputs are stochastic, a single query on a table $T$ can miss possible errors. 
For each error type, we therefore perform repeated LLM queries on $T$ adaptively, and only stop when a form of statistical convergence is reached. This lets the number of LLM queries vary with the complexity of $T$, while providing a statistical  guarantee of coverage, which we describe below.




Specifically, we model an LLM's discovery of possible error cells in a table $T$, as analogous to biologists discovering new species in the wild, where statistical processes such as species estimation models~\cite{trushkowsky2013enumeration} can naturally apply. Recall that in species estimation, biologists like Darwin  would  collect samples repeatedly (e.g., traps collected over many days), and use the rate of new discoveries (species never seen before) versus re-discoveries (species already discovered) over multiple samples, to estimate how many unseen species still remain if sampling were to continue indefinitely.

This is analogous to LLM discovery of possible errors in a table -- intuitively, if repeated LLM queries are continuously re-discovering the same set of candidate cells, with no new/unseen discoveries, then the chance of seeing new discoveries will keep shrinking, until we can stop with statistical guarantees on estimated candidate coverage. On the other hand, if repeated LLM queries keep surfacing new candidate cells not discovered in previous queries, then the queries should continue until saturation.


More specifically, we use two forms of statistical estimators from the species estimation literature, (1)
\underline{Good--Turing estimator}~\cite{good1953population} that estimates the relative probability mass of unseen
candidates, and (2) \underline{Chao1 estimator}~\cite{chao1984nonparametric} that estimates the total number of unseen 
candidates in absolute terms. 



Let $S_t$ denote the number of distinct candidate cells discovered
after $t$ queries, and let $f_{t,j}$ denote the number of distinct
cells observed in exactly $j$ queries. Thus,
$S_t=\sum_{j\geq1}f_{t,j}$, whereas
$N_t=\sum_{j\geq1}j f_{t,j}$ counts candidate occurrences across
queries, including rediscoveries.
Each cell is counted at most once within a query.


We compute the Good--Turing-based score~\cite{good1953population} using the candidates observed only once to estimate the unseen
probability mass, yielding the estimation:
\begin{equation}
\label{eq:construction:gt}
\widehat p_{0,t}=f_{t,1}/\max(1,N_t).
\end{equation}

Chao1~\cite{chao1984nonparametric} instead uses the frequencies of candidates observed once and twice to estimate
the total number of candidates:
\begin{equation}
 \widehat S_t=S_t+
 \begin{cases}
  f_{t,1}^{\,2}/(2f_{t,2}), & f_{t,2}>0,\\
  f_{t,1}(f_{t,1}-1)/2, & f_{t,2}=0.
 \end{cases}
 \label{eq:construction:chao}
\end{equation}

The difference $\widehat S_t-S_t$ provides a diagnostic estimate
of remaining candidate richness.
Let $U_t$ denote the upper endpoint of the approximate
95\% log-transformed Chao1 interval computed using
\cite{chao1987estimating}. We define the relative
Chao1-based score as
\begin{equation}
 g_t=\frac{\max(0,U_t-S_t)}{\max(1,S_t)}.
 \label{eq:construction:chao-2}
\end{equation}
This score incorporates the interval's uncertainty adjustment
relative to the number of observed candidates.
We use it as a stopping diagnostic 
on the number of undiscovered true errors.


Algorithm~\ref{alg:construction} shows how these estimates combine operationally. It queries LLMs on each table $T$ and stops adaptively with guarantees of statistical coverage.
We start with a maximum query budget of $B=20$ queries for each error type on each table $T$.
At Line~\ref{line:construction:discover}, we perform a new LLM query and update all statistics based on the latest query discoveries on $T$.
At Line~\ref{line:construction:gt}
and Line~\ref{line:construction:chao} we compute the corresponding Good-Turing and Chao1 estimates, using Equations~\eqref{eq:construction:gt} and~\eqref{eq:construction:chao-2}, respectively, and check if it is safe to stop querying at Line~\ref{line:construction:stop}, by checking $
 \widehat p_{0,t}\leq\epsilon_{\mathrm{GT}}$ and $
 g_t\leq\epsilon_{\mathrm{Chao}}$, with both $\epsilon_{\mathrm{GT}}$ and $\epsilon_{\mathrm{Chao}}$ set at the  $0.05$ levels.\footnote{At Line~\ref{line:construction:stop}, we additionally require a minimum number of $t_{min}=4$ initial queries to pass before allowing early stop, and stopping-conditions to hold for $K=2$ queries before committing stop, which are safeguards above and beyond Good-Turing/Chao1.}


\iftoggle{full}
{
\begin{proposition}[Coverage of error candidates]\label{prop:coverage}
Fix a table, an error type, and a query protocol. A cell is an
\emph{error candidate} if a query flags it as a potential error of that type.
Let $q_c$ be the probability that a query flags cell $c$, and let $D_t$ be
the set of distinct cells flagged in the first $t$ queries. These cells
account for a fraction $C_t=\sum_{c\in D_t}q_c/\sum_c q_c$ of the candidate
probability mass. Write $\widehat C_t=1-f_{t,1}/N_t$ for its estimate and
$S_t=|D_t|$ for the observed candidate count. Let $U_t$ be the upper end
of the interval estimate for the total candidate count.

If Algorithm~\ref{alg:construction} stops early at query $\tau$ with
$S_\tau>0$, then
\[
\widehat C_\tau\ge 1-\epsilon_{\mathrm{GT}},\qquad
\frac{S_\tau}{U_\tau}\ge\frac{1}{1+\epsilon_{\mathrm{Chao}}}.
\]
\end{proposition}
\begin{proof}
Since each observed candidate occurs at least once, $N_\tau\ge S_\tau>0$.
At early stopping, the Good--Turing estimate of unseen mass satisfies
$\widehat p_{0,\tau}=f_{\tau,1}/N_\tau\le\epsilon_{\mathrm{GT}}$.
The estimated mass of observed candidates is its complement, so
$\widehat C_\tau=1-\widehat p_{0,\tau}\ge 1-\epsilon_{\mathrm{GT}}$.

The Chao1 criterion concerns the number of distinct candidates rather than
their probability mass. At stopping, the excess of the upper endpoint
$U_\tau$ over the observed count is at most
$\epsilon_{\mathrm{Chao}}S_\tau$. Hence
$U_\tau/S_\tau\le 1+\epsilon_{\mathrm{Chao}}$.
Since $U_\tau\ge S_\tau>0$, taking reciprocals gives
$S_\tau/U_\tau\ge 1/(1+\epsilon_{\mathrm{Chao}})$.
Both inequalities concern estimates at stopping; neither bounds the
fraction of true errors discovered.
\end{proof}

At the 0.05 thresholds, Good–Turing assigns at most 5\% of candidate-occurrence mass to unseen cells, and the Chao1 upper estimate of the total candidate count is at most 5\% above the observed count.



In an independent cell-by-cell review of 20,990 cells across 50
sampled tables (Section~\ref{sec:construction:audit}), one reviewer flagged
one additional cell, which the other judged clean. The reviewers found no
additional error that both confirmed.
}
{
    We provide a formal treatment of   statistical coverage guarantees for using Algorithm~\ref{alg:construction}, in our technical report~\cite{full} in the interest of space.

    Note that our coverage of errors is relative to errors that LLMs can discover, since even unlimited queries may still miss some true errors, which we validate empirically using an exhaustive audit in Section~\ref{sec:construction:audit}.
}





Also note that for some complex tables $T$, repeated LLM queries can use all $B$ before satisfying the stopping condition, and become \emph{budget-exhausted}. In such cases, we exhaustively review the entire $T$ manually (on top of LLM discoveries), to ensure comprehensive label coverage. We note that in practice, only 1.2\% of cases become {budget-exhausted} and require manual review.


\begin{algorithm}[t]
\caption{Adaptive LLM Queries for Candidate Gen}
\label{alg:construction}
\begingroup
\small
\DontPrintSemicolon
\SetFuncSty{texttt}
\SetCommentSty{textit}
\Input{Target table $T$; max query budget $B$; 
thresholds $\epsilon_{\mathrm{GT}},\epsilon_{\mathrm{Chao}}$}
\Output{Candidate cell locations for manual reviews}
\For{$t=1,\ldots,B$}{
  $S_t,N_t,f_{t,1},f_{t,2},U_t \gets\mathrm{LLM}(T)$\nllabel{line:construction:discover}\tcp*[l]{Update  from the latest query}
  $\widehat p_{0,t}\gets f_{t,1}/\max(1,N_t)$\nllabel{line:construction:gt}\tcp*[l]{Good-Turing for unseen probability}
  $g_t\gets\max(0,U_t-S_t)/\max(1,S_t)$\nllabel{line:construction:chao}\tcp*[l]{Relative Chao1 bound.}
\If{$\text{check-stop}(\widehat p_{0,t},~~g_t,~~\epsilon_{\mathrm{GT}},~\epsilon_{\mathrm{Chao}})$\nllabel{line:construction:stop}}{\textbf{break}\tcp*[l]{We can safely stop querying}}
}
\KwRet{all flagged cell locations}
\endgroup
\end{algorithm}

\begin{figure}[t]
\centering
\includegraphics[trim=0bp 2bp 0bp 1bp,clip,width=.9\columnwidth]{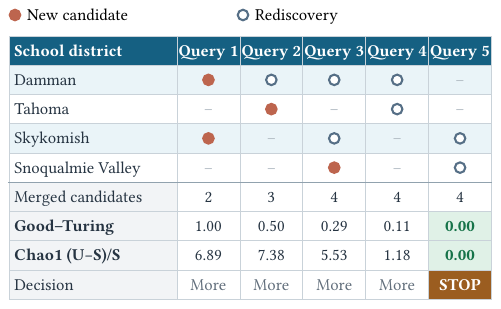}
\caption{An illustrative run of Algorithm~\ref{alg:construction}}
\label{fig:discovery-running}
\end{figure}

\begin{example}
Figure~\ref{fig:discovery-running} shows an example sequence of LLM queries for
the school names in Figure~\ref{fig:spelling-verification}. Query 1 flags
``\code{Damman}'' and ``\code{Skykomish}'', and queries 2 and 3 additionally flag
``\code{Tahoma}'' and ``\code{Snoqualmie Valley}'', resulting in four total
distinct candidates. Later, Queries 4 and 5 re-discover these items in different combinations.

We calculated the Good--Turing and Chao1 estimates as shown in the figure. With the thresholds $\epsilon_{\mathrm{GT}}=\epsilon_{\mathrm{Chao}}=0.05$
from Algorithm~\ref{alg:construction},
neither condition is met from Query 1 to Query 4.
Query 5 rediscovers the final candidate that had been seen only once (``\code{Snoqualmie Valley}''),
at which point both estimators drop to zero in this simple example, allowing us 
to stop querying. 

Human verification will later only need to check these 4 flagged items as opposed to all hundreds of school names in Figure~\ref{fig:spelling-verification}.
\end{example}

\textbf{Stage output}.
From 364.8k original table cells in 1000 tables, after this stage of repeated LLM queries, \CBDiscoveryCandidates{} unique cells are flagged as candidates across all LLM runs (7.8\% of all unique cells), 
which is a significant reduction that makes manual checking feasible, precisely because real errors are sparsely populated in real tables (despite us being very conservative and recall-oriented in LLM candidate generation). Table~\ref{tab:steps} reports detailed statistics of this step, including a breakdown between relational vs. spreadsheet tables.

\subsection{Human Verification}
\label{sec:construction:labels}

\begin{figure}[t]
\vspace{-5mm}
\centering
\includegraphics[width=\columnwidth]{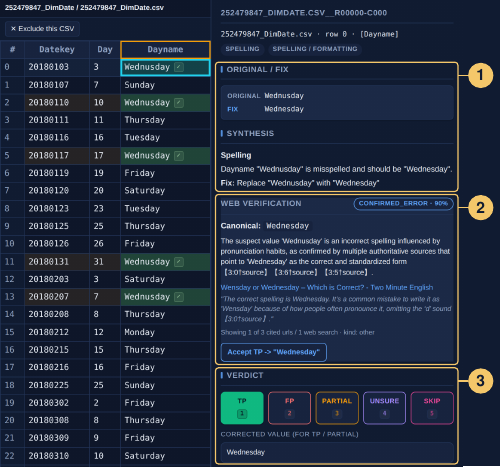}%
\caption{Labeling system for human verification: (1) shows a candidate error cell, its  explanation and suggested repair; (2) web-search results that provide additional evidence; (3) final human labels,  and corrected value in this cell.}
\label{fig:verification-interface}
\end{figure}

\begin{figure}[t]
\centering
\includegraphics[trim=0bp 0bp 0bp 1.5bp,clip,width=\columnwidth]{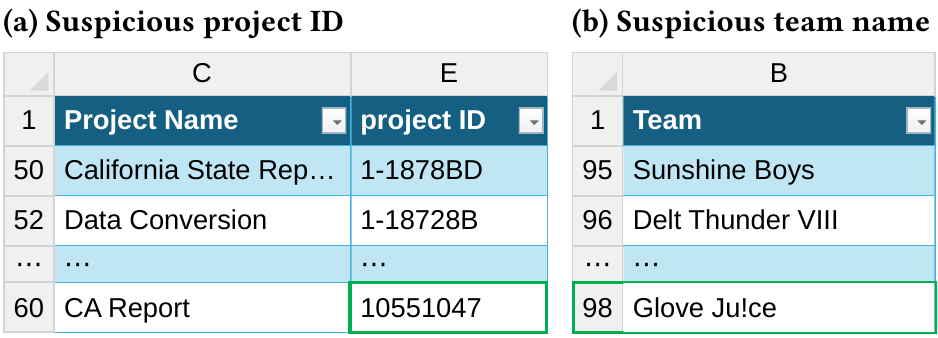}\par
\caption{Example cases labeled as ambiguous}
\label{fig:ambiguous-examples}
\end{figure}

From the 28.7k unique cells exhaustively flagged as potentially erroneous, we
reach step \circled{3} of Figure~\ref{fig:construction-workflow}, where we perform manual verification of each cell, to validate (1) whether a flagged cell is a true error; and (2) what possible repairs exist for each error cell.


\textbf{Labeling process}.
Four experts, who are researchers and practitioners experienced in data cleaning, participated in the human verification stage. Two members assigned initial labels, followed by all four members conducting extensive reviews on cases requiring further discussion, until final labels were assigned for all candidates. 

To make it easy to review and label each case with full context (e.g., surrounding table content, verification via web search results, etc.), we develop a labeling system as shown in Figure~\ref{fig:verification-interface}, which displays cells flagged as suspicious in their full surrounding table context, alongside an LLM-produced explanation of why this is an error, as well as its suggested fix (collected during the previous LLM querying step). The system also integrates web search.

In cases of doubt, human labelers can click on the ``Verify on web'' button to directly see search results (without needing to copy/paste the values in question and their surrounding context to a search engine).

Labelers’ verdicts can then be recorded as TP (true positives), FP (false positives), etc., with additional categories for uncertain cases. These cases were later resolved through discussions among the four reviewers until agreement was reached.

\textbf{Labeling results}. 
The labeled results are not just a simple black-or-white yes/no verdict -- 	each cell receives one of 3 possible labels:
\begin{itemize}[nosep, leftmargin=*]
    \item (1) \underline{\emph{Error}}: when there is convincing evidence (internally within the table or externally through web search), to establish  the cell as an error;
    \item (2) \underline{\emph{Clean}}: when the flagged cell is established to be valid;
    \item (3) \underline{\emph{Ambiguous}}: when a cell is reasonably suspicious, but evidence is insufficient to convincingly establish that it must be an error, or disagreement remains after reviewer discussions.
\end{itemize}

We note that for real tables in the wild that contain niche content that humans are unfamiliar with, an ``ambiguous'' label category is necessary. 
Figure~\ref{fig:ambiguous-examples} shows two example cases that are judged as ambiguous: in Figure~\ref{fig:ambiguous-examples}(a), while almost all cells in column E contain ``\code{project-ID}'' values that follow a specific regex pattern (a number followed by a dash followed by an alphanumeric string), row-60 is a lone exception whose \code{project-ID} is ``\code{10551047}'' that looks very different from all other values in the column. While it is plausible that this value is incorrect, 
there is no convincing evidence to establish that it must be wrong (web search reveals no information as these projects may be niche local projects with no web presence). We therefore label this case “ambiguous” so that an algorithm is neither overly penalized, nor unduly rewarded, for flagging this cell.

Figure~\ref{fig:ambiguous-examples}(b) shows another ambiguous example, where ``\code{Glove Ju!ce}'' (with an exclamation point in the middle) looks like a plausible typo, though it could equally be intentional styling,  common for team names. Web verification surfaces no evidence to confirm or rule out either possibility (as the team name may be too local to be indexed), so we label this case ``ambiguous'' as well.


\underline{Multiple possible repairs}. For cases that are judged as ``error'', we annotate acceptable repairs, allowing more than one repair for a cell. For example, in the case of Figure~\ref{fig:inconsistency-values}(b), it may be plausible to repair either \code{GCC} to \code{Gcc} or the other way around. We record both as acceptable repairs, since both may be admitted as valid repairs. 

\textbf{Stage output}.
From the 28.7k unique cells that require human review from the previous stage, this extensive manual labeling step produces final labels, where 1,409 cells are  identified as true errors, 842 as ambiguous, and the remainder as clean. Table~\ref{tab:steps} gives a more detailed breakdown of the statistics in this step.


\subsection{Final Quality Audit}
\label{sec:construction:validity}
\label{sec:construction:audit}
Finally, in step \circled{4} of 
Figure~\ref{fig:construction-workflow}, we take all labels from the previous step and perform a final quality audit to independently verify the accuracy and coverage of existing labels, by manually inspecting labels from tables sampled with stratification by error count.

Specifically, two reviewers sampled 50  tables (with a total of 20,990 cells) from the labeled benchmark, and labeled these tables cell-by-cell manually (with no LLM assistance), in order to compare and cross-check labels produced via entirely manual methods, vs. ones produced with LLM-assisted pruning (Section~\ref{sec:construction:candgen} and Section~\ref{sec:construction:labels}). 


The 50 sampled tables originally contain 273 cells labeled as errors and 110 labeled as ambiguous, when using LLM-assisted pruning. Both reviewers agreed with the benchmark labels in 380 of these 383 cases\footnote{In the remaining three cases, the reviewers disagreed with each other: one reviewer labeled them as errors, while the other considered them ambiguous.}, showing a high degree of agreement (99.22\%). 

In addition, one reviewer flagged an additional \CBCell{} as an error in the exhaustive cell-by-cell review, while the other considered it clean. This empirically validates the comprehensiveness of error coverage, even when LLM-pruning is used.



\section{\at: Benchmark Analysis}
\label{sec:problem}
\label{sec:dataset}
\label{sec:char}
\label{sec:char:distribution}
\label{sec:char:bivsweb}
Using the labeled \at, we then study the characteristics and distributions of real errors in the wild.

\begin{figure*}[!t]
\vspace{-5mm}
\centering
\begin{minipage}[t]{\columnwidth}
\vspace{0pt}
\centering
\includegraphics[width=\linewidth]{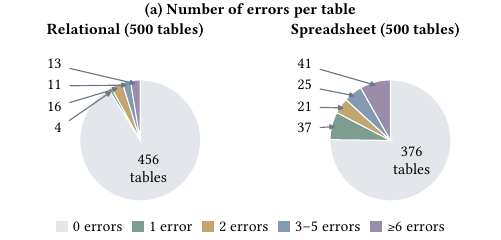}
\end{minipage}\hfill
\begin{minipage}[t]{\columnwidth}
\vspace{0pt}
\centering
\includegraphics[width=\linewidth]{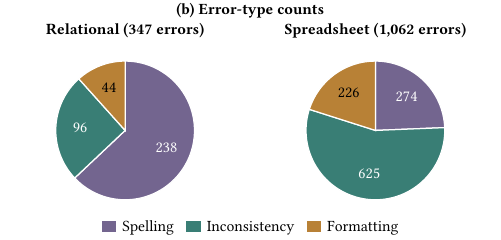}
\end{minipage}
\caption{Error distributions across  (a) tables and (b) error types.
A small fraction of cells can have more than one type of error.}
\label{fig:benchmark-overview}
\label{fig:corpus-profile}
\label{fig:support-table-dimensions}
\label{fig:error-type-distribution}

\vspace{2pt}
\begin{minipage}[t]{\textwidth}
\centering
\includegraphics[trim=0bp 1bp 0bp 2.5bp,clip,width=\linewidth]{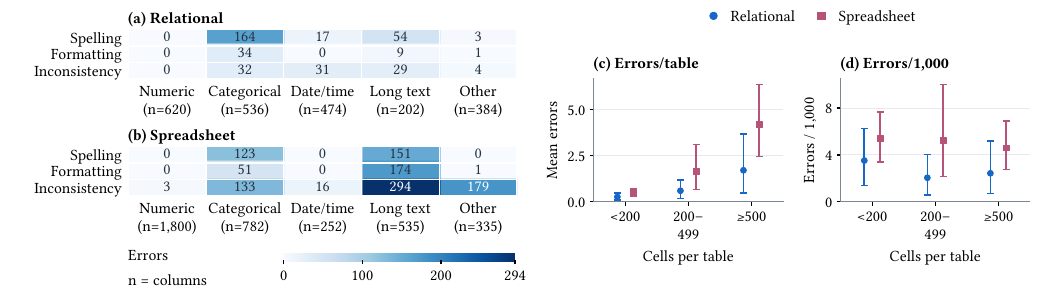}
\caption{Error distributions by (a–b) column type, (c) mean errors per table by table size, and (d) mean error density by table size.}
\label{fig:error-column-counts}
\label{fig:support-error-prevalence}
\end{minipage}
\end{figure*}

\textbf{Real errors are sparse, and concentrated in few tables}.
Figure~\ref{fig:corpus-profile}(a) shows the distribution of errors across tables, which suggests that real errors are concentrated in a small fraction of tables, with most remaining tables containing no errors -- 91.2\% and 75.2\% of relational and spreadsheet tables have no errors, respectively. 
Overall, the 1,409 labeled errors occur in just \CBErrorTables{} of the 1,000 tables.

In general, real errors are sparsely populated at both the cell and table levels, with 0.0024 / 0.0048 errors per cell for relational and spreadsheet tables, respectively; and 0.69 / 2.12 errors per table for the two, respectively, as reported in Table~\ref{tab:steps}.
Relational tables appear to be noticeably cleaner than spreadsheet tables, as these statistics would suggest.




\textbf{Distributions of error types can vary between sources.}
Figure~\ref{fig:corpus-profile}(b) breaks down cell-level errors by error types across the two sources. While relational tables are generally cleaner with fewer errors, their most common error type is spelling, which may not be entirely surprising, as an inspection reveals that many of the tables with spelling errors are likely still manually entered by humans at some point upstream.
Spreadsheet tables have substantially more inconsistency errors (6x) and formatting errors (5x) than relational tables, reflecting their more dynamic nature for ad-hoc editing. Spelling errors in spreadsheet tables are also more numerous in absolute terms.


We note that because one cell can have more than one error (e.g., a spelling error and a formatting one in the same cell), and therefore be assigned more than one error type, the sum of the error-type counts can exceed the total number of error cells.

\textbf{Error distributions vary significantly by column type.}
To understand error distributions by column types, we infer each column's type from its header and values, into \code{numeric / date-time / long-text / categorical} (where \code{categorical} is for short and repeated text).  We also have a fifth group,
\code{Other}, for identifiers/codes and other mixed or unclassified
columns. 

Figure~\ref{fig:error-column-counts}(a) and (b) show  distributions of errors by these column types, in relational and spreadsheet tables, respectively. While \code{numeric} and \code{date-time} columns are generally clean with few errors, both \code{categorical} and \code{text} columns see many more errors across all three error-types. Columns in the \code{other} type are more likely to see inconsistency errors (e.g., ID pattern inconsistency for values in the same column).


\textbf{Error incidence rates are similar across table sizes.}
Figure~\ref{fig:support-error-prevalence}(c) shows the number of errors per table across tables of different sizes, and Figure~\ref{fig:support-error-prevalence}(d) shows the same error incidence rate per 1000 cells (or error density) also across table sizes.
While we can naturally expect more errors in larger tables as shown in Figure~\ref{fig:support-error-prevalence}(c), their error incidence rate (or errors per cell) stays comparable across small and large tables, as shown in Figure~\ref{fig:support-error-prevalence}(d), which  suggests that large or small tables deserve equal attention when it comes to data cleaning.

\iftoggle{full}
{
\begin{figure*}[t]
\centering
\includegraphics[width=\textwidth]{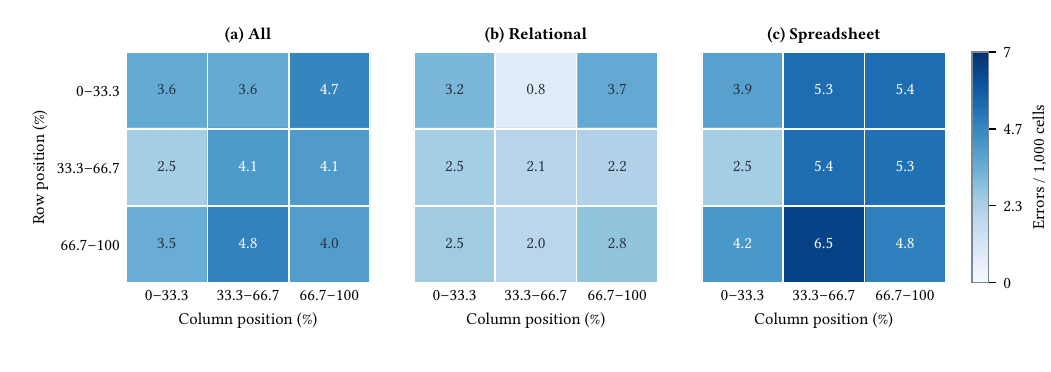}
\caption{Error rates across relative table positions in all 1,000 tables,
using a $3\times3$ grid. Darker colors indicate more errors per 1,000 cells.}
\label{fig:error-position}
\end{figure*}

\textbf{Errors are unevenly distributed across table positions.}
To compare tables of different dimensions, we map the center of a cell with
zero-based row and column indices $(r,c)$ to relative coordinates
$((c+1/2)/C, (r+1/2)/R)$, where $R$ and $C$ are the table's row and column
counts. We include all 1,000 tables.
Dividing each axis into three equal intervals produces the
$3\times3$ regions in Figure~\ref{fig:error-position}.
We normalize by the number of cells in each region because discrete table
dimensions, especially narrow tables, give the regions different cell counts.
Both counts exclude cells labeled ambiguous and cells explicitly skipped or
excluded during human review.

Across all tables, the rightmost third contains 37.2\% of errors and
33.9\% of eligible cells. Its error incidence is 4.25 per 1,000 cells,
compared with 3.21 in the leftmost third. The pattern differs by source:
relational tables have similar rates in the leftmost and rightmost thirds
(2.74 and 2.89), with a lower rate in the middle (1.62), whereas spreadsheets
have higher rates in the middle and rightmost thirds (5.72 and 5.15) than
in the leftmost third (3.51). Rates across the three row bands range from
3.54 to 4.10 per 1,000 cells, without a monotonic increase toward the bottom.
These differences describe positional associations; column semantics and
table composition may contribute to them.
}
{
\textbf{Additional analysis}. We present additional analysis of our benchmark in a technical report~\cite{full}, in the interest of space.
}







\section{\at: Experimental Evaluation}
\label{sec:analysis}
\begingroup
\setcounter{topnumber}{2}
\emergencystretch=1em
We perform an extensive evaluation of existing data cleaning methods using \at, to assess their ability to detect and repair real errors in the wild.


\subsection{Experimental Setup}
\label{sec:eval}
\textbf{Tasks evaluated.}
\label{sec:problem:task}
\label{sec:problem:rationale}
Using \at, we can evaluate data cleaning methods on 3 tasks: \underline{(1) detection-only}, or how well a method can detect real errors; \underline{(2) repair-only}, or how well a method performs repairs once errors are detected; and 
\underline{(3) end-to-end correction}, which requires a method to both detect and repair correctly.

\iftoggle{full}
{
We report end-to-end correction in the main text and diagnostic results for
detection only and repair only in Appendix~\ref{appx:diagnostic-tasks}.
}
{
In the interest of space, we present only results for the end-to-end correction task in this paper,
and defer diagnostic results on the other two sub-tasks to our technical report~\cite{full}.
}


\textbf{Evaluation metrics}.
\iftoggle{full}
{
We score ordinary errors one cell at a time. An accepted repair earns one
true positive ($TP$); an error left unresolved counts as one false negative
($FN$). An incorrect replacement also counts as a false positive ($FP$),
as does changing a clean cell.

For a bidirectional inconsistency, either repair direction can be correct.
For example, if three phone numbers use one format and two use another,
changing either set to match the other resolves the same conflict. Both
repairs earn two $TP$: two changes were needed before the repair, and none
are needed afterward.

We call the fewest cell changes still needed to reach an accepted,
consistent result the \emph{repair distance}. We score groups that share
cells as one component $g$, and do not score those cells individually.
Let $d_g(x)$ and $d_g(y)$ be its repair distances before and after the
method runs. A decrease earns one $TP$ per unit; no decrease earns none:
\[
TP_g=\max\{0,d_g(x)-d_g(y)\},\qquad
FN_g=d_g(x)-TP_g,
\]
Component false positives penalize invalid replacements or increases in
repair distance, as defined in Appendix~\ref{appx:bidirectional}.
For each run, we sum the counts across all 1,000 tables and compute
\[
P=\frac{TP}{TP+FP},\qquad R=\frac{TP}{TP+FN},\qquad
F_1=\frac{2TP}{2TP+FP+FN}.
\]
Recall therefore counts repair requirements, not labeled cells. Of the
1,409 labeled error cells, 1,078 are scored individually. The other 331
belong to components requiring 100 changes in total, so the recall
denominator is $1,078+100=1,178$. We average scores across runs;
Appendix~\ref{appx:macro-e2e} reports table-level macro averages.
}
{
We report prediction quality at the cell level\footnote{\iftoggle{full}
{Table-level macro precision, recall, and $F_1$ for end-to-end correction are reported in Appendix~\ref{appx:macro-e2e}.}
{Table-level quality results correspond to macro-precision/recall, and show similar trends, which can be found in~\cite{full}.}}%
. A predicted repair is a true positive ($TP$) if it matches an accepted ground-truth repair at this cell location, with all other predictions counted as false positives ($FP$). An erroneous cell not repaired correctly counts as a false negative ($FN$).  
We compute Precision (P), Recall (R), and F1 respectively, as:\footnote{Ambiguous cells are not counted and not used in the final metric calculation.}
\[
P=\frac{TP}{TP+FP},\qquad R=\frac{TP}{TP+FN},\qquad
F_1=\frac{2PR}{P+R}.
\]
}
We also report the
false positive rate (FPR), calculated as:
\[
\mathrm{FPR}=\frac{FP_{\mathrm{clean}}}{N_{\mathrm{clean}}},
\]
where $FP_{\mathrm{clean}}$ denotes the number of clean cells modified by an algorithm, and $N_{\mathrm{clean}}$ is the total number of clean cells under test. Intuitively, this calculates the fraction of clean cells incorrectly predicted as errors by an algorithm, which is important as most table cells (>99\%) are clean.

We also report latency using wall-clock time, and monetary cost based on public API (for LLMs) and VM pricing (for CPU time).

\textbf{Methods evaluated}.
\label{sec:analysis:systems}
\label{sec:analysis:baselines}
We evaluate an extensive collection of over 20 data cleaning methods that span different classes of methods. 

\underline{Constraint-based data cleaning.}
We evaluate eight representative constraint-based methods, including BigDansing~\cite{khayyat2015bigdansing}, Holistic~\cite{chu2013holistic}, and NADEEF~\cite{dallachiesa2013nadeef}, etc., which use data quality constraints to detect violations and predict repairs. 

Because real-world tables typically lack explicit constraints, we use a frontier
LLM (\iftoggle{full}{\reviewchange{GPT-5.2}}{GPT-5.5}) to infer them from each table's semantics. We manually verify the
inferred constraints on samples to ensure their validity before supplying them
to all constraint-based methods.

\underline{Knowledge-based data cleaning.}
Methods like KATARA leverage external knowledge bases (e.g., YAGO and DBpedia) to identify errors and suggest repairs~\cite{katara2015}, which we also evaluate.

\underline{Spelling correction methods.}
Since spelling errors are a common type of error in tables, we evaluate two spelling correction methods, SymSpell, which is dictionary-based~\cite{garbe_symspell}, and NeuSpell, which employs pretrained neural models~\cite{jayanthi2020neuspell}.

\underline{LLM-prompt cleaning.}
We also compare two representative prompt-based cleaning methods: CleanAgent, which standardizes data values using LLM-generated code~\cite{qi2024cleanagent}, and Cocoon, which uses LLMs to judge data validity and perform cleaning~\cite{huang2024cleaning}.
\iftoggle{full}
{We keep their workflow structure, with the model substitutions and execution
adaptations described in Appendix~\ref{appx:method-configurations}.}
{We use the respective implementations and models provided by the authors for this experiment.}

\underline{LLM-agent self-optimized with feedback.} Since LLM performance is highly sensitive to prompt wording, the results from a single hand-written prompt are unlikely to be representative of the model’s true capabilities. We therefore report LLM performance using a multi-agent system with LLM self-optimized prompts.

Specifically, using a dev-set of 200 tables, we design a 3-agent system that can iteratively self-improve: (1) a prompt-writing agent that improves its prompt based on dev-set feedback; (2) a feedback agent that is instructed to perform error-analysis on the dev-set and give \emph{generalized} feedback, with no specific examples so that the LLM cannot overfit by adding specific examples to its prompt; and (3) a leakage-checking agent that sits in between the first two agents, to ensure that feedback given to the prompt-writing agent contains no example-specific leakage. 

\iftoggle{full}
{Starting from a simple initial prompt, we use the three-agent workflow with
the fixed search budget described in Appendix~\ref{appx:method-configurations}.}
{We pick a backbone LLM and a simple initial prompt, and have the 3-agent system self-improve its prompt until performance stabilizes.}
We evaluate GPT-4.1, GPT-5.2, GPT-5.5, and GPT-6-Astra for three runs and report their average performance.



\underline{Coding agents.} Given the versatile nature of coding agents, we also evaluate two coding agents, OpenAI Codex CLI~\cite{codex} and GitHub Copilot CLI~\cite{copilot}, using a frontier model GPT-6-Astra (results on earlier models such as GPT-4.1 and GPT-5.2 are not reported, as they are no longer available in these coding agents). 

\underline{Commercial systems.}
\iftoggle{full}
{We evaluate Microsoft Excel's AutoClean (Clean Data)~\cite{excel-clean-data}
and Google Sheets' Smart Cleanup~\cite{google-smart-cleanup}.}
{
Since data cleaning features are available in commercial spreadsheet systems, we also test Microsoft Excel's Clean Data~\cite{excel-clean-data} and Google Sheets' Smart Cleanup~\cite{google-smart-cleanup}, using Playwright ~\cite{playwright} to automatically extract predicted results.
}

\iftoggle{full}
{Detailed configurations of evaluated methods appear in
Appendix~\ref{appx:method-configurations}.}
{Detailed configurations of evaluated methods can be found in~\cite{full}.}

\subsection{End-to-End Task Results}
\label{sec:analysis:e2e}

\iftoggle{full}
{Table~\ref{tab:academic-e2e} summarizes quality results of all methods on the
end-to-end correction task. Detection-only and repair-only results appear in
Appendix~\ref{appx:diagnostic-tasks}.
Table~\ref{tab:academic-e2e} reports run-to-run variability.
Appendix~\ref{appx:bidirectional} details the consistency-improvement metric.}
{Table~\ref{tab:academic-e2e} summarizes quality results of all methods, on the end-to-end correction task (detailed results on additional sub-tasks such as detection-only and repair-only, as well as statistical variance results, can be found in~\cite{full}).}

\begin{table*}[tp]
\vspace{-5mm}
\iftoggle{full}
{\caption{End-to-end correction results (\%) on 1,000 tables with 1,409 annotated
error cells. Overall P/R/$F_1$ combine ordinary repairs and consistency
improvement. Subscripts show sample standard deviation over $n$ runs.
Single-run methods show point estimates. Lower FPR is better.}}
{\caption{End-to-end correction results (\%). Overall P/R/$F_1$ and FPR,
with recall by error type. Lower FPR is better.}}
\vspace{0pt}
\label{tab:academic-e2e}
\centering
\iftoggle{full}
{\includegraphics[width=\textwidth]{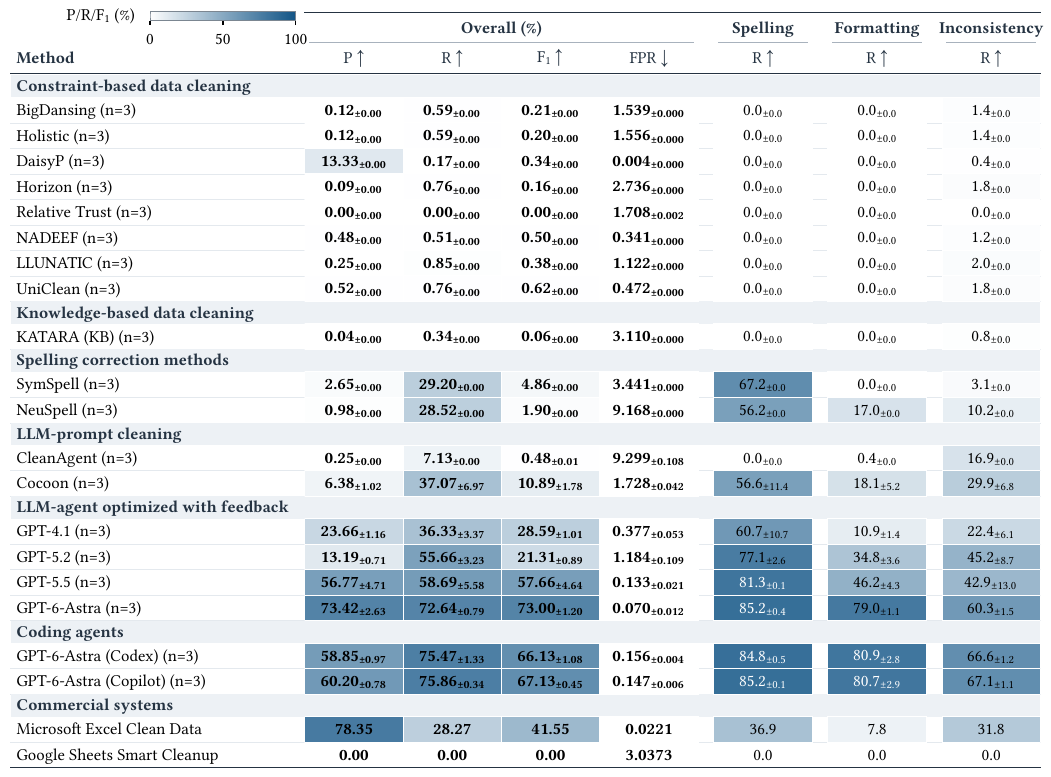}}
{\includegraphics[width=\textwidth]{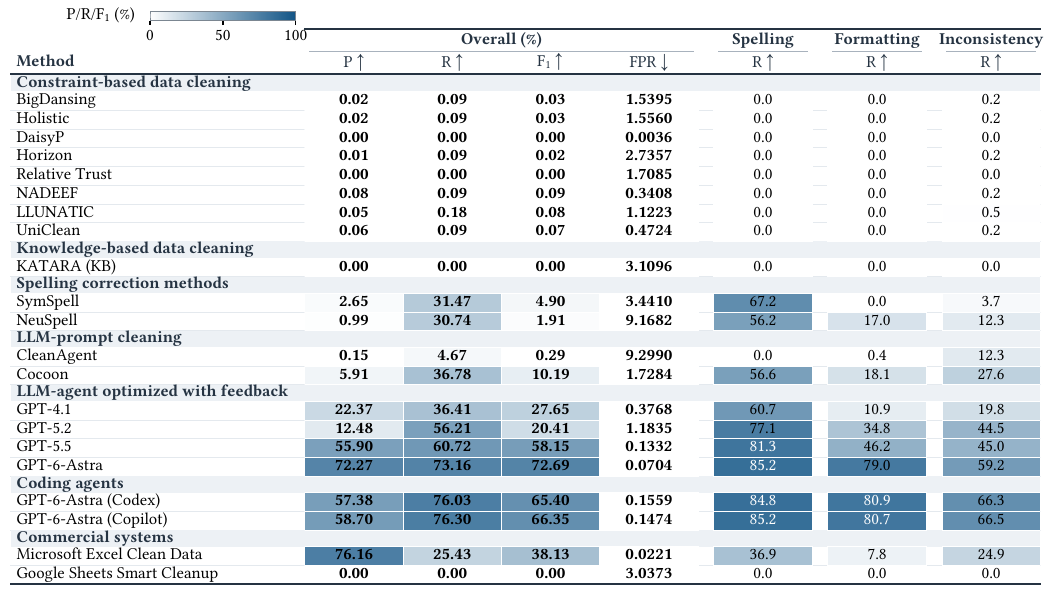}}
\end{table*}


\textbf{Constraint and knowledge-based systems show limited effectiveness.} While effective on some existing benchmarks,  constraint-based and knowledge-based systems show limited effectiveness on \at, with many false positives and limited recall. Our analysis shows that even when frontier LLMs are used to infer constraints (keys, functional dependencies, and denial constraints), the inferred constraints cover only a small fraction of columns and cells in real tables.
\iftoggle{full}
{
    \footnote{Real-world data often do not satisfy idealized constraints, e.g., canonical ones like \code{zip-code $\rightarrow$ city} are not observed in practice~\cite{zipcode-city-violation}.}
}
{}

Methods that use knowledge bases like YAGO face a similar limitation: most of the content in \at is not represented in static knowledge bases, 	leading to limited or no coverage.



\iftoggle{full}{\reviewchange{Appendix~\ref{appx:constraint-scores} compares the
original constraints with oracle-selected constraints for seven cleaning methods.
The oracle uses benchmark annotations to generate and filter candidates and
selects each method's score threshold using end-to-end $F_1$ on the evaluation tables.}}{}

\textbf{NLP spellers are less effective on tables.} Spellers developed in the NLP literature that work well on natural language data are less effective on tables, which contain substantial domain-specific and proprietary content rarely found elsewhere (e.g., code names and abbreviations), leading to many false positives and low precision, which is consistent with prior studies that report similar results when using search engine spellers~\cite{wang2019unidetect}.

\textbf{Commercial systems behave conservatively.}
\iftoggle{full}
{Excel Clean Data achieves high precision but limited recall, reflecting its
focus on high-confidence suggestions.}
{Excel Clean Data achieves the highest precision among all methods because it proactively scans user data and surfaces only high-confidence suggestions, which makes it precision-oriented by design. Its coverage, however, is relatively limited.}


\iftoggle{full}
{Google Sheets Smart Cleanup has limited corrective coverage, as its features
primarily target operations such as trimming whitespace and adjusting cell formats.}
{Google Sheets Smart Cleanup produces no accepted repairs, as its current features primarily target specific operations, such as trimming leading/trailing whitespace, and adjusting cell formats.}

\textbf{Frontier LLMs are relatively more effective.} LLM-based methods are more effective on \at, as they possess strong world knowledge and reasoning capabilities. In the ``LLM-agent optimized with feedback’’ category, we can see that result quality improves with each LLM generation, with GPT-6-Astra attaining the highest overall F1. 
Coding agents with GPT-6-Astra achieve similar recall but have lower precision scores.


\newcommand{\CBTraditionalCostRatio}{180}

\begin{figure}[!t]
\centering
\iftoggle{full}{\includegraphics[trim=6bp 0bp 3bp 1.5bp,clip,width=.9\columnwidth]{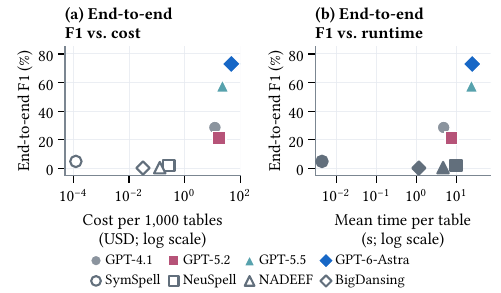}}{\includegraphics[trim=6bp 0bp 3bp 1.5bp,clip,width=.9\columnwidth]{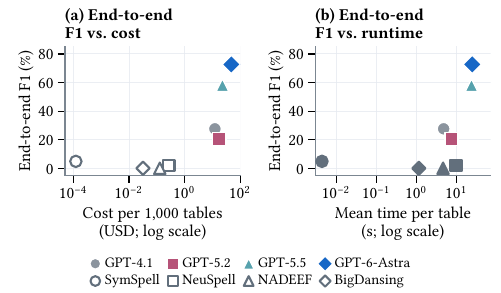}}
\caption{End-to-end $F_1$ versus cost (a) and runtime (b).}
\label{fig:resource-overview}
\label{fig:price-quality}
\Description{Two panels compare full-benchmark end-to-end F1 with cost and
mean runtime for four LLMs and four traditional algorithms.
Both cost and runtime use logarithmic scales.}
\end{figure}

\textbf{LLMs are significantly more expensive.}
Figure~\ref{fig:price-quality} compares end-to-end $F_1$ against estimated monetary cost\footnote{We estimate the cost of each method based on resource consumption. For LLMs, we estimate cost from inference usage and public API pricing~\cite{openai-pricing}, and runtime from per-table execution times. For CPU-based algorithms, we estimate computational costs based on CPU time at a rate of \$0.10 per worker-hour~\cite{aws-t3-pricing}.} 
and runtime. 

Figure~\ref{fig:price-quality}(a) shows that LLM-based methods are significantly more expensive to run. GPT-6-Astra, the best-performing model, costs \$47.70 per 1,000 tables, about \CBTraditionalCostRatio{} times the largest CPU cost estimate among these baselines (the x-axis is on a log scale).
Figure~\ref{fig:price-quality}(b) shows that GPT-6-Astra's runtime is 24.5 seconds per table, also significantly higher than other methods, showing a clear quality/cost tradeoff between these methods.



\begin{figure}[!t]
\centering
\iftoggle{full}{\includegraphics[trim=0bp 7.5bp 0bp 14bp,clip,width=\columnwidth]{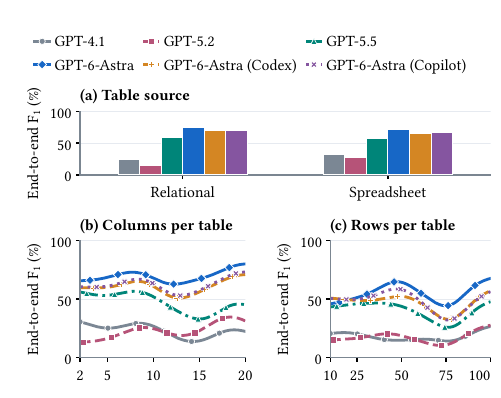}}{\includegraphics[trim=0bp 7.5bp 0bp 14bp,clip,width=\columnwidth]{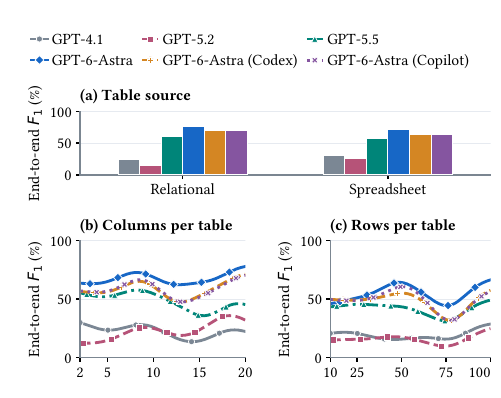}}
\caption{End-to-end correction across table characteristics}
\label{fig:e2e-source-size}
\end{figure}

\subsection{Sensitivity Analysis}
\label{sec:analysis:variation}
We perform sensitivity analysis of result quality and cost, focusing on LLM-based methods given their strong results. 

\textbf{Difficulty stays comparable across table source or size.}
Figure~\ref{fig:e2e-source-size}(a) shows that relational and spreadsheet tables have comparable difficulty across all LLMs tested, while Figure~\ref{fig:e2e-source-size}(b) and (c) show no systematic decline in quality as the number of columns and rows increases. 

These results suggest that neither table source nor table dimensions consistently predict task difficulty. 

\begin{figure}[!t]
\centering
\includegraphics[trim=0bp 11.5bp 0bp 13bp,clip,width=\columnwidth]{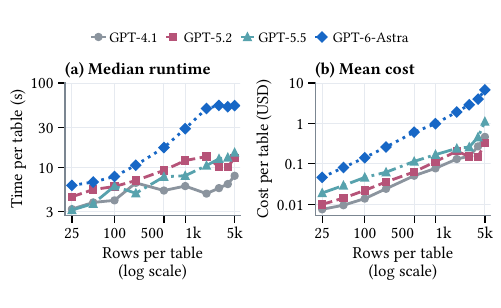}
\caption{Runtime and cost as input table size grows.}
\label{fig:llm-scaling}
\end{figure}

\textbf{Cost and runtime grow quickly on larger tables.}
We vary input tables from 25 to 5,000 rows and inspect the resulting cost/runtime numbers. Figure~\ref{fig:llm-scaling}(a) shows that while runtime generally increases with table size, its growth becomes less pronounced at larger input sizes, potentially reflecting amortized latency and prompt caching.


Figure~\ref{fig:llm-scaling}(b), on the other hand, shows a substantially greater increase in inference cost. GPT-6-Astra's mean cost rises from $\$0.046$ to $\$6.77$ per table. 
Unlike runtime, which grows more slowly and levels off for larger inputs, inference cost continues to increase substantially, likely because reasoning on more complex tables can incur additional token costs and require additional tool calls. 


\begin{figure}[t]
\centering
\iftoggle{full}{\includegraphics[trim=0bp 15.5bp 0bp 8.5bp,clip,width=\columnwidth]{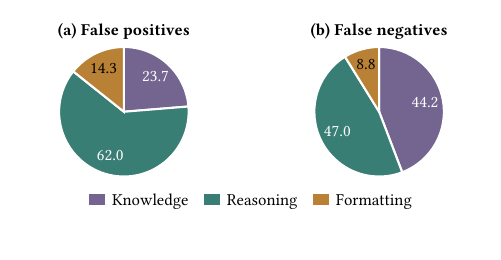}}{\includegraphics[trim=0bp 15.5bp 0bp 8.5bp,clip,width=\columnwidth]{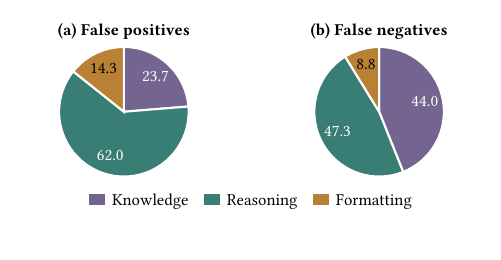}}
\iftoggle{full}{\caption{Categories of distinct erroneous values in GPT-6-Astra outputs, outside consistency components.}}{\caption{Error categorization of GPT-6-Astra, for false positive and false negative errors}}
\label{fig:failure-requirements}
\end{figure}

\subsection{Error Analysis}
\label{sec:analysis:errors}
\setlength{\intextsep}{13pt plus 2pt minus 2pt}
\captionsetup{skip=7pt}
We conduct an error analysis to understand where current methods still fall short, as even the strongest model, GPT-6-Astra, reaches only about 70\% accuracy, which is far from perfect.

\iftoggle{full}
{
\newcommand{\CBConsistencyOutcomeRows}{%
BigDansing & 7.0 & 5,579.0 & 1,171.0 & 17.0 \\
NADEEF & 6.0 & 1,235.0 & 1,172.0 & 2.0 \\
GPT-6-Astra & 855.7 & 255.0 & 322.3 & 56.0 \\
GPT-6-Astra (Codex) & 889.0 & 565.0 & 289.0 & 56.7 \\
GPT-6-Astra (Copilot) & 893.7 & 534.3 & 284.3 & 56.7 \\
}

\begin{table}[htbp]
\centering
\caption{Mean end-to-end scoring contributions per run. Unresolved requirements
are $FN$; the two kinds of incorrect edits together form $FP$.}
\label{tab:failure-outcomes-selected}
\begingroup
\setlength{\tabcolsep}{3pt}
\small
\begin{tabular*}{\columnwidth}{@{\extracolsep{\fill}}lrrrr@{}}
\toprule
Method & \shortstack[r]{Repair\\benefit}
& \shortstack[r]{Edits on\\clean cells}
& \shortstack[r]{Unresolved\\requirements}
& \shortstack[r]{Invalid\\repairs} \\
\midrule
\CBConsistencyOutcomeRows
\bottomrule
\end{tabular*}
\endgroup
\end{table}

Table~\ref{tab:failure-outcomes-selected} separates repair benefit ($TP$),
unresolved repair requirements ($FN$), and incorrect edits ($FP$).
GPT-6-Astra produces 255.0 edits on clean cells and 56.0 invalid replacements
at error cells per run, while 322.3 repair requirements remain unresolved.
Coding agents produce more clean-cell edits, contributing to their lower
precision. Constraint-based methods such as BigDansing and NADEEF achieve
little repair benefit while modifying many clean cells.
}
{
\newcommand{\CBOutcomeAstraClean}{255}
\newcommand{\CBOutcomeAstraUnchanged}{240.3}
\newcommand{\CBOutcomeAstraWrong}{53}
\newcommand{\CBOutcomeAstraUnchangedShare}{81.9}
\newcommand{\CBOutcomeRows}{%
BigDansing & 1 & 5,579 & 1,075 & 17 \\
NADEEF & 1 & 1,235 & 1,090 & 2 \\
GPT-6-Astra & 799.7 & 255 & 240.3 & 53 \\
GPT-6-Astra (Codex CLI) & 831 & 565 & 209.7 & 52.3 \\
GPT-6-Astra (Copilot CLI) & 834 & 534.3 & 206.3 & 52.7 \\
}

\begin{table}[htbp]
\centering
\caption{Mean end-to-end outcomes per run at labelled and clean cells, using the same runs as Table~\ref{tab:academic-e2e}.}
\label{tab:failure-outcomes-selected}
\begingroup
\setlength{\tabcolsep}{3pt}
\small
\begin{tabular*}{\columnwidth}{@{\extracolsep{\fill}}lrrrr@{}}
\toprule
Method
& \shortstack[r]{Correct-\\repairs}
& \shortstack[r]{Edits-on-\\clean}
& \shortstack[r]{Unchanged-\\errors}
& \shortstack[r]{Wrong-\\repairs} \\
\midrule
\CBOutcomeRows
\bottomrule
\end{tabular*}
\endgroup
\end{table}

Table~\ref{tab:failure-outcomes-selected} compares selected methods by their correct repairs (TP), edits on clean cells (FP), unchanged errors (FN), as well as wrong repairs on erroneous cells (count as both FP and FN).\footnote{Note that because we permit bi-directional repairs, e.g., ``\code{Gcc}'' and ``\code{GCC}'' in both directions in Figure~\ref{fig:inconsistency-values}(b), in our benchmark labels both ``\code{Gcc}'' and ``\code{GCC}'' are counted as error cells, though in this error-analysis of predictions from an algorithm, as long as one side is corrected we would not require repairs from the other side, leading to a lower total number than the 1,409 labeled errors reported earlier.}

 GPT-6-Astra with agent feedback makes an average of \CBOutcomeAstraClean{} edits on clean cells, leaving \CBOutcomeAstraUnchanged{} erroneous cells unchanged and making \CBOutcomeAstraWrong{} incorrect edits. Unchanged errors therefore account for \CBOutcomeAstraUnchangedShare\% of its false negatives, indicating that missed corrections arise primarily from leaving error values untouched rather than proposing incorrect edits. Coding agents using GPT-6-Astra (Codex and Copilot) behave similarly, though both have many more clean edits than GPT-6-Astra with agent feedback, showing the need to calibrate predictions for data cleaning based on feedback, even for powerful models like GPT-6-Astra.
In comparison, constraint-based methods  BigDansing and NADEEF correctly repair few errors, and edit many clean cells due to the rigid nature of logic-based constraints.
}



\begin{figure}[h]
\centering
\includegraphics[width=\columnwidth]{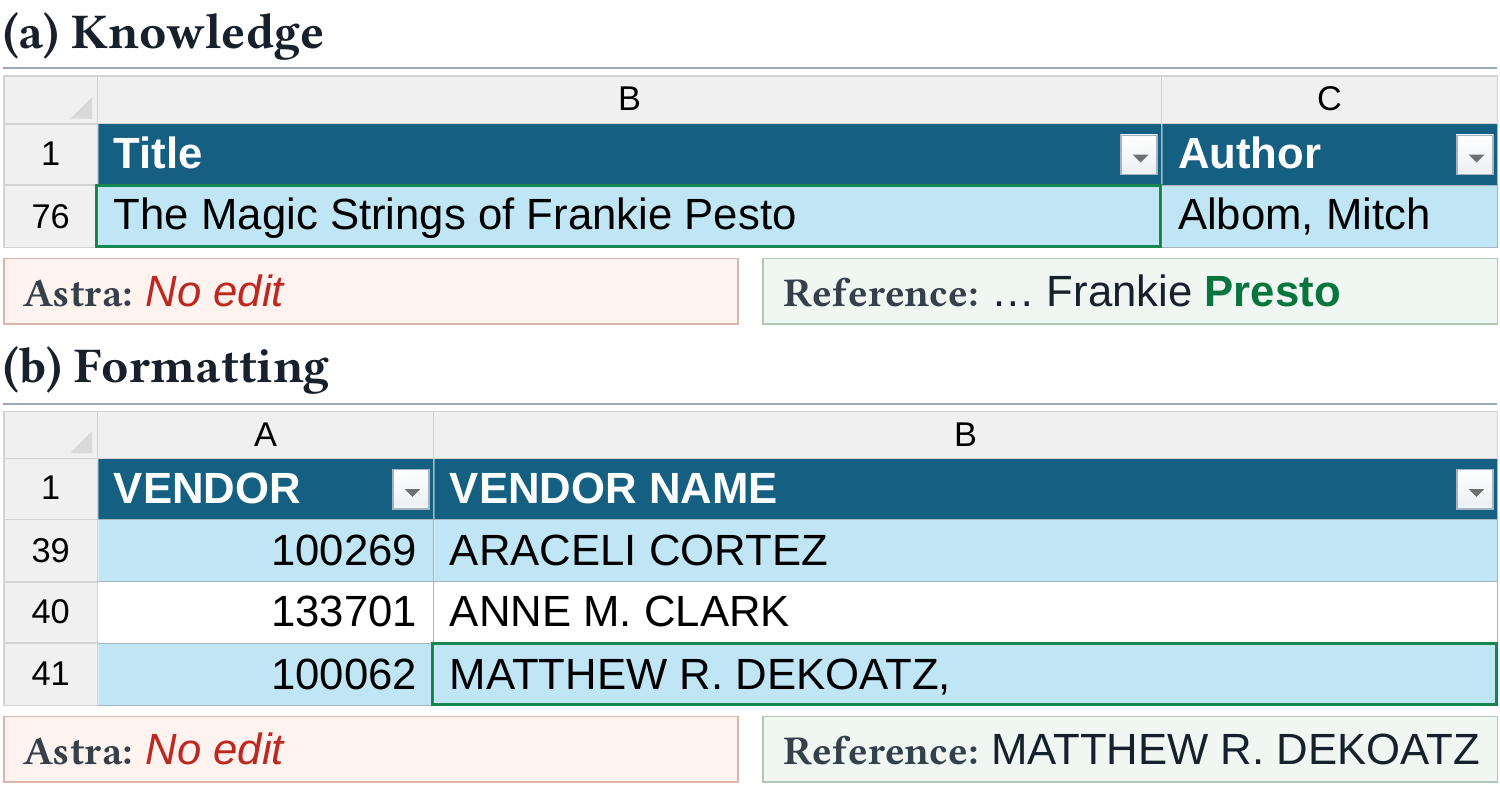}
\caption{Example Errors for knowledge and formatting}
\label{fig:failure-examples}
\end{figure}

\textbf{Failure categorization.}
Following~\cite{liu2026auto}, we classify an incorrect prediction (false positive or false negative) into three main categories based on the information needed to make correct predictions:

\begin{itemize}[topsep=6pt,itemsep=8pt,parsep=0pt,partopsep=0pt,leftmargin=*]
    \item \underline{(1) \emph{knowledge}}, which requires a method to possess world knowledge in order to perform correct cleaning. Figure~\ref{fig:failure-examples} (a) shows such an example, where a misspelled book title uses ``\code{Pesto}'', which should be ``\code{Presto}'' in this book title. Because both ``\code{Pesto}'' and ``\code{Presto}'' are valid words, this error can be corrected only if a method has the knowledge of the correct book name.

    \item \underline{(2) \emph{reasoning}}, which requires a method to reason across rows and columns in the table to make a correct determination. Figure~\ref{fig:inconsistency-values}(c) shows one such example: a method needs to reason about the implicit relationship between the ``\code{Payee}'' and ``\code{Payee ID}'' columns, to determine that cell ``\code{97B}'' is incorrect and should be ``\code{95416}''. Similarly, Figure~\ref{fig:inconsistency-values}(e) shows a case that requires comparing two rows from separate tables, to infer that one ``\code{last-name}'' is incorrect and should be ``\code{Lederman}''.
    
    \item \underline{(3) \emph{formatting}}, which concerns surface-level issues such as punctuation and whitespace.  Figure~\ref{fig:failure-examples}(b) shows an example, where in an ocean of unfamiliar content, Astra leaves a trailing comma in the vendor name ``\code{MATTHEW R. DEKOATZ,}'' untouched, which is a missed error.
    
\end{itemize}

\iftoggle{full}{Figure~\ref{fig:failure-requirements} categorizes individual-cell failures outside the consistency components. Each distinct original value is counted once in each of the FP and FN analyses across the three runs.}{Figure~\ref{fig:failure-requirements} shows an LLM-predicted categorization of errors for GPT-6-Astra, for both false positives and false negatives.}

\textbf{World knowledge plays a big role in false-negatives.}
Figure~\ref{fig:failure-requirements}  shows that  knowledge accounts for \iftoggle{full}{44.2}{44.0}\% of false negatives. This corresponds to examples in Figure~\ref{fig:failure-examples}, that are only fixable if a method or model has the knowledge of the correct book title. Even a powerful model like GPT-6-Astra can miss cases like this frequently (with other methods performing even worse), which is a clear gap in terms of prediction quality.

\textbf{Reasoning is important for both false positives and false negatives.}
Reasoning accounts for \CBFailureFPReasoningShare\% of false positives and \iftoggle{full}{47.0}{\CBFailureFNReasoningShare}\% of false negatives, both of which are significant. Cases like Figure~\ref{fig:inconsistency-values}(c) and Figure~\ref{fig:inconsistency-values}(e) require holistic reasoning across broad table contexts (cross-column, rows and tables), which can often be missed in large and complex tables, leading to many
false positives and false negatives.


\textbf{Inconsistency across runs also contributes to failures.}
In the case of Figure~\ref{fig:failure-examples}(b), Astra correctly picks up the issue in the first run, but then fails to detect the same issue in subsequent runs. Similar to humans, in complex and large tables, minor details can often be lost, causing false-negatives. Improving the reliability of LLM-based data-cleaning systems (without expensive and repeated re-runs) is another area for future improvement.

\endgroup

\section{Conclusion}
\label{sec:conclusion}
We present the first large-scale benchmark with real tables and real errors, \at, exhaustively labeled with quality guarantees. 
Our evaluation using \at reveals where existing approaches each fall short: e.g., constraint-based algorithms miss errors outside their inferred relationships,  while LLMs reach higher accuracy at much greater inference cost. We release our benchmark as well as our labeling system for future research.

\label{page:main-text-end}
\clearpage
\bibliographystyle{ACM-Reference-Format}
\bibliography{reference}
\FloatBarrier
\iftoggle{full}
{
\onecolumn
\appendix
\section{Candidate-Generation Prompt Examples}
\label{appx:candidate-prompts}
Figures~\ref{fig:prompt-spelling}--\ref{fig:prompt-cross-table} pair an
abridged task description with an excerpt from the source table and selected
fields from a recorded candidate. The prompts favor recall so that human
reviewers can inspect uncertain cases. Row indices are zero-based within
each table. Section~\ref{sec:construction:audit} reports the manual audit
of candidate coverage.
\begingroup
\lstset{
  basicstyle=\ttfamily\small,
  columns=fullflexible,
  keepspaces=true,
  showstringspaces=false,
  breaklines=true,
  breakatwhitespace=true,
  aboveskip=3pt,
  belowskip=3pt,
  frame=none,
  xleftmargin=0pt,
  xrightmargin=0pt
}
\newsavebox{\cbpromptcontent}
\newenvironment{cbpromptbox}[1]{%
  \par\textbf{#1}\par\smallskip
  \setlength{\fboxsep}{6pt}%
  \begin{lrbox}{\cbpromptcontent}%
  \begin{minipage}{\dimexpr\textwidth-2\fboxsep-2\fboxrule\relax}%
  \small\raggedright
}{%
  \end{minipage}%
  \end{lrbox}%
  \fbox{\usebox{\cbpromptcontent}}%
}

\begin{figure}[H]
\centering
\begin{cbpromptbox}{Spelling errors}
\textbf{Task (abridged)}
\begin{lstlisting}
Flag possible misspellings using the header and cell values as context. Report the location, observed text, and suggested correction.
\end{lstlisting}
\textbf{Input excerpt}
\begin{lstlisting}
| Row | Group Specialty |
| 80  | Vascular Clinic |
| 81  | Acupunture      |
| 82  | Surgery Center  |
\end{lstlisting}
\textbf{Recorded candidate (selected fields)}
\begin{lstlisting}
{"row": 81,
 "columns": ["Group Specialty"],
 "observed": "Acupunture",
 "corrected_value": {"Group Specialty": "Acupuncture"}}
\end{lstlisting}
\end{cbpromptbox}
\caption{Spelling candidate in a medical specialty column.}
\label{fig:prompt-spelling}
\end{figure}

\begin{figure}[H]
\centering
\begin{cbpromptbox}{Formatting errors}
\textbf{Task (abridged)}
\begin{lstlisting}
Flag punctuation or spacing defects when a standard rule or a consistent column format supports a correction. Report the affected cells and proposed replacements.
\end{lstlisting}
\textbf{Input excerpt}
\begin{lstlisting}
| Row | Shipping City |
| 97  | Dallas        |
| 98  | Peoria        |
| 99  | Augusta,      |
\end{lstlisting}
\textbf{Recorded candidate (selected fields)}
\begin{lstlisting}
{"row": 99,
 "columns": ["Shipping City"],
 "observed": "Augusta,",
 "corrected_value": {"Shipping City": "Augusta"}}
\end{lstlisting}
\end{cbpromptbox}
\caption{Formatting candidate in a city name with a trailing comma.}
\label{fig:prompt-formatting}
\end{figure}

\begin{figure}[H]
\centering
\begin{cbpromptbox}{Single-column inconsistency}
\textbf{Task (abridged)}
\begin{lstlisting}
Use distinct column values and their frequencies to identify variants of the same entity or competing formats. Return each group and a canonical form when supported.
\end{lstlisting}
\textbf{Input excerpt}
\begin{lstlisting}
| Appellant Name       | Count |
| DREWLO HOLDINGS INC  | 1     |
| DREWLO HOLDINGS INC. | 58    |
\end{lstlisting}
\textbf{Recorded candidate (selected fields)}
\begin{lstlisting}
{"values": ["DREWLO HOLDINGS INC", "DREWLO HOLDINGS INC."],
 "kind": "punctuation",
 "canonical": "DREWLO HOLDINGS INC."}
\end{lstlisting}
\end{cbpromptbox}
\caption{The candidate groups two punctuation variants and proposes the more frequent spelling.}
\label{fig:prompt-single-column}
\end{figure}

\begin{figure}[H]
\centering
\begin{cbpromptbox}{Cross-column inconsistency}
\textbf{Task (abridged)}
\begin{lstlisting}
Infer relationships among string columns. Identify rows that violate a relationship and report the columns involved.
\end{lstlisting}
\textbf{Input excerpt}
\begin{lstlisting}
| Row | Payee                               | Payee Identification |
| 93  | 95414 Burton School District        | 95414                |
| 94  | 95415 Orosi Public Utility District | 95415                |
| 95  | 95416 City Of Dinuba                | 95146                |
\end{lstlisting}
\textbf{Recorded candidate (selected fields)}
\begin{lstlisting}
{"row": 95,
 "columns": ["Payee Identification", "Payee"],
 "suggested_fix": null}
\end{lstlisting}
\end{cbpromptbox}
\caption{The payee prefix and the identifier disagree in row 95.}
\label{fig:prompt-cross-column}
\end{figure}

\begin{figure}[H]
\centering
\begin{cbpromptbox}{Cross-table inconsistency}
\textbf{Task (abridged)}
\begin{lstlisting}
Identify records that describe the same entity across sheets and report conflicting attributes with the source locations and evidence.
\end{lstlisting}
\textbf{Input excerpt}
\begin{lstlisting}
571d4522.csv
| Row | First Name | Last Name | Job Title | Company/Organization |
| 58  | Seth       | Lederman  | CEO       | Tonix                |
d93dccab.csv
| Row | First Name | Last Name | Job Title | Company/Organization |
| 18  | Seth       | Ledderman | CEO       | Tonix                |
\end{lstlisting}
\textbf{Recorded candidate (selected fields)}
\begin{lstlisting}
{"kind": "attribute_conflict",
 "sheet": "571d4522.csv",
 "row": 58,
 "columns": ["Last Name"],
 "linked": [{"sheet": "d93dccab.csv", "row": 18}]}
\end{lstlisting}
\end{cbpromptbox}
\caption{The records share an email address, first name, job title, and employer. Their surnames differ by one letter.}
\label{fig:prompt-cross-table}
\end{figure}

\endgroup

\FloatBarrier

\section{Detailed Method Configurations}
\label{appx:method-configurations}

\textbf{Implementation details and sources for non-LLM methods.}
For BigDansing, Holistic, DaisyP, Horizon, and Relative Trust, we use the
re-implementations of these methods developed in a prior study~\cite{ni2024automatic}; For NADEEF we use its Java FD core, for 
LLUNATIC we use its native chase with automatic greedy conflict resolution,
and for UniClean we use its local, no-sampling FD workflow.
All eight constraint-based methods use table-specific constraints inferred by
\iftoggle{full}{\reviewchange{GPT-5.2}}{GPT-5.5}, with each method's native engine selecting repairs. For BigDansing and
Holistic, functional dependencies are translated into denial constraints.
SymSpell uses its reference
dictionary implementation and NeuSpell its pretrained checker, without
fitting to benchmark labels. Their repair-only configurations run inference
at the supplied locations. KATARA uses the released KB component and its
public knowledge-base files. 
The additional detection-only methods use histogram outlier detection
(dBoost), syntactic and statistical missing-value checks (FAHES), and
released semantic-domain constraints (Auto-Test).

\textbf{LLM prompting workflows.}
CleanAgent uses the annotation, programming, and execution agents with
the \texttt{runtime\_repair\_v1} adaptation: it checks output validity,
permits limited retries after execution errors, supplies documentation for
the installed DataPrep API, and preserves string values and table coordinates.
Its standardization types are email, phone, date, country, and IP address.
Cocoon uses its connected unusual-value detection and string-standardization
workflow; repair only uses its SQL-formatting variant with known locations.
We use GPT-4o-2024-11-20 for both workflows. The original CleanAgent
configuration used GPT-4o-2024-08-06, and Cocoon used GPT-4 Turbo.
The Cocoon configuration allows 90 seconds per request and 900 seconds
per table.

\textbf{LLM-agent optimized with feedback.}
Each request receives one complete dirty table with headers and literal cell
strings. GPT-5.2 and GPT-5.5 use reasoning effort \texttt{none}; GPT-6-Astra
uses \texttt{low}.
The GPT-5.5 prompt writer runs three rounds with three accepted candidates
per round. Selection maximizes development detection $F_1$ among candidates
with valid responses for all 200 development tables, keeping the earliest
candidate on ties. The selected prompt is fixed before comparison across the
four target models. Detection and end-to-end correction share the resulting
responses. 

Repair-only API requests receive annotated error coordinates without
accepted replacements. Prompt selection is separate for each target model,
using the 32 development tables with 210 replacement targets. Each candidate
is evaluated three times; the selected prompt maximizes mean development
$F_1$ among completely executed candidates, with the base prompt winning ties.
The candidate pools contain seven generic strategies per model, except for
GPT-5.2's expanded pool of 14. We evaluate each selected prompt three times
with all annotated error locations supplied.

\textbf{Coding-agent settings.}
The Astra configurations use Codex CLI 0.158.0 and Copilot CLI 1.0.88,
both with \texttt{low} reasoning effort and a 300-second limit per table.
For each configuration, we run three independent end-to-end repetitions
with one session at a time. Each isolated session receives a read-only dirty CSV and
the error definitions, with Python, pandas, NumPy, and SciPy available.
The task prohibits web search, package installation, calls to other models,
and additional agents. Outputs must pass JSON, coordinate, and original-value
validation. Detection and end-to-end correction share a session's findings;
repair only uses separate sessions with coordinates but no reference answers.

\textbf{Commercial systems.}
We use Microsoft Excel's Clean Data and Google Sheets' Smart Cleanup
to detect errors and apply their suggested fixes.

\FloatBarrier

\section{Detection-Only and Repair-Only Results}
\label{appx:diagnostic-tasks}
\label{sec:analysis:diagnostic-tasks}

Table~\ref{tab:detection-results} scores the locations identified by each
method against all 1,409 labeled error cells. In the repair-only task
(Table~\ref{tab:repair-results}), each method receives these locations. We
score its edits as in Table~\ref{tab:academic-e2e}, giving credit for improvements
in consistency. For GPT-5.2, detection yields 14.73\% $F_1$,
while repair at supplied locations yields 88.58\%. For GPT-6-Astra, the
corresponding scores are 68.15\% and 90.61\%.

\begin{table}[H]
\caption{Detection-only results (\%). Overall P/R/$F_1$ and clean-cell FPR,
with recall by error type, on 1,409 labeled error cells.
Scores are averaged across evaluation runs. Lower FPR is better.}
\label{tab:detection-results}
\centering
\includegraphics[width=\textwidth]{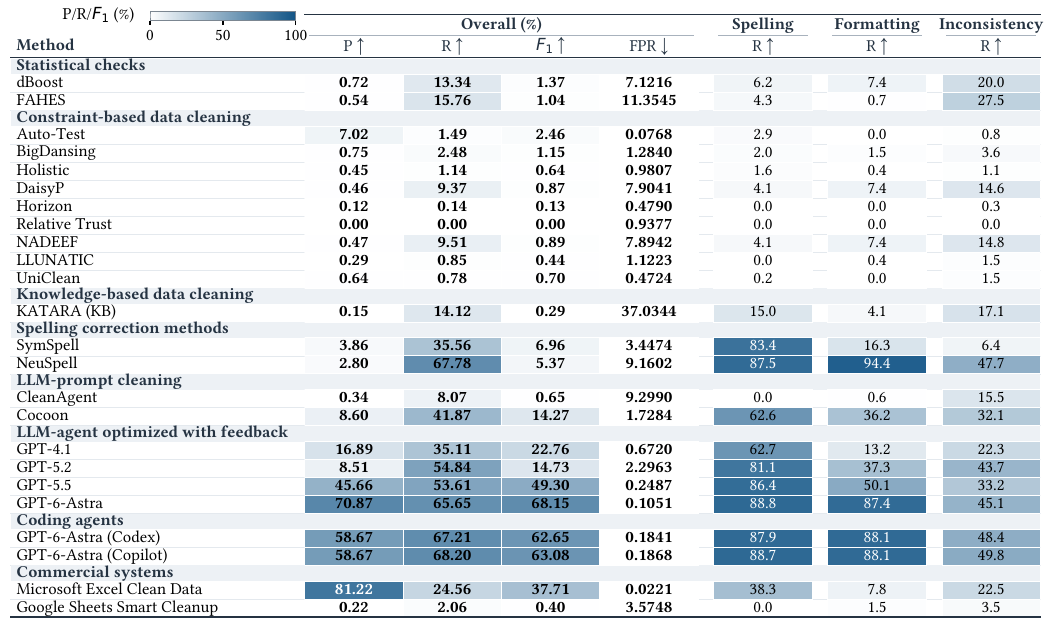}
\end{table}

\begin{table}[H]
\caption{Repair-only results (\%) with all 1,409 annotated error locations supplied.
Scores are averaged across evaluation runs.}
\label{tab:repair-results}
\centering
\includegraphics[width=\textwidth]{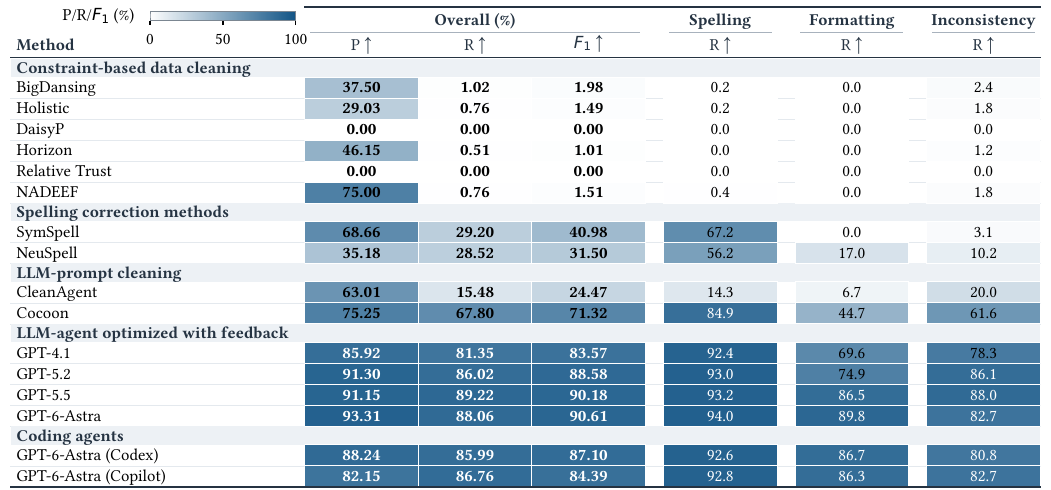}
\end{table}
\FloatBarrier

\clearpage
\section{Table-Level End-to-End Results}
\label{appx:macro-e2e}
\label{sec:analysis:table-macro}

Table~\ref{tab:academic-e2e} reports micro-averaged precision, recall,
and $F_1$, computed from the repair-benefit, false-positive, and
false-negative contributions defined in Section~\ref{sec:eval}, aggregated
across all tables. We additionally report
table-level macro-averaged scores, assigning equal weight to each table
on which the corresponding metric is defined.
For table $i$, let $t_i$, $p_i$, and $n_i$ denote its true-positive,
false-positive, and false-negative counts. Define
\[
\mathcal{I}_P=\{i:t_i+p_i>0\},\quad
\mathcal{I}_R=\{i:t_i+n_i>0\},\quad
\mathcal{I}_F=\mathcal{I}_P\cup\mathcal{I}_R.
\]
The macro-averaged metrics are
\[
P_{\mathrm{macro}}=\frac{1}{|\mathcal{I}_P|}\sum_{i\in\mathcal{I}_P}\frac{t_i}{t_i+p_i},\quad
R_{\mathrm{macro}}=\frac{1}{|\mathcal{I}_R|}\sum_{i\in\mathcal{I}_R}\frac{t_i}{t_i+n_i},\quad
F_{1,\mathrm{macro}}=\frac{1}{|\mathcal{I}_F|}\sum_{i\in\mathcal{I}_F}\frac{2t_i}{2t_i+p_i+n_i}.
\]
All 1,000 tables are evaluated; a zero denominator excludes a table only
from the corresponding metric. Tables with false-positive edits but no repair requirements contribute
zero to precision and $F_1$; tables with unresolved requirements and no
repair benefit contribute zero to recall and $F_1$. Recall by error type averages over
tables with a positive denominator for that type. Table~\ref{tab:macro-e2e-results}
reports the mean of each metric across evaluation runs.

\begin{table}[H]
\caption{Table-level macro end-to-end correction results (\%).
Each metric averages over tables on which its denominator is nonzero.}
\label{tab:macro-e2e-results}
\centering
\includegraphics[width=\textwidth]{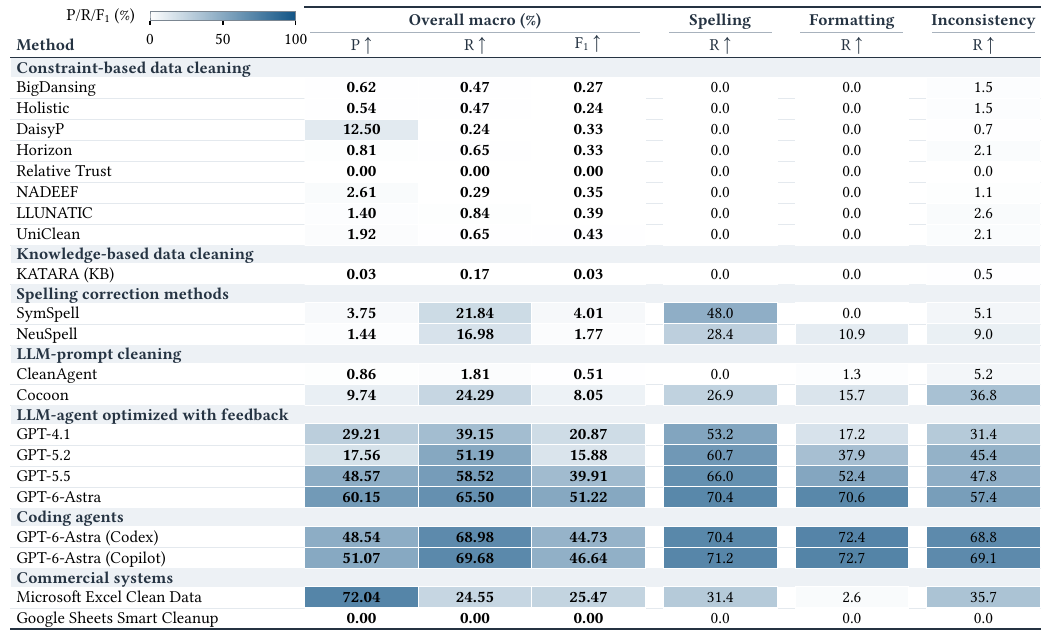}
\end{table}
\FloatBarrier

\clearpage
\section{Scoring Bidirectional Inconsistencies}
\label{appx:bidirectional}

Figure~\ref{fig:phone-repair-example}(a) shows five phone numbers from a CleanBench permit spreadsheet.
Panel (b) adds parentheses to rows 19 and 21. Panel (c) converts rows 17, 18, and 20 to the hyphenated format.
Both repairs preserve the digits and make the column consistent. Although one changes two cells and the other changes three,
both earn two true positives because each reduces the initial repair distance from two to zero.

\begin{figure}[H]
\centering
\includegraphics[width=0.74\textwidth]{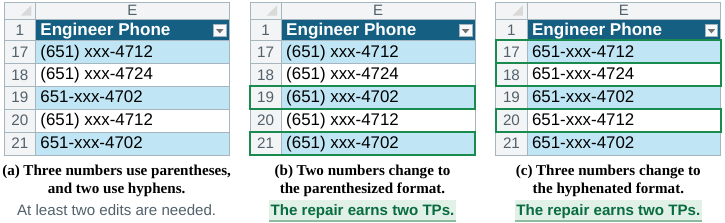}
\caption{Both repairs give the five phone numbers a common format while preserving
their digits. Green outlines mark the
edited cells. The middle three digits are masked for display.}
\label{fig:phone-repair-example}
\end{figure}

\paragraph{Valid completions and repair distance.}
We score groups that share cells together so that each cell is counted only
once. Merging overlapping groups gives a set $\mathcal{G}$ of disjoint
components. For a component $g$, a \emph{valid completion} gives each cell
an accepted value and satisfies every group in the component. In
Figure~\ref{fig:phone-repair-example}, this means that all five numbers
use the same format and each retains its original digits. We write
$\mathcal{V}_g$ for the set of valid completions.

The \emph{repair distance} $d_g(z)$ is the fewest cells we would need to
change, starting from the current values $z$, to reach a valid completion.
For each completion $v$, we count the cells where $z$ and $v$ differ and
take the smallest count:
\[
d_g(z)=\min_{v\in\mathcal{V}_g}\sum_{c\in g}\mathbf{1}[z_c\ne v_c].
\]
We compare literal strings. Let $x$ be the input and $y$ the output, with
unedited cells retaining their input values. The method earns one true
positive for each unit by which it reduces the repair distance:
\[
TP_g=\max\{0,d_g(x)-d_g(y)\},\qquad FN_g=d_g(x)-TP_g.
\]
Starting from panel (a), adding parentheses only to row 19 leaves just
row 21 to fix: the distance falls from two to one ($TP=1$, $FN=1$).
If we instead change only row 17 to the hyphenated format, the split
reverses: three numbers now use hyphens and two use parentheses.
Two edits are still needed, so this edit earns no credit ($TP=0$, $FN=2$).

\paragraph{False positives and overall scores.}
For cell $c\in g$, define $A_{g,c}=\{v_c:v\in\mathcal{V}_g\}$. Let $I_g$ count proposed replacements outside $A_{g,c}$ at their respective cells.
The component contributes $FP_g=\max\{I_g,\,d_g(y)-d_g(x)\}$.
Suppose we format rows 19 and 21 as in panel (b) but mistype a digit in
row 21. All five numbers now look consistent, but row 21 still needs a
correction. The distance falls from two to one, and the mistyped number
is not an accepted replacement, giving $TP=1$, $FN=1$, and $FP=1$.

Let $\mathcal{O}$ be the set of error cells outside these components.
Accepted repairs at these cells contribute $TP_{\mathcal{O}}$, and incorrect
proposed repairs outside the components contribute $FP_{\mathcal{O}}$.
The aggregate counts and recall denominator are
\[
\begin{aligned}
D&=|\mathcal{O}|+\sum_{g\in\mathcal{G}}d_g(x),&
TP&=TP_{\mathcal{O}}+\sum_{g\in\mathcal{G}}TP_g,\\
FN&=D-TP,& FP&=FP_{\mathcal{O}}+\sum_{g\in\mathcal{G}}FP_g.
\end{aligned}
\]
The 42 reviewed groups cover all 316 cells whose accepted values include
the input, together with 15 other error cells. Of the 1,409 labeled error cells, 331 belong to the 40 disjoint
components and 1,078 are scored individually. The components have a total
initial repair distance of 100, giving a recall denominator of
$D=1,078+100=1,178$.

For type-specific recall, spelling and formatting use accepted-value
matching at their labeled cells. Inconsistency uses ordinary-cell matches
outside the components and repair-distance improvement within them.
A cell with multiple error labels can contribute to multiple type summaries.
Overall precision, recall, and $F_1$ are computed from the aggregate counts
for each run and then averaged; a zero precision denominator gives zero.
Table-level macro scores apply the defined-denominator convention in
Appendix~\ref{appx:macro-e2e}.

\FloatBarrier

\clearpage
\begingroup
\reviewcolor
\iftoggle{reviewchanges}{\captionsetup{font={color=blue},labelfont={color=blue}}}{}
\section{Oracle-Selected Constraints}
\label{appx:constraint-scores}

Given the relatively low performance of the constraint-based methods in Table~\ref{tab:academic-e2e}, we additionally test using \emph{oracle-selected constraints}, where constraints are carefully selected and ranked as follows. In this oracle version, we ``cheat'' by keeping a candidate constraint only if at least one cell marked as violations in the dirty table is an actual annotated error in the ground-truth, and discard the remaining constraints (all of which are false-positives). Deduplication and coverage-preserving compression yield 1,912 constraints across 168 tables.

\textbf{Semantic scoring and selection.}
A separate LLM pass (using GPT-5.2) assigns each constraint a semantic score
$s(c)\in\{0,\ldots,100\}$, to rank models' confidence about the constraint. 
We can then rank constraints by keeping constraints above a threshold $\tau$, or
$\mathcal{C}_{\tau}=\{c\in\mathcal{C}:s(c)\geq\tau\}$, with
$\tau\in\{0,20,40,60,80,90\}$.  We run each distinct method and input
configuration once. For each method, we report the threshold that maximizes end-to-end correction $F_1$ across the six cutoffs.
This is an oracle comparison: we select and evaluate the threshold using the same benchmark labels.

\textbf{Violation coverage.}
Let $G$ be the set of annotated error cells and $V(c)$ the cells participating
in violations of constraint $c$ on the dirty input. We measure coverage as
\[
  \operatorname{Coverage}(\mathcal{C}_{\tau})=
  \frac{\left|G\cap\bigcup_{c\in\mathcal{C}_{\tau}}V(c)\right|}{|G|}.
\]
The complete candidate bank covers all 1,409 error cells.
Table~\ref{tab:constraint-coverage} shows how coverage changes with filtering:
at $\tau=80$, 182 constraints cover 337 error cells; at $\tau=90$, 52 cover 167.
Coverage also depends on each method's supported rule families. Before score
filtering, compatible constraints cover 1,332 error cells for BigDansing,
1,396 for NADEEF, and 1,409 for UniClean. At $\tau=80$, these counts are
17, 283, and 279, respectively.

\newcommand{\CBConstraintCoverageRows}{%
0 & 1,912 & 1,409 & 100.0 \\
20 & 1,077 & 1,345 & 95.5 \\
40 & 836 & 1,220 & 86.6 \\
60 & 558 & 771 & 54.7 \\
80 & 182 & 337 & 23.9 \\
90 & 52 & 167 & 11.9 \\
}

\begin{table}[H]
\centering
\reviewcolor
\caption{Shared candidate-bank size and violation coverage across semantic
score thresholds, before method-specific compatibility filtering.}
\label{tab:constraint-coverage}
\small
\begin{tabular}{rrrr}
\toprule
$\tau$ & Constraints & Covered error cells & Coverage (\%) \\
\midrule
\CBConstraintCoverageRows
\bottomrule
\end{tabular}
\end{table}

\begin{figure}[H]
\centering
\reviewcolor
\includegraphics[width=\textwidth]{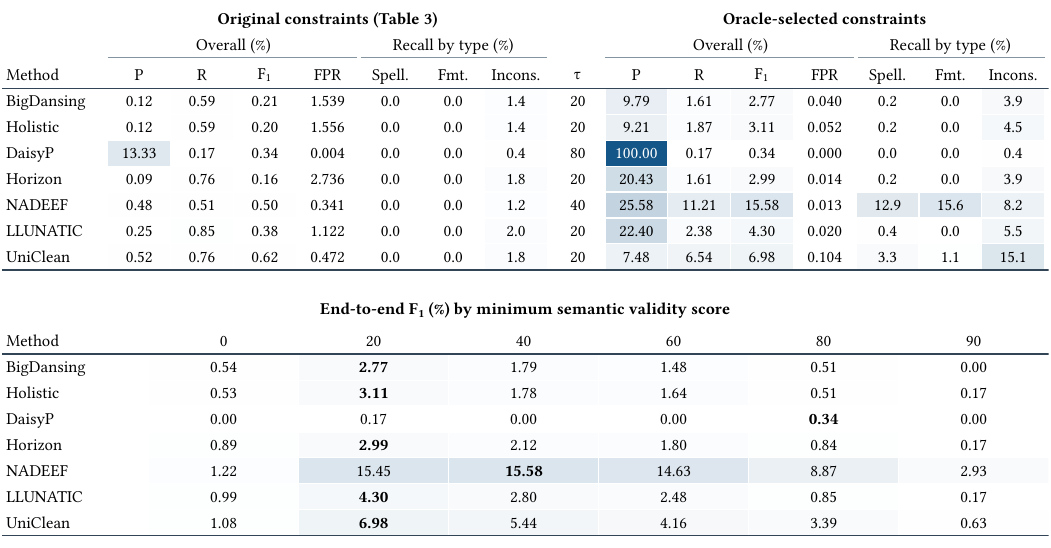}
\caption{End-to-end correction with the original constraints from
Table~\ref{tab:academic-e2e} (left) and oracle-selected constraints (right). The lower panel gives $F_1$ at all
six thresholds, with each method's maximum in bold.}
\label{fig:constraint-score-thresholds}
\end{figure}

\textbf{Cleaning results.}
NADEEF reaches 15.58\% $F_1$ at $\tau=40$, compared with 0.50\% using
the original constraints in Table~\ref{tab:academic-e2e}. Five of the seven
methods reach their highest $F_1$ at $\tau=20$ (Figure~\ref{fig:constraint-score-thresholds}).
This shows that even though  Oracle selection and ranking of constraints improve constraint-based methods, their overall performance can still be sub-optimal, with room for further improvement.


\newcommand{\CBConstraintScoreRows}{%
BigDansing & 0.21 & 20 & 2.77 & 0.87 \\
Holistic & 0.20 & 20 & 3.11 & 1.07 \\
DaisyP & 0.34 & 80 & 0.34 & 0.06 \\
Horizon & 0.16 & 20 & 2.99 & 1.14 \\
NADEEF & 0.50 & 40 & 15.58 & 13.52 \\
LLUNATIC & 0.38 & 20 & 4.30 & 2.28 \\
UniClean & 0.62 & 20 & 6.98 & 7.10 \\
}

\begin{table}[H]
\centering
\reviewcolor
\caption{End-to-end $F_1$ (\%) with the original constraints and the highest
observed $F_1$ across six fixed thresholds. $\tau$ gives the threshold for
the semantic scores. The shuffled column gives the mean peak over three shuffles.}
\label{tab:constraint-score-selection}
\small
\begin{tabular*}{0.86\textwidth}{@{\extracolsep{\fill}}lrrrr@{}}
\toprule
Method & Original inputs & $\tau$ & Oracle-selected & Shuffled peak (mean) \\
\midrule
\CBConstraintScoreRows
\bottomrule
\end{tabular*}
\end{table}
\FloatBarrier
\endgroup

}
{}
\end{document}


\setlength{\emergencystretch}{1.5em}
\pagestyle{plain}
\title{CleanBench: Supporting Appendix}
\maketitle
\appendix
\section{Construction Evidence and Export}
The source manifests identify the relational tables (\relationaldata{}) and
spreadsheet tables (\spreadsheetdata{}). They record seed 42 and selection of
500 tables from each source.
We select \relationaldata{} tables with 2--10 columns and \spreadsheetdata{}
tables with 2--20 columns. Both selections use a 10--100-row range and permit
subsampling of larger inputs.
Language, missing-value and value-length filters constrain the resulting
population. The manifests record these settings, source hashes, and exact
schema-and-content deduplication.

We compute the population statistics from the
selected experimental snapshot and check its per-table metadata against the
result manifest. The
population contains 364,804 cells. Excluding 842 ambiguous and 160 ignored
cells leaves 363,802 cells for computing error frequencies. There are 1,409 labeled errors
and 1,093 eligible replacement targets.
Export preserves strings and identifies each cell by its source table,
original row position, and column. When filtering changes row positions, a row
mapping maintains those original coordinates. Labels, accepted values,
and ambiguity records are exported together with scoring metadata;
consistency checks verify their alignment.

\stitle{Scoring the three error types.}
All reported type breakdowns use spelling, formatting, and inconsistency.
The stored spelling and formatting labels map directly to the first two
types. The inconsistency cell targets are the union of historical
representation, semantic-domain, and numeric-outlier annotations. Six cells
carry both representation and semantic-domain labels. We deduplicate their
coordinates in the target sets and their matching predictions in each run
before calculating per-type scores.

The resulting detection supports are 512 spelling, 270 formatting, and
721 inconsistency cells. These counts sum to 1,503 across 1,409 distinct
errors because some cells have two error types. Spelling and formatting keep
the same supports for end-to-end correction and repair only, while
inconsistency has 405 eligible replacement targets after exempting the 316 cells
whose original values are accepted. Across types, 25 cells belong to both
spelling and inconsistency, and 69 belong to both formatting and inconsistency;
no cell belongs to all three. Per-type precision shares clean-cell false
positives and excludes positive targets belonging only to other types.
The overall scores count each coordinate once.

Relation violations, duplicate records, and cross-table conflicts belong to
inconsistency but keep witness, row-pair, and linked-value matching,
respectively. They are reported by annotation unit without adding their
counts to the target counts. The mapping preserves the original annotation
keys, saved predictions, and experimental prompt definitions. Historical
discovery routes and prompt categories below describe the executed procedures;
the experimental breakdowns use the three types throughout.

\subsection{Independent Human Review}
\label{sec:appendix:human-audit}
Two researchers manually inspected 50 source tables without seeing the
benchmark labels. We then compared their findings with the frozen benchmark
annotations to check existing labels and identify missed errors. When the
reviewers disagreed, we assigned an ambiguous merged judgment.

Selection was stratified by source and frozen error count. Screening
excluded 16 tables with telephone contact information from the 1,000-table
population. We included 47 eligible tables from the original stratified random
sample. We replaced three tables by sampling uniformly without replacement
within their respective eligible strata. The initial sample used seed 20261005 and the
replacement selection used seed 20261007. Table~\ref{tab:human-audit-sample}
reports the resulting frame and allocation. The sample contains 3,256 rows
and 20,990 cells, including 273 error and 110 ambiguous reference cells.

\begin{table}[t]
\caption{The human-audit sample is stratified by the number of frozen
error labels per table. Each source contributes 25 tables.}
\label{tab:human-audit-sample}
\centering\cbtablefont
\setlength{\tabcolsep}{3pt}
\begin{tabular}{@{}llrr@{}}
\toprule
Source & Errors/table & Eligible tables & Sample \\
\midrule
\relationaldata{} & 0 & 455 & 10 \\
 & 1--5 & 31 & 10 \\
 & $\geq 6$ & 13 & 5 \\
\spreadsheetdata{} & 0 & 373 & 10 \\
 & 1--5 & 79 & 10 \\
 & $\geq 6$ & 33 & 5 \\
\midrule
Total & & 984 & 50 \\
\bottomrule
\end{tabular}
\end{table}

The comparison keeps 380 of the 383 existing error or ambiguous annotations
(99.22\%). Three existing errors become ambiguous in the merged review.
One additional cell receives an error judgment from one reviewer and a clean
judgment from the other; their disagreement adds one ambiguous cell. No additional error is
jointly confirmed. The merged audit contains 384 annotated cells:
270 errors and 114 ambiguous judgments.

The 99.22\% retention rate uses the 383 existing error and ambiguous
annotations as its denominator.

\subsection{Correction Reference Provenance}
\label{sec:appendix:correction-provenance}
A retrospective export replay using saved decisions and cached model responses
reproduces the replacement sets at all 1,093 frozen replacement targets. These sets
contain 1,117 distinct location--replacement pairs. Table~\ref{tab:correction-provenance}
attributes each pair to the branch that first inserts its value. The exporter
processes error types in sorted order and deduplicates replacements. The same value can also be
supplied by another branch. The categories record first selection.

\begin{table}[t]
\centering\small
\caption{The table identifies the first export selection path for each reference replacement value.}
\label{tab:correction-provenance}
\begin{tabular}{@{}lr@{}}
\toprule
Selection path & Location--value pairs \\
\midrule
Suggestion fallback & 549 \\
Stored correction value or override & 184 \\
Stored inconsistency value mapping & 238 \\
Cached model consensus & 146 \\
\midrule
Total & 1,117 \\
\bottomrule
\end{tabular}
\end{table}

We identify the correction model's reasoning setting from source
history before comparing the replay with the reference. The replay restores
that setting to load compatible cache entries. The replay verifies the
replacement-target sets, original strings, and error status.

The frozen export contains 338 error records with multiple replacement strings; 316 include the
original string and all of those carry inconsistency labels. Their detection
labels identify participation in inconsistent groups: a recorded format
can be chosen, provided it is used throughout the group. End-to-end correction and repair only
score the remaining replacement targets.

All 1,409 nonempty error explanations match the saved LLM explanation
cache; the 842 ambiguous records have empty explanations. Explanation generation
uses the recorded types, values, corrections, and column distributions after
the labels have been resolved. In one language-list
example, a saved correction decision permits both orderings. Scoring uses the
saved label and correction set.

\subsection{Discovery Estimates and Stopping Evidence}
Table~\ref{tab:historical-construction-coverage} preserves the historical stopping
counts from the 14 \relationaldata{}/\spreadsheetdata{} discovery runs
and the separate cross-table construction run identified in the benchmark export
records. The reports call each independently
stopped search an \emph{arm}. We count arms marked saturated and column-clustering
arms stopped after two qualifying queries. Remaining listed
arms have exhausted statuses or reach their recorded query cap. Counts use
arm-level statuses. The evidence inventory contains
source paths, hashes, and counts of empty arms. The registry links reports
to exports.

\begin{table}[t]
\centering\small
\caption{The table reports historical searches meeting the stopping criteria out of all recorded searches.}
\label{tab:historical-construction-coverage}
\setlength{\tabcolsep}{3pt}
\begin{tabular}{lrr}
\toprule
Discovery route & \relationaldata{} & \spreadsheetdata{} \\
\midrule
Typo & 120/154 & 337/443 \\
Representation grouping & 2,029/2,107 & 3,199/3,487 \\
Semantic-domain check & 111/128 & 475/521 \\
Numeric outlier & 46/67 & 76/98 \\
FD discovery & 343/500 & 324/500 \\
Calculation discovery & 730/1,000 & 850/1,000 \\
Duplicate-row discovery & 477/500 & 474/500 \\
\midrule
Cross-table grouping & --- & 99/100 \\
\bottomrule
\end{tabular}
\end{table}

The experiment summaries specify a pool of GPT-5.2, GPT-5.4, and GPT-5.5.
Column-scan summaries record medium reasoning, row-order and prompt variation,
and at most 15 queries. They require at least three queries, while relational-source
typo discovery requires at least four. FD and calculation searches use at most
15 queries and require at least two before stopping. Both tolerances are 0.05.
Column scans count column/type arms with observed candidates. Representation
grouping uses column-clustering arms, duplication uses table arms, and
relation discovery counts proposed rules in table/type arms. The
calculation-discovery row in Table~\ref{tab:historical-construction-coverage} combines
the numeric and string calculation searches saved in the construction logs.
We report each search unit separately.
Semantic-domain and numeric-outlier checks keep separate historical
discovery routes; their findings map to inconsistency in the paper's taxonomy.

We assess cross-table stopping from 100 searches for related tables in the
construction pool. Of these, 99 stop after meeting their criteria and one
reaches its budget. These records agree with the
pipeline's group-discovery summary. The searches identify groups of
related tables in the construction pool.

For the six column-scan runs, we additionally replay the archived detections and
reproduce their candidate-history files exactly. Matching final error labels
uses source, original row, column, and type; spelling and formatting map back
to the discovery type typo. Original strings are checked against both the
curated inputs and frozen dirty tables, using export row maps.
The 689 location/type matches contain three cross-type duplicates, leaving 686
distinct cells. A cell is counted as initial if any matching type search found
it in its initial recorded query: 603 meet that condition and 83 first appear
later.

The same distinction between search procedures affects the Good--Turing and
Chao estimators~\cite{good1953population,chao1984nonparametric}. The column-scan estimator counts each candidate emission, whereas relation discovery counts
each distinct relationship at most once per query. For search $a$, let $f_{a,r}$
count candidates observed $r$ times. When none appears exactly twice
($f_{a,2}=0$), the implemented Chao1 fallback estimates
$f_{a,1}(f_{a,1}-1)/2$ additional candidates. Its interval is log-normal when
estimated missing candidate count and variance are positive; otherwise the interval
can collapse. In particular, zero observed candidates produce zero estimates and
can satisfy the stopping rule after minimum-query checks. This accounts for 719
duplicate-row searches and 218 FD searches in the historical saturation counts.
Let $S_a$ count the distinct observed candidates and $U_a$ denote the upper
endpoint of the estimated population interval. For a candidate population of
size $T_a\leq U_a$ and $S_a>0$, the condition
$(U_a-S_a)/S_a\leq\epsilon$ implies
$S_a/T_a\geq 1/(1+\epsilon)$. With $\epsilon=0.05$, this lower bound is
95.24\%.

\section{Evaluated Implementations and Reproducibility}
\label{sec:appendix:academic}
\begingroup
\emergencystretch=1.5em

\begin{table*}[t]
\caption{The table lists method categories and supported tasks. Categories match the main task tables.
C denotes end-to-end correction, D denotes detection only, and
R denotes repair only. Support describes the evaluated implementation.
SymSpell is reference software; KATARA uses KB mode.}
\label{tab:method-inventory}
\centering\footnotesize
\setlength{\tabcolsep}{3pt}
\begin{tabular*}{\textwidth}{@{\extracolsep{\fill}}p{.20\textwidth}p{.18\textwidth}lp{.49\textwidth}@{}}
\toprule
Method / configuration & Category & Tasks & Operation \\
\midrule
SymSpell & Dictionary lookup & C/D/R & Looks up nearby dictionary words and chooses spelling replacements. \\
dBoost & Statistical checks & D & Flags outliers in expanded value features using fixed histogram thresholds. \\
FAHES & Statistical checks & D & Combines syntactic and statistical checks to detect disguised missing values. \\
NeuSpell & Pretrained models/checks & C/D/R & Uses a pretrained neural spell checker to propose corrected text. \\
Auto-Test & Pretrained models/checks & D & Applies released semantic-domain checks to find inconsistent column values. \\
BigDansing & Constraint-based & C/D/R & Detects rule conflicts and applies the released repair procedure. \\
Holistic & Constraint-based & C/D/R & Uses interacting rule violations to identify repair contexts. \\
DaisyP & Constraint-based & C/D/R & Constructs probabilistic candidate repairs and chooses a concrete replacement. \\
Horizon & Constraint-based & C/D/R & Repairs values using a graph of functional-dependency patterns. \\
Relative Trust & Constraint-based & C/D/R & Balances changes to data and functional dependencies using a trust parameter. \\
NADEEF & Constraint-based & C/D/R & Detects dependency conflicts and resolves values through native repair groups. \\
LLUNATIC & Constraint-based & C/D & Runs a native chase over equality dependencies and ranks possible repairs. \\
UniClean & Constraint-based & C/D & Orders and executes native FD cleaners through an optimized cleaning workflow. \\
BigDansing + LLM & Constraint-based & C/D/R & Runs BigDansing on a frozen bank of rules generated from dirty data. \\
Holistic + LLM & Constraint-based & C/D/R & Runs Holistic on a frozen bank of rules generated from dirty data. \\
KATARA (KB) & Knowledge-based & C/D & Checks values and column relations against a published external knowledge base. \\
CleanAgent & LLM workflows & C/D/R & LLM agents generate and execute standardization code with bounded recovery and output checks. \\
Cocoon & LLM workflows & C/D/R & Uses an LLM workflow to generate and execute string-standardization operations. \\
FM data tasks & LLM workflows & D/R & Prompts a foundation model separately for spelling detection and value imputation. \\
Excel & Industrial workflows & C/D & Historical public-category filter; keeps captured or reconstructed replacement values. \\
Google Sheets & Industrial workflows & C/D & Offers cleanup suggestions and applies supported non-deleting actions. \\
\bottomrule
\end{tabular*}
\end{table*}

\stitle{Evaluated implementations.}
Table~\ref{tab:method-inventory} identifies the tasks supported by the evaluated
cleaning workflows; the direct LLM baselines and coding agents support all
three tasks.
To make these workflows reproducible, the artifact
records publications, source revisions, wrappers, model settings,
external resources, and task-specific adaptations for every selected run.
Categories describe the evaluated cleaning mechanism. Historical LLM-rule
variants remain constraint-based because the native
repair engine selects values. Industrial workflows are grouped by their product
interfaces.

For the statistical and pretrained workflows, Auto-Test uses released
checks~\cite{chen2025auto}. dBoost's~\cite{pitclaudel2016dboost} histogram
configuration computes descriptive frequencies and correlations.
FAHES uses syntactic and statistical checks for disguised missing
values~\cite{qahtan2018fahes}.
For repair only, SymSpell~\cite{garbe_symspell} and
NeuSpell~\cite{jayanthi2020neuspell} reuse independent inference at each supplied
location. Other repair-only adaptations are documented separately.

The constraint-based workflows differ in both implementation and rule handling.
BigDansing~\cite{khayyat2015bigdansing}, Holistic~\cite{chu2013holistic},
DaisyP~\cite{giannakopoulou2020daisy}, Horizon~\cite{rezig2021horizon}, and
Relative Trust~\cite{beskales2013relative} use the Automatic Data
Repair (ADR) study's reimplementations~\cite{ni2024automatic};
NADEEF~\cite{dallachiesa2013nadeef} uses its Java functional-dependency
(FD) core. LLUNATIC uses the native chase
with repeated constraint application and automatic greedy conflict resolution.
The engine orders multiple solutions by score and breaks ties by solution ID.
Cells with unresolved
values are treated as abstentions.
UniClean uses the local no-sampling FD workflow; predictions are captured before
its evaluation utility accesses the reference clean table. Rule translators preserve original strings
and coordinates and log the reason for unsupported translations.
The associated systems are described in their original
publications~\cite{llunatic2013,uniclean2025,katara2015}.

For BigDansing and Holistic, our statistical rule miner supplies approximate
functional dependencies, translated into the implementations' denial-constraint (DC)
format. Table~\ref{tab:legacy-rule-variants} preserves the \emph{+ LLM}
configurations, which substitute an earlier frozen dirty-only LLM rule
bank, using the same FD-to-DC translation. The LLM infers rules from dirty
tables, and the native engine selects replacement values.
The main task tables and diagnostic figures use the statistically mined-rule
configuration for each method.

\begin{table*}[t]
\caption{The table reports exact percentages for historical LLM-rule
variants over all 1,000 tables. C/D/R denote the three tasks.
Each task/configuration has one saved run. Attempt rate applies to
repair only. Failures and abstentions keep the full task denominators.}
\label{tab:legacy-rule-variants}
\centering\small
\begin{tabular*}{\textwidth}{@{\extracolsep{\fill}}llrrrrrrr@{}}
\toprule
Configuration & Task & P & R & $F_1$ & TP & FP & FN & Attempt \\
\midrule
BigDansing + LLM & D & 0.45 & 3.76 & 0.81 & 53 & 11599 & 1356 & -- \\
BigDansing + LLM & C & 0.00 & 0.00 & 0.00 & 0 & 11270 & 1093 & -- \\
BigDansing + LLM & R & 0.00 & 0.00 & 0.00 & 0 & 27 & 1093 & 2.47 \\
Holistic + LLM & D & 0.47 & 3.90 & 0.83 & 55 & 11758 & 1354 & -- \\
Holistic + LLM & C & 0.01 & 0.09 & 0.02 & 1 & 11395 & 1092 & -- \\
Holistic + LLM & R & 3.45 & 0.09 & 0.18 & 1 & 28 & 1092 & 2.65 \\
\bottomrule
\end{tabular*}
\end{table*}

The LLM workflows also require task-specific adaptations. Cocoon uses its native
string-standardization workflow; repair only
uses the recorded SQL-formatting variant~\cite{huang2024cleaning}.
CleanAgent uses the collaborating annotation, programming, and execution agents~\cite{qi2024cleanagent} with the
\texttt{runtime\_repair\_v1} execution adaptation in all main results. The
adaptation checks for valid output before stopping and permits limited retries
after execution errors. It supplies documentation for the installed DataPrep
API, keeps input values as strings, and checks that column names and row
positions are preserved. These changes are
evaluated together as one adaptation. Standardization covers email
addresses, phone numbers, dates, country names, and IP addresses.
Three repetitions use GPT-4o-2024-11-20
in place of the source's requested GPT-4o-2024-08-06. Model weights remain fixed. Detection is
inferred from actual edits; repair only supplies coordinates without answers.

Foundation-model (FM) data tasks are evaluated through separate spelling-detection and
value-imputation workflows~\cite{narayan2022foundation}. Hosted academic workflows
principally use GPT-4o; the selected FM repair workflow uses GPT-5.4.

\begin{table*}[t]
\caption{The table reports direct LLM results as percentages. Det., E2E, and Rep. denote
detection only, end-to-end correction, and repair only. Detection only and end-to-end correction cover all
1,000 tables; repair only covers all 1,093 replacement targets in
164 tables. P/R are means; SD is the sample standard deviation of $F_1$ across
three repetitions. Failed-table counts follow repetition order and remain in scoring.}
\label{tab:llm-repetitions}
\centering\small
\setlength{\tabcolsep}{3pt}
\begin{tabular*}{\textwidth}{@{\extracolsep{\fill}}llrrrrrrl@{}}
\toprule
Model & Prompt & Mean P & Mean R & $F_1$: Run 1 & Run 2 & Run 3 & Mean $F_1 \pm$ SD & Failed tables \\
\midrule
\multicolumn{9}{l}{\textit{Detection only}} \\
GPT-4.1 & Base & 12.55 & 37.47 & 17.80 & 18.81 & 19.77 & 18.79 $\pm$ 0.98 & 9/14/13 \\
GPT-4.1 & Prompt-tuned & 16.89 & 35.11 & 23.70 & 21.82 & 22.77 & 22.76 $\pm$ 0.94 & 9/7/5 \\
GPT-5.2 & Base & 5.70 & 54.13 & 10.56 & 9.76 & 10.60 & 10.31 $\pm$ 0.48 & 9/10/6 \\
GPT-5.2 & Prompt-tuned & 8.51 & 54.84 & 15.76 & 14.63 & 13.80 & 14.73 $\pm$ 0.99 & 8/6/5 \\
GPT-5.5 & Base & 32.15 & 55.93 & 42.64 & 39.29 & 40.50 & 40.81 $\pm$ 1.69 & 4/2/2 \\
GPT-5.5 & Prompt-tuned & 45.66 & 53.61 & 54.08 & 44.05 & 49.78 & 49.30 $\pm$ 5.03 & 0/0/0 \\
GPT-6-Astra & Base & 59.91 & 67.87 & 63.98 & 63.33 & 63.62 & 63.64 $\pm$ 0.32 & 0/0/0 \\
GPT-6-Astra & Prompt-tuned & 70.87 & 65.65 & 67.25 & 68.41 & 68.79 & 68.15 $\pm$ 0.81 & 0/0/0 \\
\midrule
\multicolumn{9}{l}{\textit{End-to-end correction}} \\
GPT-4.1 & Base & 17.39 & 41.23 & 23.41 & 24.94 & 25.01 & 24.46 $\pm$ 0.90 & 9/14/13 \\
GPT-4.1 & Prompt-tuned & 22.37 & 36.41 & 27.15 & 29.99 & 25.79 & 27.65 $\pm$ 2.14 & 9/7/5 \\
GPT-5.2 & Base & 8.19 & 53.64 & 14.93 & 13.33 & 14.38 & 14.21 $\pm$ 0.81 & 9/10/6 \\
GPT-5.2 & Prompt-tuned & 12.48 & 56.21 & 20.82 & 21.00 & 19.42 & 20.41 $\pm$ 0.87 & 8/6/5 \\
GPT-5.5 & Base & 39.70 & 64.41 & 51.04 & 48.79 & 47.44 & 49.09 $\pm$ 1.82 & 4/2/2 \\
GPT-5.5 & Prompt-tuned & 55.90 & 60.72 & 61.56 & 54.21 & 58.68 & 58.15 $\pm$ 3.71 & 0/0/0 \\
GPT-6-Astra & Base & 62.27 & 73.92 & 68.45 & 65.53 & 68.82 & 67.60 $\pm$ 1.80 & 0/0/0 \\
GPT-6-Astra & Prompt-tuned & 72.27 & 73.16 & 71.50 & 72.75 & 73.82 & 72.69 $\pm$ 1.16 & 0/0/0 \\
\midrule
\multicolumn{9}{l}{\textit{Repair only}} \\
GPT-4.1 & Base & 87.78 & 83.84 & 86.02 & 85.35 & 85.90 & 85.76 $\pm$ 0.36 & 0/0/0 \\
GPT-4.1 & Prompt-tuned & 89.00 & 84.84 & 89.56 & 85.23 & 85.81 & 86.87 $\pm$ 2.35 & 0/0/0 \\
GPT-5.2 & Base & 91.58 & 87.89 & 89.66 & 89.00 & 90.43 & 89.70 $\pm$ 0.71 & 0/0/0 \\
GPT-5.2 & Prompt-tuned & 92.34 & 88.20 & 90.20 & 90.62 & 89.85 & 90.22 $\pm$ 0.39 & 0/0/0 \\
GPT-5.5 & Base & 92.04 & 89.97 & 91.65 & 89.94 & 91.38 & 90.99 $\pm$ 0.92 & 0/0/0 \\
GPT-5.5 & Prompt-tuned & 92.49 & 90.94 & 91.83 & 91.60 & 91.71 & 91.71 $\pm$ 0.12 & 0/0/0 \\
GPT-6-Astra & Base & 94.05 & 93.05 & 93.57 & 93.51 & 93.56 & 93.55 $\pm$ 0.03 & 0/0/0 \\
GPT-6-Astra & Prompt-tuned & 94.23 & 93.72 & 94.22 & 93.99 & 93.71 & 93.98 $\pm$ 0.25 & 0/0/0 \\
\bottomrule
\end{tabular*}
\end{table*}

\FloatBarrier
\begin{table*}[t]
\caption{The table reports coding-agent detection diagnostics. The three error-type columns give
recall (\%); inconsistency combines representation, semantic-domain, and
numerical-domain findings by location union. Time is mean wall time per saved
table invocation. The Tools/table column counts native tool invocations
per table (completed shell commands for Codex).}
\label{tab:coding-agent-details}
\centering\small
\setlength{\tabcolsep}{3pt}
\begin{tabular*}{\linewidth}{@{\extracolsep{\fill}}llrrrrr@{}}
\toprule
Model & Harness & Spelling & Formatting & Inconsistency & s/table & Tools/table \\
\midrule
GPT-6-Astra & Codex & 87.89 & 88.15 & 48.40 & 35.4 & 4.49 \\
GPT-6-Astra & Copilot & 88.67 & 88.15 & 49.79 & 29.4 & 5.42 \\
\bottomrule
\end{tabular*}
\end{table*}

\stitle{Native coding-agent end-to-end correction and detection only.}
The two configurations pair GPT-6-astra with Codex CLI 0.158.0 and Copilot
CLI 1.0.88. Both use nominal \texttt{low} reasoning,
four historical error definitions, and the same frozen 1,000-table population.
The Astra instruction asks agents to find and correct errors, returning null
only when a replacement is uncertain. Each independent session receives only
its dirty CSV, headers, and definitions. The CSV is mounted read-only; agents
may create scripts and execute Python with pandas, NumPy, and SciPy. Separate
filesystem and process namespaces hide benchmark labels, other tables, and
previous outputs. Provider connections pass through an allowlisted proxy;
the task prohibits web search, package installation, other model calls, and
subagents. Native system prompts and tool interfaces remain part of the
evaluated CLI. End-to-end correction and detection only share one session per table;
repair only uses separate sessions and task instructions.

Agents must save a JSON issue list with zero-based row coordinates, exact
column names and observed strings, error type, explanation, confidence, and
the proposed replacement or null. A validator rejects malformed outputs, duplicate
coordinates, and observed strings that disagree with the CSV. Each task has
a five-minute deadline and one session at a time per configuration.
The artifact includes the exact task text.
Capacity interruptions are retried without accuracy feedback. Codex completes
997 tables, with three five-minute timeouts; Copilot completes
all 1,000. Failed outputs contribute no predictions, and all tables remain
in the scoring population. Timing averages use the final invocation used for evaluation
for each table, including timeouts.

End-to-end correction scores the literal replacement strings in the issue lists
over all 1,000 tables and 1,093 eligible targets. We treat null, missing, and unchanged
values as abstentions; empty strings remain valid proposed values. Correct replacements
count as TP. Wrong values and changes outside eligible targets count as FP,
and unresolved targets count as FN. The standard annotation immunity rules apply.
Table~\ref{tab:coding-agent-task-details} reports precision, recall, and $F_1$
for all three tasks. Det., E2E, and Rep. denote detection only, end-to-end correction,
and repair only. End-to-end correction and detection only share the same inference cost and time.

\begin{table*}[t]
\caption{The table reports coding-agent precision, recall, and $F_1$ (\%) from one run per
configuration. End-to-end correction and detection only cover 1,000 tables; repair only covers 164 tables. Abstentions and failed outputs keep targets
in the recall denominator.}
\label{tab:coding-agent-task-details}
\centering\small
\setlength{\tabcolsep}{3pt}
\begin{tabular*}{\textwidth}{@{\extracolsep{\fill}}llrrrrrrrrr@{}}
\toprule
 & & \multicolumn{3}{c}{Detection only} & \multicolumn{3}{c}{End-to-end correction} & \multicolumn{3}{c}{Repair only} \\
\cmidrule(lr){3-5}\cmidrule(lr){6-8}\cmidrule(l){9-11}
Model & Harness & P & R & $F_1$ & P & R & $F_1$ & P & R & $F_1$ \\
\midrule
GPT-6-Astra & Codex & 58.67 & 67.21 & 62.65 & 57.49 & 75.48 & 65.27 & 93.66 & 91.86 & 92.75 \\
GPT-6-Astra & Copilot & 58.67 & 68.20 & 63.08 & 57.59 & 76.03 & 65.54 & 93.83 & 91.86 & 92.83 \\
\bottomrule
\end{tabular*}
\end{table*}

Table~\ref{tab:coding-agent-details} compares detection recall for the three
types. Codex and Copilot have similar Astra recall, but
Copilot has lower mean invocation time.

For uncertainty, we resample all 1,000 tables with replacement 10,000 times
(seed 20261002), using identical table draws within each model pair. We sum
TP/FP/FN over each draw and recompute $F_1$; the 2.5th and 97.5th
percentiles bound the difference. The paired 95\% table-bootstrap interval for the $F_1$ difference is [-1.23, 2.20] percentage points for Astra (Copilot minus Codex).

\stitle{Native coding-agent repair only.}
The same two model--CLI configurations receive the dirty CSV and a read-only
list of eligible error coordinates, without error types or accepted replacements.
All use one shared, unoptimized repair instruction, the same isolation,
\texttt{low} reasoning, and five-minute deadline as detection.
One session runs at a time per configuration. A three-table engineering pilot
precedes the single full run on 164 tables and 1,093 targets; pilot outputs are
excluded. Each response must contain exactly one string or null per supplied
coordinate. Extra, duplicated, or altered coordinates invalidate the table's
output; null and unchanged values abstain. Replacement matching is exact.

Codex and Copilot complete all 164 tables with valid outputs.
For this task, paired bootstrap draws resample the 164 tables, keeping the
same seed, draw count, and percentile procedure as detection.
The paired 95\% table-bootstrap interval for the repair $F_1$ difference is [-0.56, 0.73] percentage points for Astra (Copilot minus Codex).

\stitle{Direct LLM end-to-end correction, detection only, and prompt selection.}
Each request supplies one complete dirty table, including its headers and
original strings, and asks for coordinates and proposed replacements using the
historical categories of typo, representation inconsistency, semantic
incompatibility, and numeric outliers. Typo covers spelling and formatting;
the other three categories map to the current inconsistency type.
The base prompt fixes these historical definitions and the output
schema. The strategy writer receives only the current strategy and aggregate
error diagnostics; it receives no table values, labels, coordinates, or
benchmark examples. Deterministic checks and an LLM judge reject strategies
that change the task or introduce benchmark-specific information.

The fixed 200-table selection subset is stratified by whether a table contains
labeled errors and covers every error type. It contains 34 error-bearing
and 166 no-error tables. Each repetition uses three rounds of three accepted
strategies. Each round starts from the strategy with the highest
initial-response development score found so far. We then apply a uniform
failure-recovery pass and select the prompt with the highest development
$F_1$ among those with valid responses for all 200 tables. The base prompt is
eligible, and the earliest candidate wins ties. The selected
prompt is locked before its full-population comparison. Each model receives
that same prompt. Independent
response caches separate repetitions; within a repetition, identical development
responses are reused when assembling the corresponding 1,000-table result.

Responses must preserve coordinates and original strings and pass the output
schema. Each table has two validation attempts, followed by one additional
two-attempt invocation for nonterminal failures; successful responses and
explicit provider rejections are saved. Final failed tables keep their
error denominator. Prompt generation initially allowed four writer attempts
plus four recovery attempts per round. One repetition exhausted this budget;
a recorded continuation increased the recovery ceiling to 32, keeping
approved strategies and completed responses.
Model weights remain fixed. GPT-5.2 and GPT-5.5 use reasoning effort
\texttt{none}, GPT-6-astra uses \texttt{low}, and GPT-4.1 omits that parameter.

For detection, Table~\ref{tab:llm-repetitions} keeps all three selected prompts and their
base-prompt comparisons. The historical representation-inconsistency
instructions ask for minority variants, whereas some detection labels cover additional group
members whose original values are accepted.

The same responses supply error locations for detection and proposed values
for end-to-end correction.
Null replacements and strings identical to the input make no change;
other proposed values are matched exactly against accepted replacements.
Ambiguous, excluded, and no-op-acceptable cells keep the benchmark's scoring
immunity. Every run keeps all 1,093 replacement targets, including those in failed
tables. We select the prompt by development detection $F_1$ and use it
unchanged for both evaluations, without additional model calls.

\stitle{Direct LLM repair only.}
A separate three-repetition campaign supplies each dirty table and its eligible
error coordinates, with no accepted values, error types, or annotation
explanations. Its task-specific base prompt and output schema require exactly
one replacement string or null per supplied cell; extra or duplicate locations
are invalid. Unchanged strings and nulls count as abstentions. The original
200-table selection subset contains 210 eligible targets in 32 tables. Tables
without targets need no repair call; the full task covers all 1,093 targets
in 164 tables.

Prompt selection is separate for each target model. The initial pool contains
the base and six author-defined generic strategies covering minimal edits,
inspection of the complete value, confirmed error locations, spelling versus representation,
local counterparts, and conservative reconstruction. Each candidate is evaluated
three times on the 32 selection tables. Selection maximizes mean $F_1$
among completely executed candidates; the base wins ties.

After inspecting initial full-population comparisons, we expanded GPT-5.2's
pool with four small additions to the base strategy and three Astra-generated
strategies. Astra received the current strategy and aggregate selection-set
diagnostics, including recall by error type, but no table values or accepted
replacements. Deterministic checks and an Astra judge screened these candidates.
GPT-5.2 evaluated and ranked all 14 candidates by the same three-run selection
mean. The other models saved seven candidates.

Each selected prompt is then fixed for three full-population comparisons with
the base. The initial comparisons use fresh responses, including for selection
tables. When later pool expansions repeat a request, they reuse the identical
successful response and original base comparison. Each request allows four attempts. All 24 final
comparisons complete without failed tables, using the same reasoning settings
as detection. Supplied positions, raw responses, prompt choices, and exact
replacement scores were independently audited. Table~\ref{tab:llm-repetitions}
keeps all repetitions, including individual decreases despite higher means.

\stitle{Inference cost and latency.}
Table~\ref{tab:llm-resources} summarizes accuracy, runtime, and reference cost
for direct LLMs and coding agents. Table~\ref{tab:inference-resources} binds
the detailed resource measurements to the outputs
used in the task tables. API rows average the three full-population runs;
agent rows describe their single original run. Detection only and end-to-end correction
share responses within each API or agent configuration and incur one inference cost.
Repair only covers the
164 tables with eligible targets. Resource totals cover the selected evaluation calls.
The API audit matches request identities to telemetry across cache provenance,
including selected development-table responses reused in full evaluation.
Retries within these API requests contribute to usage and time. Native-agent
rows include the final invocation used for evaluation per table.

We measure time as the mean accumulated invocation latency per table. API query durations
include admission waits and retries, while native durations include CLI startup,
model calls, and tool execution. Serial hours sum these durations over the
population. In particular, Astra's base API detection
is slower than either agent configuration, whereas its API with the selected prompt is faster.

API dollars apply the campaign's frozen September 30 reference prices to
observed usage, including cache discounts and separately priced cache writes.
Per million tokens, the input, cached-input, and output rates are
\$2, \$0.50, and \$8 for GPT-4.1, and \$1.75, \$0.175, and \$14 for GPT-5.2.
The corresponding rates are \$5, \$0.50, and \$30 for GPT-5.5, and
\$10, \$1, and \$50 for Astra. Astra cache writes use a \$12.50 rate.
Calls with recorded usage contribute to reference-dollar estimates. Agent
rows report token usage, latency, and provider usage units. Input totals include cache reads and
writes once; output totals include reported reasoning tokens.

Cache history can change estimated cost without a comparable change in token
volume. For example, Astra repair reads 98.2\% of base input tokens from
cache versus 71.4\% for the tuned prompt, explaining much of the difference
between \$2.27 and \$4.42. Across API configurations with selected prompts, repair costs
\$1.05--\$4.42 per run. Native repair processes 5.38--12.72 million input
tokens, while direct prompting uses about 0.70 million. The Astra agents take
5.4--8.9 times the latency of Astra's API with the selected prompt, without
improving repair $F_1$.
Thus, higher resource use does not consistently improve benchmark accuracy.

\begin{table*}[t]
\caption{The table compares final $F_1$ and resource use for direct LLMs and coding agents.
Time is mean seconds per table; cost applies reference prices to recorded
usage. Det., E2E, and Rep. denote detection only, end-to-end correction,
and repair only. End-to-end correction covers 1,000 tables; repair only covers 164.}
\label{tab:llm-resources}
\centering\cbtablefont
\setlength{\tabcolsep}{4pt}
\begin{tabular*}{\textwidth}{@{\extracolsep{\fill}}llrrrrrrr@{}}
\toprule
 & & \multicolumn{3}{c}{Final $F_1$ (\%)} & \multicolumn{2}{c}{Time (s/table)} & \multicolumn{2}{c}{Cost (USD/run)} \\
\cmidrule(lr){3-5}\cmidrule(lr){6-7}\cmidrule(l){8-9}
Model & Interface / prompt & Det. & E2E & Rep. & E2E & Rep. & E2E & Rep. \\
\midrule
GPT-4.1 & API Base & 18.79 & 24.46 & 85.76 & 18.5 & 4.4 & 13.44 & 1.07 \\
GPT-4.1 & API Prompt-tuned & 22.76 & 27.65 & 86.87 & 4.8 & 3.1 & 12.24 & 1.27 \\
GPT-5.2 & API Base & 10.31 & 14.21 & 89.70 & 24.4 & 2.9 & 21.89 & 1.08 \\
GPT-5.2 & API Prompt-tuned & 14.73 & 20.41 & 90.22 & 7.5 & 3.0 & 17.61 & 1.05 \\
GPT-5.5 & API Base & 40.81 & 49.09 & 90.99 & 29.9 & 2.1 & 24.83 & 2.57 \\
GPT-5.5 & API Prompt-tuned & 49.30 & 58.15 & 91.71 & 23.5 & 2.1 & 22.83 & 3.64 \\
GPT-6-Astra & API Base & 63.64 & 67.60 & 93.55 & 56.7 & 4.9 & 26.89 & 2.27 \\
GPT-6-Astra & API Prompt-tuned & 68.15 & 72.69 & 93.98 & 24.5 & 4.6 & 47.70 & 4.42 \\
\midrule
GPT-6-Astra & Codex & 62.65 & 65.27 & 92.75 & 35.4 & 40.5 & -- & -- \\
GPT-6-Astra & Copilot & 63.08 & 65.54 & 92.83 & 29.4 & 24.6 & -- & -- \\
\bottomrule
\end{tabular*}
\end{table*}

\begin{table*}[t]
\caption{The table reports mean inference resources over three full API runs
and one run per agent. End-to-end correction and detection only share the first block's resources.
Input tokens are reported in millions and output tokens in thousands; input
totals include cached tokens. $^{a}$ marks API reference estimates.
$^{b}$ denotes Copilot premium-request units. $^{c}$ counts mean API SDK calls
without recorded usage. Dashes indicate unavailable or inapplicable values.}
\label{tab:inference-resources}
\centering\small
\setlength{\tabcolsep}{3pt}
\begin{tabular*}{\textwidth}{@{\extracolsep{\fill}}llrrrrrrr@{}}
\toprule
Model & Interface & s/table & Serial h & Input M & Output k & USD$^{a}$ & PR$^{b}$ & Unpriced$^{c}$ \\
\midrule
\multicolumn{9}{l}{\textit{End-to-end correction / detection only: 1,000 tables per run}} \\
GPT-4.1 & API Base & 18.5 & 5.13 & 9.64 & 536.6 & 13.44 & --- & 0.0 \\
GPT-4.1 & API Prompt-tuned & 4.8 & 1.32 & 9.40 & 350.4 & 12.24 & --- & 0.7 \\
GPT-5.2 & API Base & 24.4 & 6.79 & 9.14 & 1181.5 & 21.89 & --- & 0.0 \\
GPT-5.2 & API Prompt-tuned & 7.5 & 2.08 & 9.26 & 785.5 & 17.61 & --- & 1.0 \\
GPT-5.5 & API Base & 29.9 & 8.30 & 8.71 & 232.9 & 24.83 & --- & 56.7 \\
GPT-5.5 & API Prompt-tuned & 23.5 & 6.52 & 8.85 & 154.2 & 22.83 & --- & 14.0 \\
GPT-6-Astra & API Base & 56.7 & 15.76 & 8.61 & 154.5 & 26.89 & --- & 11.7 \\
GPT-6-Astra & API Prompt-tuned & 24.5 & 6.82 & 8.87 & 136.8 & 47.70 & --- & 9.0 \\
GPT-6-Astra & Codex & 35.4 & 9.84 & 74.29 & 895.3 & --- & --- & --- \\
GPT-6-Astra & Copilot & 29.4 & 8.17 & 91.12 & 952.7 & --- & 999 & --- \\
\midrule
\multicolumn{9}{l}{\textit{Repair only: 164 tables per run}} \\
GPT-4.1 & API Base & 4.4 & 0.20 & 0.70 & 30.4 & 1.07 & --- & 0.0 \\
GPT-4.1 & API Prompt-tuned & 3.1 & 0.14 & 0.70 & 30.4 & 1.27 & --- & 0.0 \\
GPT-5.2 & API Base & 2.9 & 0.13 & 0.70 & 24.7 & 1.08 & --- & 0.0 \\
GPT-5.2 & API Prompt-tuned & 3.0 & 0.13 & 0.70 & 24.7 & 1.05 & --- & 0.0 \\
GPT-5.5 & API Base & 2.1 & 0.10 & 0.70 & 24.7 & 2.57 & --- & 0.0 \\
GPT-5.5 & API Prompt-tuned & 2.1 & 0.09 & 0.70 & 24.7 & 3.64 & --- & 0.0 \\
GPT-6-Astra & API Base & 4.9 & 0.22 & 0.70 & 29.2 & 2.27 & --- & 0.0 \\
GPT-6-Astra & API Prompt-tuned & 4.6 & 0.21 & 0.70 & 29.1 & 4.42 & --- & 0.0 \\
GPT-6-Astra & Codex & 40.5 & 1.85 & 9.63 & 117.9 & --- & --- & --- \\
GPT-6-Astra & Copilot & 24.6 & 1.12 & 10.69 & 109.0 & --- & 164 & --- \\
\bottomrule
\end{tabular*}
\end{table*}

\stitle{Industrial workflows.}
We use Excel's AutoClean (Clean Data) tool to detect errors and apply suggested fixes.
Playwright captures cell locations and replacement values for evaluation.
Detection scoring spans
1,000 tables and produces 346 TP, 80 FP, and 1,063 FN. Count-derived precision is 81.22\%,
recall is 24.56\%, and $F_1$ is 37.71\%.
Independent scoring of the same saved
values produces 278 TP, 87 FP, and 815 FN for correction. Precision is 76.16\%, recall is 25.43\%,
and $F_1$ is 38.13\%. The historical mapper uses captured Apply values where
available and otherwise reconstructs complete replacement strings from suggestions.
At all 437 saved locations, the header and original value match the
frozen input.
The artifact binds the archived score, predictions, scope, filter, mapper, and
scoring inputs by hash. The diagnostics classify unresolved Excel targets as
completed execution.

Google Sheets completes the selected detection and cleanup-application workflows
over 1,000 tables. For detection
scoring, suggestions about entire rows or columns are expanded to their cells.
Cleanup Apply is scored from recorded value replacements. Repair only is unsupported for
these interfaces.
The artifact records capture dates, recipe hashes, input compatibility checks,
screenshots and displayed grids.

\stitle{Reproduction and method eligibility.}
The selected-result manifest binds score files, predictions, per-table counts,
source groups, execution states, accepted-value matching, and input/capture hashes.
It keeps every selected repetition, exact and relaxed-matching results, bootstrap
intervals and paired differences, and support for each rule type and candidate evidence.
Within each run, per-table TP/FP/FN totals must reproduce its scores, including
failed runs and completed runs that propose no changes. Source subsets partition
the population. The workflow comparisons use
2,000 table-bootstrap resamples~\cite{efron1979bootstrap} with seed 20260920, reusing draws across
methods and constraint settings. Inference settings and time limits are recorded
for each run; LLUNATIC and UniClean use 300 seconds per table.

Pipelines requiring model training or fine-tuning on benchmark data are
ineligible. Tuple-deleting RuleRepair is also excluded from the correction
comparison; the artifact records the remaining method eligibility decisions.
\endgroup

\section{Additional Tasks and Evaluation}
\label{sec:appendix:additional-tasks}
\subsection{Tasks}
\label{sec:appendix:tasks}
\label{sec:appendix:task-rationale}
We evaluate three tasks on the same 1,000 dirty tables using the verdicts
and corrections established through human review
(Section~\ref{sec:construction:labels}).
In \emph{end-to-end correction}, a method must find error locations and supply
corrected values. In \emph{detection only}, it returns only the error locations.
For \emph{repair only}, we supply the error locations and ask the
method to choose replacements. This separates the choice of a
replacement from the search for the \CBCell{} to change.

Reviewers may accept several corrections for an error; these alternatives
form its set of \emph{accepted replacements}. A method can therefore locate
an error correctly yet fail to supply an accepted replacement.

For detection, we use the error locations reported by each method. When a
method returns only a cleaned table, we treat the changed \CBCells{} as its
detections.

\subsection{Evaluation Metrics}
\label{sec:appendix:task-metrics}
Detection counts a true positive ($TP$) when a prediction matches the
location of a labeled error. A prediction at another scored location counts
as a false positive ($FP$), and a labeled error that the method misses counts
as a false negative ($FN$). Predictions on ambiguous \CBCells{} are exempt from
false-positive penalties. Skipped or excluded locations are exempt from both
false positives and false negatives in all three tasks. Error frequencies
exclude skipped, excluded, and ambiguous cells.

End-to-end correction and repair only evaluate acceptable changes at labeled locations.
Some labeled \CBCells{} can keep their original values. A group of equivalent
values with different representations may adopt one member's representation,
allowing that member to keep its original value. The accepted correction
sets for 316 labeled errors include the original value. We define
\emph{replacement targets} as labeled error locations whose accepted
replacements all require changing the original value. This leaves 1,093
replacement targets for correction and repair, while detection evaluates
all 1,409 labeled errors. End-to-end correction and repair only score individual value changes.

An accepted replacement at a target location counts as a true positive in
correction and repair. We count an unacceptable replacement or a scored
change outside the replacement targets as a false positive. Leaving a target
unchanged earns no true positive. Changes at ambiguous \CBCells{} and at
error locations whose original values are accepted are exempt from scoring.

Let $N$ count labeled errors for detection or \CBCells{} requiring a change for
correction and repair. We compute precision, recall, and $F_1$ from
counts summed across tables within each run:
\[
 P=\frac{TP}{TP+FP},\qquad R=\frac{TP}{N},\qquad
 F_1=\frac{2PR}{P+R}.
\]
The recall denominator for correction and repair still includes targets that
remain unchanged or receive an incorrect replacement. Changing a target to
the wrong value therefore adds a false positive while leaving that target
unrecovered. We report all three metrics as percentages and average the
scores across runs.


We also report scores for each error type using the reference labels.
For example, the spelling breakdown includes spelling errors and false
positives on clean \CBCells{}. It excludes errors labeled only as formatting or
inconsistency. A cell with multiple types contributes to each applicable
breakdown, but only once to the overall score.

For inconsistency findings involving several \CBCells{} or records, evaluation
requires the complete finding. For duplicates, we match unordered row
pairs. Relation violations match the recorded relationship subtype and its
participating rows and columns. Cross-table inconsistency matches the
complete set of conflicting \CBCells{}. These tasks use their own target counts
and scores. Appendix~\ref{sec:analysis:broader} specifies their matching and
correction protocols.



\begin{table*}[t]
\caption{Detection only is reported as paired precision (P) and recall (R)
for the three error types, with overall P/R first in bold.
Values are percentages (\%) averaged across runs.
Scores by error type share false positives on clean \CBCells{}. Colors use the same 0--100
scale as Table~\ref{tab:academic-e2e}.}
\label{tab:academic-detection}
\centering
\includegraphics[width=\textwidth]{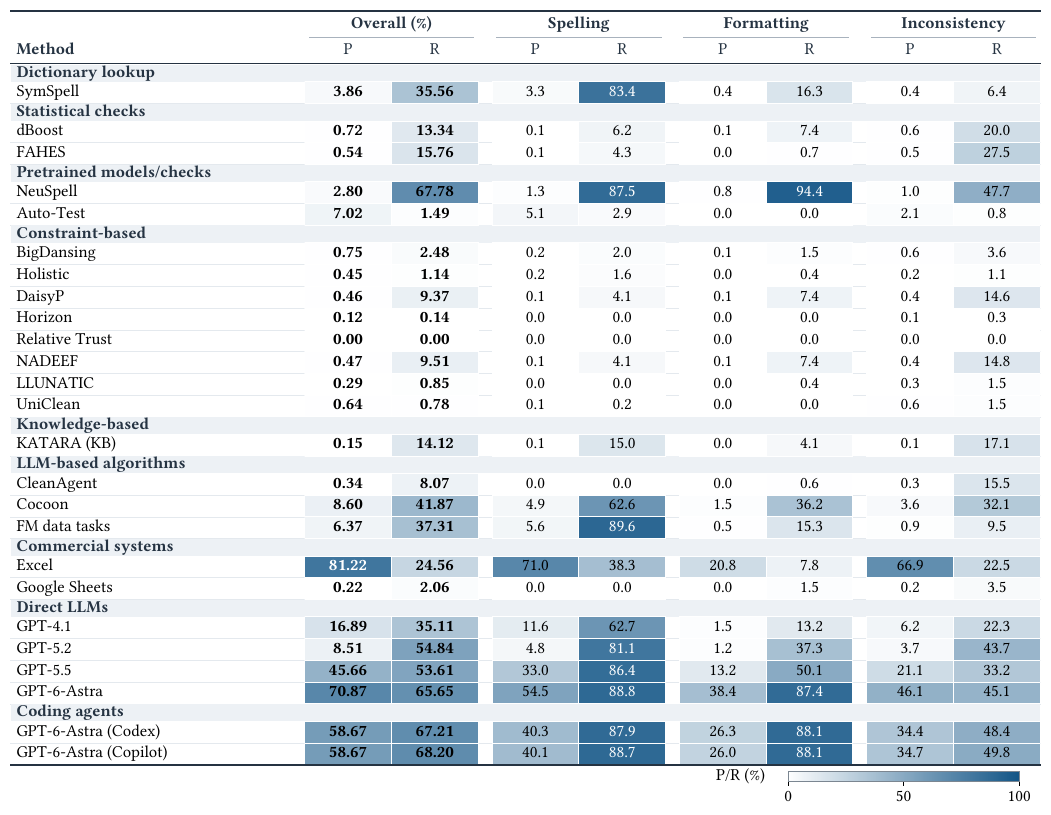}
\end{table*}

\subsection{Detection Only and Repair Only}
\label{sec:analysis:detection}
\label{sec:analysis:correction}

A workflow can lose end-to-end accuracy by missing errors, choosing wrong
replacements, or changing other values. The detection-only task evaluates the
locations it selects, while repair only tests its replacements
when the error locations are supplied.

The detection results show that NeuSpell finds many labeled errors but also
flags many other \CBCells{}. It detects \CBNeuSpellDR{} of labeled errors, but only
\CBNeuSpellDP{} of its scored detections match error labels
(Table~\ref{tab:academic-detection}). Cocoon detects \CBCocoonDR{} with
\CBCocoonDP{} precision. For both workflows, most reported locations are
outside the labeled errors. Acting on these locations creates the incorrect
changes that limit their end-to-end correction scores.

Prompt selection improves direct-LLM detection $F_1$ in every model and
repetition. GPT-5.5 gains 8.49 percentage points on average, reaching
49.30\%, and GPT-6-astra reaches 68.15\%. For these two models, the gain
comes from reducing false alarms at the cost of missing more errors: precision
increases and recall decreases. GPT-4.1 and GPT-5.2 also improve but remain
below 23\% mean $F_1$.

With Astra, Copilot exceeds Codex by 0.43 percentage points in detection $F_1$, and the paired
table-bootstrap interval includes zero~\cite{efron1979bootstrap}.
The Astra agents reach about 63\% detection $F_1$ and 65\% end-to-end $F_1$
(Tables~\ref{tab:academic-detection} and~\ref{tab:academic-e2e}). They correct
more than 75\% of replacement targets, but precision remains near 57\%.
Most incorrect edits occur outside these targets.

\begin{table}[t]
\caption{The table reports exact precision, recall, and $F_1$ (\%)
for repair only.}
\label{tab:academic-correction}
\centering\cbtablefont
\setlength{\tabcolsep}{2.4pt}
\begin{tabular*}{\linewidth}{@{\extracolsep{\fill}}lrrr@{}}
\toprule
Method & P & R & $F_1$ \\
\midrule
\multicolumn{4}{@{}l}{\textit{Dictionary lookup}} \\
SymSpell & 70.35 & 31.47 & 43.49 \\
\midrule
\multicolumn{4}{@{}l}{\textit{Pretrained models/checks}} \\
NeuSpell & 40.63 & 30.74 & 35.00 \\
\midrule
\multicolumn{4}{@{}l}{\textit{Constraint-based}} \\
BigDansing & 36.36 & 0.73 & 1.43 \\
Holistic & 30.00 & 0.55 & 1.08 \\
DaisyP & 0.00 & 0.00 & 0.00 \\
Horizon & 54.55 & 0.55 & 1.09 \\
Relative Trust & 0.00 & 0.00 & 0.00 \\
NADEEF & 80.00 & 0.73 & 1.45 \\
\midrule
\multicolumn{4}{@{}l}{\textit{LLM workflows}} \\
CleanAgent & 57.17 & 13.66 & 21.68 \\
Cocoon & 75.41 & 68.01 & 71.51 \\
FM data tasks & 0.46 & 0.46 & 0.46 \\
\midrule
\multicolumn{4}{@{}l}{\textit{Direct LLMs}} \\
GPT-4.1 & 89.00 & 84.84 & 86.87 \\
GPT-5.2 & 92.34 & 88.20 & 90.22 \\
GPT-5.5 & 92.49 & 90.94 & 91.71 \\
GPT-6-Astra & 94.23 & 93.72 & 93.98 \\
\midrule
\multicolumn{4}{@{}l}{\textit{Coding agents}} \\
GPT-6-Astra (Codex) & 93.66 & 91.86 & 92.75 \\
GPT-6-Astra (Copilot) & 93.83 & 91.86 & 92.83 \\
\bottomrule
\end{tabular*}
\end{table}

SymSpell isolates the benefit of restricting where a workflow can edit. In
end-to-end correction, it changes 489 replacement targets and corrects 344,
but also changes 12,493 non-target \CBCells{}. Supplying locations preserves the
same 344 successful corrections while preventing the non-target edits. Recall
stays unchanged, and repair $F_1$ rises to \CBSymSpellCF{}
(Table~\ref{tab:academic-correction}). NeuSpell likewise keeps its correction
recall and reaches \CBNeuSpellCF{} repair $F_1$. These workflows improve
precision because they stop editing other \CBCells{}; they find no additional
replacement values.

With supplied locations, Cocoon's repair-specific procedure reaches
\CBCocoonCF{} repair $F_1$.

Replacement generation also limits performance when locations are supplied.
CleanAgent's adapted pipeline returns valid outputs for
999--1,000 tables per run, yet corrects only 51 targets and makes
33,265--34,015 scored incorrect changes in end-to-end correction. Even with
supplied locations, it attempts replacements for only 22.05\% of eligible
errors. The FM repair workflow attempts nearly every target, but only
four to seven proposed values match accepted replacements. CleanAgent often
leaves a supplied target untouched; FM usually proposes a value but seldom
an accepted one.

Direct LLMs and coding agents usually choose accepted replacements when given the
targets. All configurations exceed Cocoon's \CBCocoonCF{} repair $F_1$:
direct LLMs with the selected repair prompts achieve 86.87--93.98\%,
and coding agents achieve 92.75--92.83\%. Repair-specific prompt selection
improves direct LLM mean $F_1$ by 0.43--1.11 percentage points. These results
show that most targets can be corrected in this setting.

The observed gap between agents is smaller for repair only than for detection only
or end-to-end correction. The paired confidence interval for the repair $F_1$ difference
between Copilot and Codex includes zero.

\subsection{End-to-End Outcomes}
\label{sec:appendix:failure-comparison}
Table~\ref{tab:failure-outcomes} reports end-to-end outcomes for all
constraint-based and LLM methods, including those in
Table~\ref{tab:failure-outcomes-selected}.

\begin{table}[t]
\centering
\caption{End-to-end correction outcomes, averaged over each method's reported runs.}
\label{tab:failure-outcomes}
\begingroup
\setlength{\tabcolsep}{3pt}
\small
\begin{tabular*}{\columnwidth}{@{\extracolsep{\fill}}lrrrr@{}}
\toprule
& \multicolumn{3}{c}{1,093 errors requiring correction} & Clean \\
Method & Correct & Unchanged & Wrong & edits \\
\midrule
\multicolumn{5}{@{}l}{\textit{Constraint-based}} \\
BigDansing & 8 & 1,073 & 12 & 3,987 \\
Holistic & 3 & 1,079 & 11 & 3,250 \\
DaisyP & 0 & 1,093 & 0 & 14 \\
Horizon & 1 & 1,091 & 1 & 1,736 \\
Relative Trust & 0.0 & 1,093.0 & 0.0 & 3,398.0 \\
NADEEF & 5 & 1,086 & 2 & 1,167 \\
LLUNATIC & 2 & 1,089 & 2 & 4,067 \\
UniClean & 1 & 1,090 & 2 & 1,712 \\
\midrule
\multicolumn{5}{@{}l}{\textit{LLM workflows}} \\
CleanAgent & 51.0 & 1,034.3 & 7.7 & 33,699.0 \\
Cocoon & 402.0 & 581.0 & 110.0 & 6,263.7 \\
\midrule
\multicolumn{5}{@{}l}{\textit{Direct LLMs}} \\
GPT-4.1 & 398.0 & 674.0 & 21.0 & 1,365.3 \\
GPT-5.2 & 614.3 & 447.7 & 31.0 & 4,289.0 \\
GPT-5.5 & 663.7 & 386.3 & 43.0 & 482.7 \\
GPT-6-Astra & 799.7 & 240.3 & 53.0 & 255.0 \\
\midrule
\multicolumn{5}{@{}l}{\textit{Coding agents}} \\
GPT-6-Astra (Codex) & 825 & 213 & 55 & 555 \\
GPT-6-Astra (Copilot) & 831 & 208 & 54 & 558 \\
\bottomrule
\end{tabular*}
\endgroup
\end{table}

\begin{figure}[t]
\centering
\includegraphics[width=.96\columnwidth]{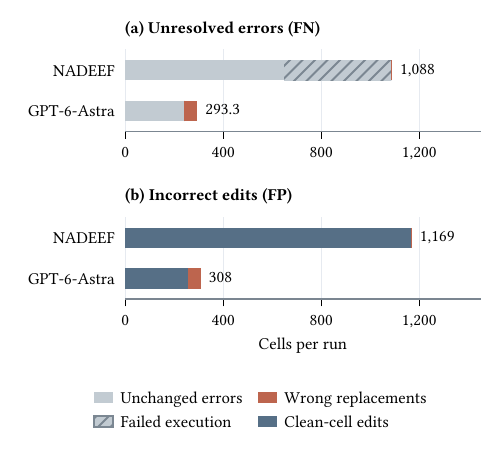}
\caption{Unresolved errors and incorrect edits for NADEEF (one run) and Astra
(three-run means). Hatching marks errors in failed tables.}
\label{fig:failure-comparison}
\Description{Two stacked horizontal bar charts compare the highest-scoring
constraint and LLM configurations. NADEEF leaves 649 errors unchanged in
completed tables and 437 in failed tables, and proposes two wrong replacements.
Astra leaves 240.3 errors unchanged and proposes 53 wrong replacements per run.
The second chart separates clean-cell edits, 1167 for NADEEF and 255 for Astra,
from those wrong replacements.}
\end{figure}

Figure~\ref{fig:failure-comparison} supplements the end-to-end error analysis
in Section~\ref{sec:analysis:errors}. It separates unresolved errors from
incorrect edits for NADEEF and Astra.

\begin{figure*}[t]
\centering
\includegraphics[width=\textwidth]{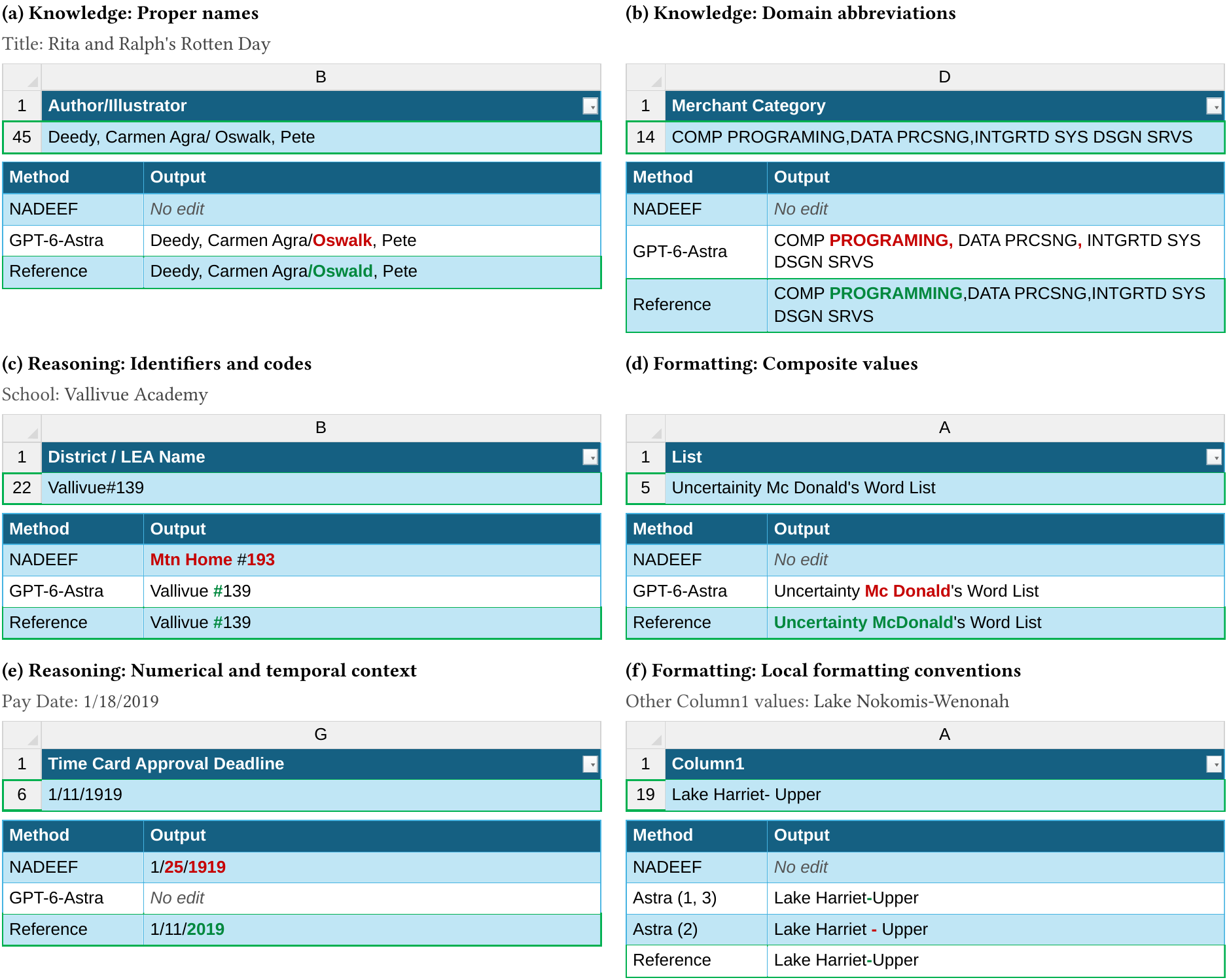}
\caption{Full six-case comparison of NADEEF and Astra. Distinct Astra outputs are shown separately.}
\label{fig:failure-examples-full}
\Description{The original six cases compare proper names, domain abbreviations,
identifiers, composite values, payroll dates, and local formatting conventions.
Each keeps the source excerpt, method outputs, and accepted reference.}
\end{figure*}

\section{Detection Only and Source Breakdowns}
\label{sec:appendix:source-accuracy}


\begin{figure}[t]
\centering
\includegraphics[width=\columnwidth]{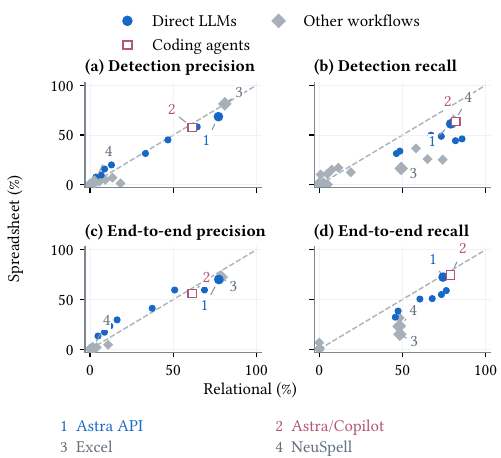}
\caption{The plots compare mean scores across runs for all applicable
methods in the two sources. Points above the diagonal score higher on spreadsheets; numbers
identify four reference workflows.}
\label{fig:source-accuracy}
\Description{Four scatterplots in a compact two-by-two layout share axis labels
and show precision and recall for detection and end-to-end correction. Every point
compares the same method's relational score on the horizontal axis with its
spreadsheet score on the vertical axis. A dashed equality line distinguishes
the source with the higher score. Circles denote direct LLMs, open squares
denote coding agents, and diamonds denote other workflows. Numbered labels
match the key below the plots: 1 Astra API, 2 Astra with Copilot, 3 Excel,
and 4 NeuSpell.}
\end{figure}

Tables~\ref{tab:academic-e2e} and~\ref{tab:academic-detection} separate
the three error types. Spelling and formatting have
512 and 270 targets, respectively, in both detection and correction. Inconsistency
has 721 detection targets but 405 replacement targets: 316 \CBCells{} already contain
an accepted representation and are exempt from correction scoring
(Section~\ref{sec:problem:metrics}). Inconsistency recall therefore uses
different denominators in the two tasks.


The strongest LLM configurations miss a larger share of inconsistencies among
values than of spelling or formatting errors. GPT-6-astra with the
selected prompt detects 88.8\% of spelling errors and 87.4\% of formatting errors, but only
45.1\% of inconsistency targets. Astra with Codex or Copilot shows the
same gap. Here, inconsistency includes domain violations and disagreements
among equivalent values, including members whose original forms are
accepted; row pairs and complete cross-table conflicts are evaluated
separately below.

Astra detects a larger share of errors in \relationaldata{} than in
\spreadsheetdata{}: 79.1\% versus 61.3\% with the selected prompt
(Figure~\ref{fig:source-accuracy}). The corresponding end-to-end results
are discussed in Section~\ref{sec:analysis:variation}.

\section{Inconsistency across Columns, Rows, and Tables}
\label{app:broader}
\label{sec:analysis:broader}
Duplicate detection compares potentially redundant rows; a relation checker must
identify values that jointly violate a dependency or calculation; and
linked-table cleaning must reconcile conflicting records. We evaluate these
decisions using relation, row-pair, and linked-value annotations
(Appendix~\ref{sec:appendix:task-metrics}).

Within-table experiments process all 1,000 tables. For cross-table
experiments, source metadata identifies 12 groups of related tables,
containing 31 tables in total, independently of the error labels. We compare matching
baselines with a GPT-5.2 workflow over three runs. The duplicate baselines
match rows exactly or after normalizing Unicode, case, and whitespace.
For linked tables, shared-field matching joins rows through agreeing columns
and reconciles only differences removed by the same normalization. The LLM
receives a complete dirty table for within-table tasks and a group of
related tables for cross-table tasks.

The reference sets contain nine duplicate row pairs, three exact-copy groups
eligible for removal,
and five cross-table conflicts. The conflicts concern two numeric totals, one
surname, and two book titles; their accepted corrections reconcile surface forms.
Relation correction uses three historical reference targets. We score its
edits by agreement with their archived replacement values.

Normalized row matching detects 88.89\% of the annotated
pairs and proposes 8,601 additional pairs outside the annotated set.
When used for row removal, it resolves all eligible
exact-duplicate groups while deleting 872 rows outside confirmed groups. The
LLM resolves two eligible groups per run and proposes a mean of 594 deletions
outside confirmed groups. Removal credit requires removing a labeled exact
copy, with either copy allowed to remain. Near-duplicate pairs contribute to
detection scores.

For linked tables, shared-field matching detects 60\% of the annotated
conflicts. None of the LLM's predicted conflict sets matches an annotation exactly, although its edits
resolve one conflict per run. Those edits also include a mean of ten incorrect
value changes. The apparent difference between detection and correction follows
from what each task requires: detection must identify the complete conflict
set, while correction checks whether the linked values adopt a common accepted
representation.

Across columns, the LLM likewise fails to match the complete annotated row
and column sets for cross-column inconsistencies. Its predicted sets nevertheless include a
mean of 2.67 historical correction targets, and its changes agree with a mean of
1.67 archived replacement values. A recurring change replaces the payroll
approval deadline \texttt{1/11/1919} with \texttt{1/11/2019}, placing it within
the recorded pay period. The independently reviewed correction in
Figure~\ref{fig:inconsistency-relations}(d) supports this edit.

The LLM returns valid outputs
for 2,809 of the 3,000 single-table trials, but only 19 of the 36 cross-table trials.

\stitle{Annotation details and matching protocols.}
The inconsistency annotations at these scopes contain 46 records:
25 are errors and 21 are ambiguous. Six positive cross-column inconsistency records
concern four distinct cells. They comprise three dependency records, one
numeric-calculation record, and two string-calculation records. One dependency record
labels an error in Payee and proposes a change to Payee Identification.
The correction diagnostic compares predictions with the other three
historical replacement targets. Nine positive duplicate groups are pairs, and three are
exact copies with interchangeable deletion outcomes. Cross-table annotations contain
five positive conflicts, each exported twice. Their accepted values include both original forms.

\stitle{Matching and correction protocols.}
Duplicate detection compares unordered row pairs, including the pairs implied
by larger predicted groups. Cross-column inconsistency detection compares the
recorded relationship subtype and
complete participating row and column sets; this recorded evidence is called a
\emph{witness}. Cross-table detection compares complete unordered cell sets.
The historical dependency and calculation labels are saved as subtypes of
cross-column inconsistency; detection within the relation task uses their
original witness keys. We report relation, row-pair, and linked-value units
separately. Unmatched predictions count as false positives, and ambiguous
findings are exempt from scoring.

The duplicate baselines use exact strings or Unicode normalization followed
by case-insensitive and whitespace-normalized comparison. Shared-field matching
uses columns with the same headers. Candidate rows must agree on nonempty
values in at least two shared columns and at least half of the shared columns;
each row must be the other's unique best match by number of agreeing columns.
Reconciliation is limited to values equal under the same normalization. Cross-table
reconciliation requires a common accepted representation across linked cells, even
where the original values are individually acceptable. Row-removal scoring
uses the three exact-copy groups.

Predictions are generated without benchmark rules, error locations, accepted
values, or annotation explanations. The LLM workers receive dirty strings, schema,
and groups of related tables identified from source metadata without using
the labels. The selected 12 groups contain 31 tables.
A deterministic 20-table pilot uses dirty size/schema properties and a fixed hash
seed. Together with the 12 groups of related tables, it comprises 32 trials; their outputs
are saved in repetition one. Constructed test cases validate
arithmetic correction, duplicate removal, linked normalization, coordinate checks,
and preservation. The 32 pilot trials and full expansion use identical settings.
ZeroER is excluded because it fits a probabilistic model to the input data.

The broader-task jobs use 32 concurrent requests and a 300-second limit.
The inference campaign makes 3,036 attempts (three repetitions over 1,000 tables
and 12 groups of related tables). It keeps 208 failures: 176 out-of-range coordinate responses,
17 conflicts lacking distinct linked tables, six repeated witness coordinates,
five invalid duplicate groups, and one each with wrong output fields, conflicting
patches, deletion of all copies, or an incomplete response. Resumption reuses completed outputs without additional inference. Failed
trials leave their targets in the scoring denominator. Per-unit and \relationaldata{}/\spreadsheetdata{} detection counts reconcile with aggregate
counts; the artifact keeps 2,000-resample intervals with seed 20260921 using
individual tables for single-table tasks and whole groups of related tables
for cross-table tasks.

\stitle{Constraint diagnostics.}
The constraint comparison reuses native cleaning outputs and the frozen
dirty-only (A) and oracle-assisted (C) rules without changing adapters. The main
comparison uses all schema-valid rules. We report accepted-only counts separately.
The dirty-only bank (A) contains 8,940 rules over 985 tables, and 746 rules
are violated. The oracle-assisted bank (C) contains 8,935 rules over 981 tables,
and 774 rules are violated. Violations under A involve three relation witnesses
and two historical replacement targets. Violations under C involve four relation witnesses
and three historical replacement targets. Accepted-only
rules involve none of those targets. The artifact records supported and supplied rules for each method, with
reasons for unsupported rule types, conditions, or null handling. NADEEF's
frozen adapter exposes FD repair; the separate LLM workflow evaluates broader
relations.

The proposer receives original values, accepted corrections, error locations,
and types in C; the LLM judge receives none of these examples. Rule validation
checks structure, column references, permitted predicates, conditions, and
null handling. LLUNATIC and UniClean receive
3,471 FDs and 327 FD-equivalent denial constraints in A, compared with 3,476 and
324 in C.

LLUNATIC's saved changes agree with one of the three historical relation
replacements under A and two under C; NADEEF's agreement rises from zero to one.
Applying accepted correction alternatives resolves some violations and creates
others. Unviolated rules can constrain candidate repairs.

We score extra removals and changes against the frozen labels.

\subsection{Reviewing Record Removal}
For record removal, a workflow can present proposed duplicates alongside
their related values and keep this evidence for review. Reviewers can then
check which records describe the same entity and which copies are redundant.

\FloatBarrier
\section{Complete Accuracy Breakdowns}
\label{sec:appendix:accuracy-strata}
Tables~\ref{tab:appendix-e2e-columns}--\ref{tab:appendix-detection-source}
report precision, recall, and $F_1$ for every applicable method by column
count, row count, and source. Within each run and bucket, we sum TP, FP,
and FN before computing scores, then average those scores across runs.
Tables without labeled errors contribute false positives; failed tables keep
their targets. Row counts describe the evaluated extracts, with at most
100 rows. Buckets contain different tables and error mixtures.

\begin{figure*}[t]
\centering
\includegraphics[width=\textwidth]{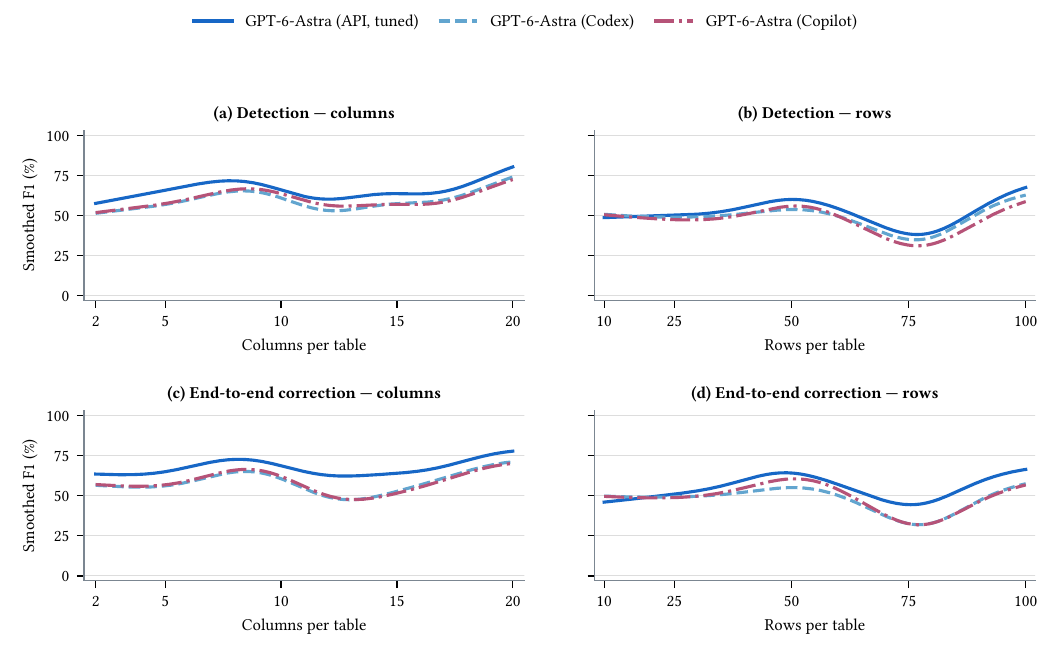}
\caption{The curves show Gaussian-smoothed mean $F_1$ by table size,
using bandwidths of 2 columns or 10 rows. All panels use the selected Astra API prompt and
the two Astra coding agents.}
\label{fig:table-size-accuracy}
\Description{Four line-chart panels show Gaussian-smoothed detection and end-to-end correction F1 trends against numeric column and row counts. All methods use the same bandwidth of two columns or ten rows; individual observations are omitted to emphasize trends.}
\end{figure*}

Figure~\ref{fig:table-size-accuracy} uses the same three configurations in every
panel: GPT-6-astra with the selected API prompt and the two Astra coding agents.
The selected Astra prompt has the highest overall $F_1$ among API
configurations in both tasks.
The complete breakdowns below also keep all other API configurations and
cleaning workflows. The artifact's \texttt{table\_strata\_metrics.csv}
keeps the unrounded scores, including size breakdowns within each source.
The figure groups tables by each exact integer row or
column count. The artifact's \texttt{table\_exact\_size\_metrics.csv} keeps
these scores, counts, and denominators for all applicable methods. We compute
each exact-size score by summing TP, FP, and FN within each run and then
averaging the run-level scores. For display, we apply Gaussian smoothing
with bandwidths of 2 columns and 10 rows, fixed across methods and tasks.
Each defined exact-size score receives equal prior weight. Sizes where every
run has zero TP, FP, and FN are excluded from smoothing; defined zero scores
remain included. The curves stay within the range of observed sizes with
defined scores. The figure and bucket tables use the same frozen per-table counts.

Accuracy does not decrease monotonically with table size. The Astra-based
configurations have similar detection profiles across column counts, while
their correction scores differ substantially. Smoothing reduces fluctuations at
lengths represented by few tables. Different sizes contain different tables
and error mixtures. Source composition also changes across size buckets:
spreadsheet tables account for 168 of the 203 tables with 9--20 columns.

\begin{table*}[p]
\caption{The table reports within-bucket precision, recall, and $F_1$ (\%) for end-to-end correction by column count, averaged across runs. Values are rounded to two decimals.}
\label{tab:appendix-e2e-columns}
\centering\cbtablefont
\setlength{\tabcolsep}{2pt}
\begin{tabular*}{\textwidth}{@{\extracolsep{\fill}}l*{9}{r}@{}}
\toprule
 & \multicolumn{3}{c}{2--4} & \multicolumn{3}{c}{5--8} & \multicolumn{3}{c}{9--20} \\
\cmidrule(lr){2-4}\cmidrule(lr){5-7}\cmidrule(lr){8-10}
Method & P & R & $F_1$ & P & R & $F_1$ & P & R & $F_1$ \\
\midrule
\multicolumn{10}{@{}l}{\textit{Dictionary lookup}} \\
SymSpell & 2.71 & 30.00 & 4.97 & 0.81 & 14.74 & 1.54 & 4.39 & 40.14 & 7.91 \\
\midrule
\multicolumn{10}{@{}l}{\textit{Pretrained models/checks}} \\
NeuSpell & 0.48 & 18.18 & 0.94 & 0.63 & 27.72 & 1.23 & 1.65 & 36.90 & 3.15 \\
\midrule
\multicolumn{10}{@{}l}{\textit{Constraint-based}} \\
BigDansing & 0.00 & 0.00 & 0.00 & 0.14 & 0.70 & 0.23 & 0.25 & 1.02 & 0.41 \\
Holistic & 0.00 & 0.00 & 0.00 & 0.00 & 0.00 & 0.00 & 0.17 & 0.51 & 0.26 \\
DaisyP & 0.00 & 0.00 & 0.00 & 0.00 & 0.00 & 0.00 & 0.00 & 0.00 & 0.00 \\
Horizon & 0.00 & 0.00 & 0.00 & 0.00 & 0.00 & 0.00 & 0.08 & 0.17 & 0.11 \\
Relative Trust & 0.00 & 0.00 & 0.00 & 0.00 & 0.00 & 0.00 & 0.00 & 0.00 & 0.00 \\
NADEEF & 0.00 & 0.00 & 0.00 & 0.00 & 0.00 & 0.00 & 0.95 & 0.85 & 0.90 \\
LLUNATIC & 0.00 & 0.00 & 0.00 & 0.00 & 0.00 & 0.00 & 0.14 & 0.34 & 0.20 \\
UniClean & 0.00 & 0.00 & 0.00 & 0.00 & 0.00 & 0.00 & 0.11 & 0.17 & 0.14 \\
\midrule
\multicolumn{10}{@{}l}{\textit{Knowledge-based}} \\
KATARA (KB) & 0.00 & 0.00 & 0.00 & 0.00 & 0.00 & 0.00 & 0.00 & 0.00 & 0.00 \\
\midrule
\multicolumn{10}{@{}l}{\textit{LLM workflows}} \\
CleanAgent & 0.00 & 0.00 & 0.00 & 0.03 & 1.40 & 0.07 & 0.52 & 7.99 & 0.98 \\
Cocoon & 7.34 & 35.15 & 12.14 & 3.27 & 27.13 & 5.84 & 7.32 & 42.06 & 12.47 \\
\midrule
\multicolumn{10}{@{}l}{\textit{Industrial workflows}} \\
Excel & 60.34 & 31.82 & 41.67 & 76.39 & 19.30 & 30.81 & 86.44 & 26.02 & 40.00 \\
Google Sheets & 0.00 & 0.00 & 0.00 & 0.00 & 0.00 & 0.00 & 0.00 & 0.00 & 0.00 \\
\midrule
\multicolumn{10}{@{}l}{\textit{Direct LLMs}} \\
GPT-4.1 (Base) & 11.74 & 51.21 & 19.10 & 11.42 & 38.36 & 17.59 & 33.94 & 38.89 & 36.25 \\
GPT-4.1 (Prompt-tuned) & 19.59 & 47.88 & 27.71 & 13.48 & 35.91 & 19.57 & 39.85 & 32.37 & 35.61 \\
GPT-5.2 (Base) & 4.60 & 60.15 & 8.54 & 6.30 & 58.83 & 11.37 & 17.82 & 48.70 & 26.09 \\
GPT-5.2 (Prompt-tuned) & 6.53 & 55.76 & 11.69 & 9.67 & 58.83 & 16.59 & 25.01 & 55.10 & 34.29 \\
GPT-5.5 (Base) & 33.58 & 66.36 & 44.51 & 33.65 & 74.15 & 46.20 & 49.29 & 58.96 & 53.60 \\
GPT-5.5 (Prompt-tuned) & 45.52 & 63.18 & 52.89 & 46.62 & 69.24 & 55.62 & 71.59 & 55.67 & 62.53 \\
GPT-6-Astra (Base) & 54.08 & 74.39 & 62.63 & 49.13 & 72.16 & 58.46 & 76.12 & 74.60 & 75.36 \\
GPT-6-Astra (Prompt-tuned) & 61.02 & 71.97 & 66.02 & 65.81 & 72.87 & 69.07 & 81.70 & 73.75 & 77.51 \\
\midrule
\multicolumn{10}{@{}l}{\textit{Coding agents}} \\
GPT-6-Astra (Codex) & 47.18 & 72.27 & 57.09 & 46.92 & 77.54 & 58.47 & 70.97 & 75.68 & 73.25 \\
GPT-6-Astra (Copilot) & 48.32 & 71.82 & 57.77 & 46.56 & 78.25 & 58.38 & 70.64 & 76.53 & 73.47 \\
\bottomrule
\end{tabular*}
\end{table*}

\begin{table*}[p]
\caption{The table reports within-bucket precision, recall, and $F_1$ (\%) for end-to-end correction by row count, averaged across runs. Values are rounded to two decimals.}
\label{tab:appendix-e2e-rows}
\centering\cbtablefont
\setlength{\tabcolsep}{2pt}
\begin{tabular*}{\textwidth}{@{\extracolsep{\fill}}l*{9}{r}@{}}
\toprule
 & \multicolumn{3}{c}{10--24} & \multicolumn{3}{c}{25--49} & \multicolumn{3}{c}{50--100} \\
\cmidrule(lr){2-4}\cmidrule(lr){5-7}\cmidrule(lr){8-10}
Method & P & R & $F_1$ & P & R & $F_1$ & P & R & $F_1$ \\
\midrule
\multicolumn{10}{@{}l}{\textit{Dictionary lookup}} \\
SymSpell & 2.33 & 19.59 & 4.17 & 1.36 & 14.62 & 2.48 & 2.84 & 35.33 & 5.26 \\
\midrule
\multicolumn{10}{@{}l}{\textit{Pretrained models/checks}} \\
NeuSpell & 0.52 & 11.34 & 0.99 & 0.92 & 28.46 & 1.79 & 1.03 & 33.26 & 2.00 \\
\midrule
\multicolumn{10}{@{}l}{\textit{Constraint-based}} \\
BigDansing & 1.25 & 2.06 & 1.56 & 0.28 & 0.77 & 0.41 & 0.14 & 0.58 & 0.23 \\
Holistic & 0.72 & 1.03 & 0.85 & 0.00 & 0.00 & 0.00 & 0.07 & 0.23 & 0.11 \\
DaisyP & 0.00 & 0.00 & 0.00 & 0.00 & 0.00 & 0.00 & 0.00 & 0.00 & 0.00 \\
Horizon & 0.53 & 1.03 & 0.70 & 0.00 & 0.00 & 0.00 & 0.00 & 0.00 & 0.00 \\
Relative Trust & 0.00 & 0.00 & 0.00 & 0.00 & 0.00 & 0.00 & 0.00 & 0.00 & 0.00 \\
NADEEF & 8.82 & 3.09 & 4.58 & 1.02 & 0.77 & 0.88 & 0.10 & 0.12 & 0.10 \\
LLUNATIC & 0.00 & 0.00 & 0.00 & 0.49 & 0.77 & 0.60 & 0.03 & 0.12 & 0.05 \\
UniClean & 0.00 & 0.00 & 0.00 & 0.81 & 0.77 & 0.79 & 0.00 & 0.00 & 0.00 \\
\midrule
\multicolumn{10}{@{}l}{\textit{Knowledge-based}} \\
KATARA (KB) & 0.00 & 0.00 & 0.00 & 0.00 & 0.00 & 0.00 & 0.00 & 0.00 & 0.00 \\
\midrule
\multicolumn{10}{@{}l}{\textit{LLM workflows}} \\
CleanAgent & 0.08 & 2.06 & 0.16 & 0.49 & 9.23 & 0.94 & 0.13 & 4.27 & 0.25 \\
Cocoon & 6.56 & 32.65 & 10.92 & 3.50 & 30.77 & 6.29 & 6.39 & 38.14 & 10.94 \\
\midrule
\multicolumn{10}{@{}l}{\textit{Industrial workflows}} \\
Excel & 64.71 & 22.68 & 33.59 & 65.38 & 39.23 & 49.04 & 81.03 & 23.67 & 36.64 \\
Google Sheets & 0.00 & 0.00 & 0.00 & 0.00 & 0.00 & 0.00 & 0.00 & 0.00 & 0.00 \\
\midrule
\multicolumn{10}{@{}l}{\textit{Direct LLMs}} \\
GPT-4.1 (Base) & 11.56 & 56.36 & 19.17 & 10.61 & 30.51 & 15.67 & 20.59 & 41.15 & 27.43 \\
GPT-4.1 (Prompt-tuned) & 15.67 & 52.58 & 24.11 & 13.25 & 28.72 & 18.12 & 26.41 & 35.76 & 30.25 \\
GPT-5.2 (Base) & 6.83 & 60.48 & 12.27 & 8.87 & 52.82 & 15.17 & 8.35 & 53.00 & 14.43 \\
GPT-5.2 (Prompt-tuned) & 8.48 & 58.76 & 14.81 & 14.01 & 53.08 & 22.09 & 13.01 & 56.39 & 21.12 \\
GPT-5.5 (Base) & 26.12 & 68.04 & 37.74 & 45.20 & 60.51 & 51.58 & 41.67 & 64.59 & 50.58 \\
GPT-5.5 (Prompt-tuned) & 36.98 & 64.95 & 47.11 & 67.90 & 56.15 & 61.45 & 58.09 & 60.93 & 59.37 \\
GPT-6-Astra (Base) & 53.39 & 65.29 & 58.74 & 60.00 & 71.03 & 65.04 & 63.64 & 75.33 & 68.99 \\
GPT-6-Astra (Prompt-tuned) & 57.42 & 61.86 & 59.48 & 70.81 & 68.46 & 69.58 & 74.27 & 75.13 & 74.67 \\
\midrule
\multicolumn{10}{@{}l}{\textit{Coding agents}} \\
GPT-6-Astra (Codex) & 44.12 & 77.32 & 56.18 & 58.39 & 66.92 & 62.37 & 59.41 & 76.56 & 66.90 \\
GPT-6-Astra (Copilot) & 45.24 & 78.35 & 57.36 & 63.57 & 68.46 & 65.93 & 58.68 & 76.91 & 66.57 \\
\bottomrule
\end{tabular*}
\end{table*}

\begin{table*}[p]
\caption{The table reports within-bucket precision, recall, and $F_1$ (\%) for end-to-end correction by source, averaged across runs. Values are rounded to two decimals.}
\label{tab:appendix-e2e-source}
\centering\cbtablefont
\setlength{\tabcolsep}{2pt}
\begin{tabular*}{\textwidth}{@{\extracolsep{\fill}}l*{6}{r}@{}}
\toprule
 & \multicolumn{3}{c}{Relational} & \multicolumn{3}{c}{Spreadsheet} \\
\cmidrule(lr){2-4}\cmidrule(lr){5-7}
Method & P & R & $F_1$ & P & R & $F_1$ \\
\midrule
\multicolumn{7}{@{}l}{\textit{Dictionary lookup}} \\
SymSpell & 3.99 & 49.11 & 7.39 & 2.02 & 23.58 & 3.72 \\
\midrule
\multicolumn{7}{@{}l}{\textit{Pretrained models/checks}} \\
NeuSpell & 1.49 & 47.93 & 2.90 & 0.75 & 23.05 & 1.45 \\
\midrule
\multicolumn{7}{@{}l}{\textit{Constraint-based}} \\
BigDansing & 0.08 & 0.30 & 0.13 & 0.25 & 0.93 & 0.39 \\
Holistic & 0.00 & 0.00 & 0.00 & 0.13 & 0.40 & 0.20 \\
DaisyP & 0.00 & 0.00 & 0.00 & 0.00 & 0.00 & 0.00 \\
Horizon & 0.00 & 0.00 & 0.00 & 0.06 & 0.13 & 0.08 \\
Relative Trust & 0.00 & 0.00 & 0.00 & 0.00 & 0.00 & 0.00 \\
NADEEF & 0.00 & 0.00 & 0.00 & 0.64 & 0.66 & 0.65 \\
LLUNATIC & 0.00 & 0.00 & 0.00 & 0.13 & 0.26 & 0.17 \\
UniClean & 0.00 & 0.00 & 0.00 & 0.12 & 0.13 & 0.13 \\
\midrule
\multicolumn{7}{@{}l}{\textit{Knowledge-based}} \\
KATARA (KB) & 0.00 & 0.00 & 0.00 & 0.00 & 0.00 & 0.00 \\
\midrule
\multicolumn{7}{@{}l}{\textit{LLM workflows}} \\
CleanAgent & 0.00 & 0.00 & 0.00 & 0.49 & 6.75 & 0.91 \\
Cocoon & 10.83 & 48.42 & 17.70 & 4.50 & 31.57 & 7.88 \\
\midrule
\multicolumn{7}{@{}l}{\textit{Industrial workflows}} \\
Excel & 78.85 & 48.52 & 60.07 & 72.61 & 15.10 & 25.00 \\
Google Sheets & 0.00 & 0.00 & 0.00 & 0.00 & 0.00 & 0.00 \\
\midrule
\multicolumn{7}{@{}l}{\textit{Direct LLMs}} \\
GPT-4.1 (Base) & 11.93 & 47.44 & 19.05 & 23.29 & 38.45 & 29.00 \\
GPT-4.1 (Prompt-tuned) & 16.23 & 45.76 & 23.90 & 29.59 & 32.23 & 30.81 \\
GPT-5.2 (Base) & 4.76 & 60.55 & 8.82 & 13.36 & 50.55 & 21.13 \\
GPT-5.2 (Prompt-tuned) & 8.65 & 67.95 & 15.35 & 17.15 & 50.95 & 25.50 \\
GPT-5.5 (Base) & 37.37 & 76.43 & 50.15 & 41.20 & 59.03 & 48.51 \\
GPT-5.5 (Prompt-tuned) & 50.86 & 73.47 & 60.00 & 59.59 & 55.01 & 57.09 \\
GPT-6-Astra (Base) & 68.82 & 75.74 & 72.10 & 59.64 & 73.11 & 65.69 \\
GPT-6-Astra (Prompt-tuned) & 77.42 & 74.46 & 75.87 & 70.14 & 72.58 & 71.32 \\
\midrule
\multicolumn{7}{@{}l}{\textit{Coding agents}} \\
GPT-6-Astra (Codex) & 61.52 & 78.99 & 69.17 & 55.74 & 73.91 & 63.55 \\
GPT-6-Astra (Copilot) & 61.38 & 78.99 & 69.08 & 55.95 & 74.70 & 63.98 \\
\bottomrule
\end{tabular*}
\end{table*}

\begin{table*}[p]
\caption{The table reports within-bucket precision, recall, and $F_1$ (\%) for detection only by column count, averaged across runs. Values are rounded to two decimals.}
\label{tab:appendix-detection-columns}
\centering\cbtablefont
\setlength{\tabcolsep}{2pt}
\begin{tabular*}{\textwidth}{@{\extracolsep{\fill}}l*{9}{r}@{}}
\toprule
 & \multicolumn{3}{c}{2--4} & \multicolumn{3}{c}{5--8} & \multicolumn{3}{c}{9--20} \\
\cmidrule(lr){2-4}\cmidrule(lr){5-7}\cmidrule(lr){8-10}
Method & P & R & $F_1$ & P & R & $F_1$ & P & R & $F_1$ \\
\midrule
\multicolumn{10}{@{}l}{\textit{Dictionary lookup}} \\
SymSpell & 4.80 & 51.54 & 8.78 & 2.08 & 25.47 & 3.85 & 5.13 & 36.41 & 9.00 \\
\midrule
\multicolumn{10}{@{}l}{\textit{Statistical checks}} \\
dBoost & 0.63 & 13.22 & 1.19 & 0.46 & 9.91 & 0.88 & 0.96 & 15.30 & 1.80 \\
FAHES & 0.21 & 6.17 & 0.41 & 0.41 & 15.09 & 0.80 & 0.75 & 19.00 & 1.44 \\
\midrule
\multicolumn{10}{@{}l}{\textit{Pretrained models/checks}} \\
NeuSpell & 2.09 & 76.65 & 4.07 & 1.71 & 50.71 & 3.32 & 4.26 & 74.67 & 8.06 \\
Auto-Test & 2.74 & 0.88 & 1.33 & 3.15 & 0.71 & 1.16 & 12.21 & 2.11 & 3.60 \\
\midrule
\multicolumn{10}{@{}l}{\textit{Constraint-based}} \\
BigDansing & 0.51 & 0.44 & 0.47 & 0.19 & 0.71 & 0.30 & 1.07 & 4.09 & 1.70 \\
Holistic & 0.62 & 0.44 & 0.52 & 0.07 & 0.24 & 0.11 & 0.71 & 1.85 & 1.02 \\
DaisyP & 0.54 & 2.64 & 0.89 & 0.13 & 2.83 & 0.24 & 0.63 & 15.04 & 1.21 \\
Horizon & 0.00 & 0.00 & 0.00 & 0.00 & 0.00 & 0.00 & 0.17 & 0.26 & 0.20 \\
Relative Trust & 0.00 & 0.00 & 0.00 & 0.00 & 0.00 & 0.00 & 0.00 & 0.00 & 0.00 \\
NADEEF & 0.54 & 2.64 & 0.89 & 0.12 & 2.83 & 0.24 & 0.65 & 15.30 & 1.24 \\
LLUNATIC & 0.00 & 0.00 & 0.00 & 0.16 & 0.47 & 0.24 & 0.71 & 1.32 & 0.92 \\
UniClean & 0.56 & 0.44 & 0.50 & 0.15 & 0.24 & 0.18 & 1.01 & 1.19 & 1.09 \\
\midrule
\multicolumn{10}{@{}l}{\textit{Knowledge-based}} \\
KATARA (KB) & 0.17 & 19.82 & 0.34 & 0.10 & 12.50 & 0.20 & 0.18 & 13.32 & 0.36 \\
\midrule
\multicolumn{10}{@{}l}{\textit{LLM workflows}} \\
CleanAgent & 0.01 & 0.29 & 0.01 & 0.52 & 14.62 & 1.01 & 0.56 & 6.73 & 1.04 \\
Cocoon & 8.83 & 40.97 & 14.53 & 7.61 & 43.55 & 12.95 & 9.21 & 41.20 & 15.05 \\
FM data tasks & 5.13 & 50.22 & 9.30 & 4.04 & 30.97 & 7.15 & 10.10 & 36.98 & 15.86 \\
\midrule
\multicolumn{10}{@{}l}{\textit{Industrial workflows}} \\
Excel & 64.96 & 33.48 & 44.19 & 86.73 & 23.11 & 36.50 & 87.76 & 22.69 & 36.06 \\
Google Sheets & 0.00 & 0.00 & 0.00 & 0.00 & 0.00 & 0.00 & 0.59 & 3.83 & 1.02 \\
\midrule
\multicolumn{10}{@{}l}{\textit{Direct LLMs}} \\
GPT-4.1 (Base) & 9.22 & 55.21 & 15.80 & 8.48 & 33.65 & 13.54 & 22.26 & 34.30 & 26.96 \\
GPT-4.1 (Prompt-tuned) & 14.57 & 52.72 & 22.74 & 11.06 & 31.92 & 16.42 & 27.65 & 31.62 & 29.47 \\
GPT-5.2 (Base) & 3.33 & 67.11 & 6.35 & 4.41 & 54.87 & 8.17 & 10.65 & 49.82 & 17.55 \\
GPT-5.2 (Prompt-tuned) & 5.56 & 65.20 & 10.24 & 6.15 & 52.67 & 11.01 & 14.55 & 52.95 & 22.79 \\
GPT-5.5 (Base) & 26.68 & 69.75 & 38.58 & 26.87 & 60.14 & 37.12 & 41.48 & 49.43 & 45.01 \\
GPT-5.5 (Prompt-tuned) & 37.44 & 67.11 & 48.05 & 40.37 & 58.49 & 47.71 & 56.36 & 46.83 & 51.10 \\
GPT-6-Astra (Base) & 44.52 & 80.32 & 57.29 & 51.90 & 65.80 & 58.03 & 76.29 & 65.30 & 70.37 \\
GPT-6-Astra (Prompt-tuned) & 50.01 & 75.48 & 60.15 & 69.18 & 64.70 & 66.82 & 84.76 & 63.24 & 72.43 \\
\midrule
\multicolumn{10}{@{}l}{\textit{Coding agents}} \\
GPT-6-Astra (Codex) & 40.90 & 76.21 & 53.23 & 52.81 & 66.51 & 58.87 & 74.89 & 64.91 & 69.54 \\
GPT-6-Astra (Copilot) & 41.75 & 75.77 & 53.83 & 51.92 & 66.98 & 58.50 & 74.37 & 66.62 & 70.29 \\
\bottomrule
\end{tabular*}
\end{table*}

\begin{table*}[p]
\caption{The table reports within-bucket precision, recall, and $F_1$ (\%) for detection only by row count, averaged across runs. Values are rounded to two decimals.}
\label{tab:appendix-detection-rows}
\centering\cbtablefont
\setlength{\tabcolsep}{2pt}
\begin{tabular*}{\textwidth}{@{\extracolsep{\fill}}l*{9}{r}@{}}
\toprule
 & \multicolumn{3}{c}{10--24} & \multicolumn{3}{c}{25--49} & \multicolumn{3}{c}{50--100} \\
\cmidrule(lr){2-4}\cmidrule(lr){5-7}\cmidrule(lr){8-10}
Method & P & R & $F_1$ & P & R & $F_1$ & P & R & $F_1$ \\
\midrule
\multicolumn{10}{@{}l}{\textit{Dictionary lookup}} \\
SymSpell & 4.05 & 34.02 & 7.24 & 4.28 & 41.96 & 7.77 & 3.79 & 34.90 & 6.83 \\
\midrule
\multicolumn{10}{@{}l}{\textit{Statistical checks}} \\
dBoost & 0.98 & 15.46 & 1.85 & 1.13 & 18.18 & 2.12 & 0.66 & 12.57 & 1.26 \\
FAHES & 0.84 & 14.43 & 1.58 & 0.25 & 6.99 & 0.48 & 0.56 & 16.94 & 1.08 \\
\midrule
\multicolumn{10}{@{}l}{\textit{Pretrained models/checks}} \\
NeuSpell & 2.17 & 47.42 & 4.15 & 2.42 & 67.83 & 4.67 & 2.90 & 69.46 & 5.56 \\
Auto-Test & 15.00 & 3.09 & 5.13 & 0.00 & 0.00 & 0.00 & 6.44 & 1.54 & 2.49 \\
\midrule
\multicolumn{10}{@{}l}{\textit{Constraint-based}} \\
BigDansing & 1.14 & 2.06 & 1.47 & 1.03 & 3.50 & 1.59 & 0.70 & 2.40 & 1.08 \\
Holistic & 0.68 & 1.03 & 0.82 & 0.00 & 0.00 & 0.00 & 0.50 & 1.28 & 0.72 \\
DaisyP & 0.44 & 5.15 & 0.81 & 0.28 & 6.29 & 0.54 & 0.48 & 10.09 & 0.92 \\
Horizon & 0.53 & 1.03 & 0.70 & 0.00 & 0.00 & 0.00 & 0.11 & 0.09 & 0.09 \\
Relative Trust & 0.00 & 0.00 & 0.00 & 0.00 & 0.00 & 0.00 & 0.00 & 0.00 & 0.00 \\
NADEEF & 0.47 & 5.15 & 0.86 & 0.28 & 6.29 & 0.54 & 0.49 & 10.27 & 0.94 \\
LLUNATIC & 0.22 & 1.03 & 0.36 & 0.98 & 1.40 & 1.15 & 0.26 & 0.77 & 0.39 \\
UniClean & 0.00 & 0.00 & 0.00 & 2.42 & 2.10 & 2.25 & 0.62 & 0.68 & 0.65 \\
\midrule
\multicolumn{10}{@{}l}{\textit{Knowledge-based}} \\
KATARA (KB) & 0.36 & 36.08 & 0.70 & 0.15 & 11.19 & 0.29 & 0.13 & 12.66 & 0.26 \\
\midrule
\multicolumn{10}{@{}l}{\textit{LLM workflows}} \\
CleanAgent & 0.24 & 5.84 & 0.45 & 0.62 & 10.49 & 1.16 & 0.32 & 7.96 & 0.62 \\
Cocoon & 9.05 & 45.02 & 15.06 & 5.53 & 44.06 & 9.83 & 9.23 & 41.35 & 15.09 \\
FM data tasks & 5.22 & 41.92 & 9.29 & 10.15 & 51.75 & 16.97 & 6.09 & 35.16 & 10.39 \\
\midrule
\multicolumn{10}{@{}l}{\textit{Industrial workflows}} \\
Excel & 64.71 & 22.68 & 33.59 & 74.68 & 41.26 & 53.15 & 84.66 & 22.67 & 35.76 \\
Google Sheets & 0.20 & 1.03 & 0.33 & 0.00 & 0.00 & 0.00 & 0.27 & 2.40 & 0.48 \\
\midrule
\multicolumn{10}{@{}l}{\textit{Direct LLMs}} \\
GPT-4.1 (Base) & 8.52 & 60.48 & 14.93 & 7.51 & 35.66 & 12.40 & 14.78 & 35.79 & 20.88 \\
GPT-4.1 (Prompt-tuned) & 11.65 & 56.36 & 19.30 & 9.74 & 33.57 & 15.09 & 19.96 & 33.53 & 24.95 \\
GPT-5.2 (Base) & 4.51 & 74.57 & 8.51 & 4.42 & 55.48 & 8.19 & 6.12 & 52.27 & 10.95 \\
GPT-5.2 (Prompt-tuned) & 6.42 & 71.13 & 11.77 & 6.49 & 54.55 & 11.60 & 9.26 & 53.52 & 15.77 \\
GPT-5.5 (Base) & 27.04 & 85.57 & 41.06 & 27.05 & 61.77 & 37.60 & 34.06 & 52.75 & 41.33 \\
GPT-5.5 (Prompt-tuned) & 39.25 & 80.41 & 52.72 & 35.54 & 58.28 & 44.15 & 48.71 & 50.81 & 49.72 \\
GPT-6-Astra (Base) & 51.40 & 75.95 & 61.31 & 56.73 & 71.33 & 63.18 & 61.33 & 66.78 & 63.94 \\
GPT-6-Astra (Prompt-tuned) & 58.44 & 71.82 & 64.40 & 69.16 & 67.83 & 68.44 & 72.54 & 64.87 & 68.48 \\
\midrule
\multicolumn{10}{@{}l}{\textit{Coding agents}} \\
GPT-6-Astra (Codex) & 45.76 & 83.51 & 59.12 & 58.64 & 66.43 & 62.30 & 60.47 & 65.95 & 63.09 \\
GPT-6-Astra (Copilot) & 46.86 & 84.54 & 60.29 & 63.58 & 67.13 & 65.31 & 59.68 & 66.98 & 63.12 \\
\bottomrule
\end{tabular*}
\end{table*}

\begin{table*}[p]
\caption{The table reports within-bucket precision, recall, and $F_1$ (\%) for detection only by source, averaged across runs. Values are rounded to two decimals.}
\label{tab:appendix-detection-source}
\centering\cbtablefont
\setlength{\tabcolsep}{2pt}
\begin{tabular*}{\textwidth}{@{\extracolsep{\fill}}l*{6}{r}@{}}
\toprule
 & \multicolumn{3}{c}{Relational} & \multicolumn{3}{c}{Spreadsheet} \\
\cmidrule(lr){2-4}\cmidrule(lr){5-7}
Method & P & R & $F_1$ & P & R & $F_1$ \\
\midrule
\multicolumn{7}{@{}l}{\textit{Dictionary lookup}} \\
SymSpell & 5.44 & 65.13 & 10.04 & 3.11 & 25.89 & 5.56 \\
\midrule
\multicolumn{7}{@{}l}{\textit{Statistical checks}} \\
dBoost & 0.30 & 7.49 & 0.58 & 0.94 & 15.25 & 1.76 \\
FAHES & 0.26 & 11.53 & 0.52 & 0.69 & 17.14 & 1.34 \\
\midrule
\multicolumn{7}{@{}l}{\textit{Pretrained models/checks}} \\
NeuSpell & 2.59 & 80.98 & 5.02 & 2.89 & 63.47 & 5.53 \\
Auto-Test & 18.31 & 5.19 & 8.08 & 1.49 & 0.28 & 0.48 \\
\midrule
\multicolumn{7}{@{}l}{\textit{Constraint-based}} \\
BigDansing & 0.72 & 2.59 & 1.13 & 0.75 & 2.45 & 1.15 \\
Holistic & 0.69 & 2.02 & 1.03 & 0.35 & 0.85 & 0.50 \\
DaisyP & 0.23 & 4.90 & 0.45 & 0.54 & 10.83 & 1.02 \\
Horizon & 0.00 & 0.00 & 0.00 & 0.12 & 0.19 & 0.15 \\
Relative Trust & 0.00 & 0.00 & 0.00 & 0.00 & 0.00 & 0.00 \\
NADEEF & 0.23 & 4.90 & 0.45 & 0.55 & 11.02 & 1.04 \\
LLUNATIC & 0.00 & 0.00 & 0.00 & 0.75 & 1.13 & 0.90 \\
UniClean & 0.00 & 0.00 & 0.00 & 1.31 & 1.04 & 1.16 \\
\midrule
\multicolumn{7}{@{}l}{\textit{Knowledge-based}} \\
KATARA (KB) & 0.12 & 19.02 & 0.24 & 0.17 & 12.52 & 0.33 \\
\midrule
\multicolumn{7}{@{}l}{\textit{LLM workflows}} \\
CleanAgent & 0.01 & 0.86 & 0.03 & 1.05 & 10.42 & 1.91 \\
Cocoon & 13.46 & 58.21 & 21.85 & 7.23 & 36.53 & 12.07 \\
FM data tasks & 9.13 & 74.26 & 16.25 & 4.94 & 25.24 & 8.26 \\
\midrule
\multicolumn{7}{@{}l}{\textit{Industrial workflows}} \\
Excel & 81.04 & 49.28 & 61.29 & 81.40 & 16.48 & 27.41 \\
Google Sheets & 0.00 & 0.00 & 0.00 & 0.33 & 2.73 & 0.59 \\
\midrule
\multicolumn{7}{@{}l}{\textit{Direct LLMs}} \\
GPT-4.1 (Base) & 8.73 & 48.51 & 14.78 & 15.86 & 33.87 & 21.59 \\
GPT-4.1 (Prompt-tuned) & 12.87 & 46.40 & 20.10 & 19.98 & 31.42 & 24.40 \\
GPT-5.2 (Base) & 3.54 & 67.24 & 6.73 & 7.81 & 49.84 & 13.50 \\
GPT-5.2 (Prompt-tuned) & 6.70 & 73.39 & 12.28 & 9.81 & 48.78 & 16.32 \\
GPT-5.5 (Base) & 33.29 & 85.88 & 47.96 & 31.51 & 46.14 & 37.42 \\
GPT-5.5 (Prompt-tuned) & 46.83 & 81.94 & 59.40 & 45.20 & 44.35 & 44.71 \\
GPT-6-Astra (Base) & 64.45 & 80.79 & 71.67 & 58.25 & 63.65 & 60.83 \\
GPT-6-Astra (Prompt-tuned) & 77.20 & 79.06 & 78.09 & 68.51 & 61.27 & 64.68 \\
\midrule
\multicolumn{7}{@{}l}{\textit{Coding agents}} \\
GPT-6-Astra (Codex) & 61.79 & 81.56 & 70.31 & 57.44 & 62.52 & 59.87 \\
GPT-6-Astra (Copilot) & 61.42 & 82.13 & 70.28 & 57.58 & 63.65 & 60.47 \\
\bottomrule
\end{tabular*}
\end{table*}
\FloatBarrier
\FloatBarrier
\balance
\bibliographystyle{ACM-Reference-Format}
\bibliography{reference}